\documentclass[aps,prd,reprint,amsmath,amssymb,floatfix,longbibliography]{revtex4-2}
\usepackage[T1]{fontenc}
\usepackage{graphicx}
\usepackage{bm}
\usepackage{microtype}
\usepackage{booktabs}
\usepackage{tikz}
\usetikzlibrary{arrows.meta, decorations.pathmorphing}

\definecolor{fmsnew}{RGB}{0, 90, 160}
\definecolor{fmsdil}{RGB}{0, 128, 75}
\definecolor{fmsomega}{RGB}{155, 55, 25}
\definecolor{fmspurple}{RGB}{125, 35, 110}

\tikzset{
	proca/.style={decorate, decoration={snake, amplitude=1.4pt, segment length=4.0pt}, thick, draw=fmsnew},
	omega/.style={decorate, decoration={snake, amplitude=1.3pt, segment length=3.8pt}, thick, draw=fmsomega},
	pion/.style={dashed, thick, draw=black!80},
	dilaton/.style={dotted, very thick, draw=fmsdil},
	source/.style={thick, double, draw=black!85},
	vertex/.style={circle, fill=black, inner sep=1.2pt},
	mixvertex/.style={rectangle, fill=black, inner sep=1.6pt},
	effvertex/.style={circle, draw=black, fill=black!15, double, double distance=0.9pt, line width=0.5pt, inner sep=1.8pt}
}

\usepackage[colorlinks=true, citecolor=blue, linkcolor=blue, urlcolor=blue]{hyperref}

\newcommand{\dd}{\mathrm{d}}
\DeclareMathOperator{\Tr}{Tr}

\begin{document}
\title{Vector Manifestation Constraints in Dressed Scale Hidden Local Symmetry}
\author{Fan Lin}
\email{linfan@aust.edu.cn}
\author{Xinyang Wang}
\email{wangxy@aust.edu.cn}
\affiliation{Center for Fundamental Physics, School of Mechanics and Physics, Anhui University of Science and Technology, Huainan, Anhui 232001, China}
\date{\today}

\begin{abstract}
We formulate dense Scale Hidden Local Symmetry on the gauge-invariant $\mathrm{U}(2)_V$ Fr\"ohlich--Morchio--Strocchi physical basis coupled to a dilaton $\chi$ with a Coleman--Weinberg trace-anomaly potential. At zero vector background, isovector and isoscalar currents share no bilinear two-point mixing, and on a stable scalar background the covariant one-loop vector and axial dilaton continua coincide pointwise only in the full vector manifestation (VM) limit $(a^*,g^*)\to(1,0)$. Separating constant-background $\overline{\mathrm{MS}}$ subtraction from the Wilsonian $d=2$ prescription, dilaton quadratic divergences cancel identically in $a^*=F_\sigma^{*2}/F_\pi^{*2}$, yielding an instantaneous on-shell zero-slope locus $\kappa_\chi=2(a^*-1)/(3a^*)$ (where $\kappa_\chi=F_\pi^{*2}/f_\chi^{*2}$) through $(2,1/3)$, tangent to the $I=0$ tree-level $\pi\pi\to\mathbb{V}_L\mathbb{V}_L$ cancellation line $\kappa_\chi=a^*/6$. At finite baryon density, a timelike isoscalar mean field $\omega_0$ mixes the dilaton with longitudinal isoscalar modes and generates a vector-curvature sign boundary, yet pure-vector baryon coupling locks the homogeneous stationary condensate onto an ascending branch ($\langle\chi\rangle/f_\chi>1$). Realizing the baryon current via the reduced $\omega$--Wess--Zumino--Witten coupling preserves all $\mathcal{O}(p^4)$ covariant correlators and homogeneous mixing kernels while enabling a descending Hartree soliton branch; a complete VM crossover still requires density-dependent QCD matching input.
\end{abstract}
\maketitle

\section{Introduction}

The low-energy dynamics of quantum chromodynamics (QCD) with $N_f$ light quark flavors is governed by spontaneous chiral symmetry breaking and described systematically by chiral effective field theory ($\chi$EFT)~\cite{Weinberg:1968de,Weinberg:1978kz,Gasser:1983yg}. Extending $\chi$EFT toward the chiral breakdown scale incorporates vector mesons through hidden local symmetry (HLS)~\cite{Bando:1984ej,Bando:1987br,Harada:2003jx,Yamawaki:2016qux,Meissner:1987ge,Ecker:1988te,Ecker:1989yg,Birse:1996hd,Parganlija:2012fy}, while introducing a conformal compensator dilaton $\chi$ embeds the QCD trace anomaly into Scale-HLS and dilaton EFT~\cite{Crewther:2013vea,Matsuzaki:2013eva,Golterman:2016lsd,Golterman:2018mfm,Cata:2018wzl,Appelquist:2022mjb,DelDebbio:2021xwu,Li:2016uzn,Li:2017hqe,Ma:2013ela,Ma:2019ery,Zhang:2024iye,Xiong:2025jxq,Brown:2001nh} and supplies a field-theoretic basis for Brown--Rho scaling~\cite{Brown:1991kk}. Recently, reconstructing vacuum HLS in the gauge-invariant Fr\"ohlich--Morchio--Strocchi (FMS) framework~\cite{Frohlich:1980gj,Frohlich:1981yi,Maas:2017wzi,Maas:2017xzh,Maas:2020kda,Dudal:2019pyg,Kondo:2018ywd,Ikeda:2023kcf} eliminated spurious gauge-parameter poles before loop integration and resolved physical current correlators into pion and dressed Proca intermediate states~\cite{Lin:2026fms}. In the minimal two-flavor theory, requiring cancellation of the leading $\mathcal{O}(s)$ isovector $P$-wave growth $(a-2)s/(384\pi F_\pi^2)$ and fixed-angle mixed-helicity growth in $\pi\pi\to\mathbb{V}_L\mathbb{V}_L$ uniquely selects $a=2$, realizing tree-level vector meson dominance (VMD), whereas chiral restoration drives the theory toward the vector manifestation (VM) boundary $(g,a)=(0,1)$~\cite{Georgi:1989gp,Harada:2000kb,Harada:2001rf,Harada:2001it,Harada:2005br,Harada:2003jx,Lin:2026fms}.

Extending dressed HLS to dense baryonic matter raises three concrete questions concerning the density evolution of $a^*(n_B)\equiv F_\sigma^{*2}(n_B)/F_\pi^{*2}(n_B)$. First, once conformal-compensator fluctuations $\tilde{\chi}$ enter the gauge-invariant physical basis, how do they modify the one-loop current correlators and spectral cuts on a stable background, and does one-loop $\Pi_V\equiv\Pi_A$ continuum degeneracy still require taking both $a^*\to 1$ and $g^*\to 0$ simultaneously? Second, how do dilaton loops, constant-background scale-invariant dimensional regularization (SIDR)~\cite{Englert:1976ep,Shaposhnikov:2008xi,Gretsch:2013ooa,Ghilencea:2016ckm}, and the separate Wilsonian power-divergence prescription govern the running of $a^*$ near $a^*\simeq 2$~\cite{Tanabashi:1993sr,Harada:2000at,Harada:2003jx,Guo:2014yva}, and how does this zero-slope condition compare with tree-level $\pi\pi\to\mathbb{V}_L\mathbb{V}_L$ scattering? Third, in the $\mathrm{U}(2)_V$ theory coupled to a conserved baryon current, a timelike isoscalar mean field $\omega_0(n_B)$~\cite{Paeng:2013xya} breaks Lorentz invariance and mixes with $\tilde{\chi}$; can pure-meson Scale-HLS driven solely by this vector mean field produce a descending condensate $\Phi(n_B)<1$ and steer the system toward VM, or does it enforce a structural obstacle?

In this work, we address these questions systematically. First, we construct the $\mathrm{U}(2)_V$ FMS physical basis coupled to a dilaton potential uniquely determined by matching the classical dilatation Ward identity to a single-term trace-anomaly ansatz via the Coleman--Weinberg (Schechter) potential~\cite{Schechter:1980ak,Coleman:1973jx}, specifying the stability window $\Phi>e^{-1/3}$ where $m_\chi^{*2}>0$. Second, we evaluate the covariant ($\omega_0=0$) one-loop dilaton and isoscalar current correlators and their optical cuts, demonstrating that for finite $\kappa_\chi$ and stable $m_\chi^*>0$ the vector and axial dilaton continua coincide pointwise only in the full VM limit $(a^*,g^*)\to(1,0)$ (with finite nonzero $F_\sigma^*$), while the $\mathrm{U}(1)_V$ sector stays bilinearly decoupled at $\omega_0=0$ with a purely local quartic shift. Third, separating four-dimensional constant-background SIDR from the $d=2$ Veltman pole prescription, we show that dilaton quadratic divergences cancel identically in $a^*$, derive the instantaneous on-shell zero-slope locus $\kappa_\chi=2(a^*-1)/(3a^*)$ passing through $(a^*,\kappa_\chi)=(2,1/3)$, and prove that it lies tangent at $(2,1/3)$ to the $I=0$ growth-cancellation line $\kappa_\chi=a^*/6$ of tree-level $\pi\pi\to\mathbb{V}_L\mathbb{V}_L$ scattering. Fourth, after establishing the covariant QCD operator product expansion (OPE) endpoint conditions, we invert the finite-$\omega_0$ mixing matrix, obtain the vector-curvature sign boundary $\tilde{n}_B=2\sqrt{6}\Phi^3$, and prove that at fixed couplings with pure-vector baryon coupling the homogeneous stationary condensate is locked onto a unique positive-total-curvature ascending branch $\Phi_{\mathrm{stat}}(n_B)>1$ (which crosses $\tilde{n}_B=2\sqrt{6}\Phi^3$ at very high density while maintaining $m_\chi^{*2,\mathrm{eff}}>0$). We then show how realizing $j_B^\mu$ dynamically via the reduced scale-invariant $\omega$--Wess--Zumino--Witten (WZW) coupling leaves all $\mathcal{O}(p^4)$ covariant correlators and homogeneous mixing kernels unchanged while generating the isolated-soliton mass scaling $M_B^*(\Phi)=\Phi M_B^{(0)}$; the resulting Hartree functional yields a closed-form branch $\Phi_{\mathrm{stat}}(u)$ descending below $\Phi=1$, with $\eta_B>\sqrt{3/2}$ and $\eta_B>\sqrt{2}$ providing sufficient conditions for boundlessness below unity and global monotonicity up to the fixed-density scalar turning point, while $\zeta_\omega>0$ reduces the fixed-$\Phi$ vector push to sublinear $\mathcal{O}(\Phi n_B^{2/3})$. Reaching a full VM crossover still requires QCD matching data beyond homogeneous scaling.

The paper is organized as follows. Section~\ref{sec:basis} establishes the $\mathrm{U}(2)_V$ FMS basis and trace-anomaly matching. Section~\ref{sec:correlators} evaluates the covariant one-loop dilaton and isoscalar correlators and proves the VM continuum-degeneracy condition. Section~\ref{sec:RGE} separates the SIDR and Wilsonian prescriptions, derives the coupled RGEs, and establishes the $a^*=2$ on-shell zero-slope locus and its scattering tangency. Section~\ref{sec:dense} presents the covariant OPE endpoint, finite-$\omega_0$ mixing and curvature sign boundary, fixed-coupling ascending-branch constraint, and Hartree topological-baryon resolution. Section~\ref{sec:summary} summarizes our conclusions. Detailed Feynman rules, Passarino--Veltman reductions, finite-$\omega_0$ mixing derivations, coupled $\mathrm{U}(2)_V$ RGEs, and OPE/stability proofs are collected in Appendices~\ref{app:U2_rules}--\ref{app:OPE_omega}.

\section{\texorpdfstring{$\mathrm{U}(2)_V$}{U(2)V} FMS Basis and Trace-Anomaly Matching}\label{sec:basis}

We consider two light flavors ($N_f=2$, generalizing directly to arbitrary $N_f$ with $T^0=\mathbf{1}_{N_f}/\sqrt{2N_f}$) and promote the hidden local symmetry to $H_{\mathrm{local}}=\mathrm{U}(2)_V=[\mathrm{SU}(2)_V\times\mathrm{U}(1)_V]/\mathbb{Z}_2$. The Lie-algebra generators $T^A=(T^0,T^a)$ satisfy standard normalization $\Tr(T^A T^B)=\delta^{AB}/2$ alongside the central Abelian identities $[T^0,T^a]=0$ and $\Tr(T^0 T^a)=0$. Because the Abelian source $\mathcal{V}_\mu^0$ associated with $T^0$ couples to the flavor-singlet quark current (differing from the unit baryon-number current $j_B^\mu$ by $N_c/2$), incorporating $\mathrm{U}(1)_V$ into the gauge-invariant basis from the outset is essential for treating finite baryon density ($j_B^0=n_B$) consistently.

Polarizing the chiral coset variables into a $\mathrm{U}(2)_V$ St\"uckelberg frame field $U_\sigma^{\mathrm{U}(2)}=\exp(i\sigma_0 T^0/F_{\sigma,0})\exp(i\sigma/F_\sigma)$ and pure pion matrices $\tilde{\xi}_{R,L}=\exp(\pm i\pi/F_\pi)$ absorbs all local gauge freedom into strictly $H_{\mathrm{local}}$-invariant dressed Proca fields~\cite{Frohlich:1980gj,Frohlich:1981yi,Lin:2026fms}: $\mathbb{V}_\mu=U_\sigma^\dagger V_\mu U_\sigma+(i/g)U_\sigma^\dagger\partial_\mu U_\sigma$ and $\Omega_\mu=\omega_\mu-\partial_\mu\sigma_0/m_\omega$, where $U_\sigma=\exp(i\sigma/F_\sigma)$ and $m_\omega=g_\omega F_{\sigma,0}$ (with $F_\sigma^2=a F_\pi^2$ and $F_{\sigma,0}^2=a_\omega F_\pi^2$). Under local $\mathrm{U}(1)_V$ phases $e^{i\theta_0 T^0}$, the shift $\omega_\mu\to\omega_\mu+(1/g_\omega)\partial_\mu\theta_0$ compensates $\sigma_0\to\sigma_0+F_{\sigma,0}\theta_0$, keeping $\Omega_\mu$ strictly gauge singlet. Because $T^0$ commutes with $\tilde{\xi}_{L,R}$, the dressed Maurer--Cartan 1-forms split orthogonally at operator level into pure isovector components $\hat{\alpha}_{\perp\mu}^{\mathbb{V}},\hat{\alpha}_{\parallel\mu}^{\mathbb{V}}$ and a decoupled isoscalar piece $(\mathcal{V}_\mu^0-g_\omega\Omega_\mu)T^0$.

Introducing the conformal compensator $\chi$ together with the scale-invariant isoscalar quartic interaction~\cite{Crewther:2013vea,Li:2016uzn,Paeng:2013xya}, our truncated normal-parity dressed Scale-HLS Lagrangian reads
\begin{equation}
\begin{aligned}
\mathcal{L}_{\mathrm{Scale\text{-}HLS}}^{\mathrm{U}(2)_V} &= \frac{1}{2}(\partial_\mu\chi)^2 - V_{\mathrm{CW}}(\chi) - \frac{1}{2}\Tr(F_{\mu\nu}^{\mathbb{V}}F^{\mathbb{V},\mu\nu}) \\
&\quad + F_\pi^2\left(\frac{\chi}{f_\chi}\right)^2\Tr\!\left(\hat{\alpha}_{\perp\mu}^{\mathbb{V}}\hat{\alpha}_\perp^{\mathbb{V},\mu} + a\,\hat{\alpha}_{\parallel\mu}^{\mathbb{V}}\hat{\alpha}_\parallel^{\mathbb{V},\mu}\right) \\
&\quad - \frac{1}{4}\Omega_{\mu\nu}^2 + \frac{1}{2}F_{\sigma,0}^2\left(\frac{\chi}{f_\chi}\right)^2(\mathcal{V}_\mu^0 - g_\omega\Omega_\mu)^2 \\
&\quad + \frac{\zeta_\omega}{24}\bigl[(\mathcal{V}_\mu^0 - g_\omega\Omega_\mu)^2\bigr]^2 - g_\omega\Omega_\mu j_B^\mu,
\end{aligned}
\label{eq:L_ScaleHLS}
\end{equation}
where allowed higher-order cross terms such as $(\mathcal{V}_\mu^0-g_\omega\Omega_\mu)^2\Tr(\hat{\alpha}_{\perp\nu}^{\mathbb{V}}\hat{\alpha}_\perp^{\mathbb{V},\nu})$ are omitted at leading order. All chiral-limit mesonic kinetic, mass, and $\zeta_\omega$ quartic terms in Eq.~(\ref{eq:L_ScaleHLS}) are classically scale invariant under $\chi(x)\to e^\lambda\chi(e^\lambda x)$. Explicit scale breaking enters the mesonic sector solely through the dilaton potential, whose trace obeys the classical dilatation Ward identity $\Theta^\mu{}_\mu = 4V(\chi) - \chi V'(\chi)$. Under the single-term trace-anomaly ansatz $\Theta^\mu{}_\mu = -c\chi^4$ (noting that QCD does not by itself force a single monomial), vacuum stability $V_{\mathrm{CW}}'(f_\chi)=0$ with $V_{\mathrm{CW}}''(f_\chi)=m_\chi^2>0$ uniquely fixes $c=m_\chi^2/(4f_\chi^2)$ and yields the Coleman--Weinberg (Schechter) potential~\cite{Schechter:1980ak,Migdal:1982jp,Ellis:1984jv,Coleman:1973jx}:
\begin{equation}
V_{\mathrm{CW}}(\chi) = \frac{m_\chi^2 f_\chi^2}{4}\left(\frac{\chi}{f_\chi}\right)^4\left[\ln\!\left(\frac{\chi}{f_\chi}\right) - \frac{1}{4}\right].
\label{eq:V_CW}
\end{equation}
In Sec.~\ref{sec:branch}, we also verify that the ascending-branch constraint persists under the positive anomalous-dimension power-law generalization $V_{\beta'}(\chi)$ ($\beta'>0$)~\cite{Golterman:2016lsd,Golterman:2018mfm,Appelquist:2022mjb,DelDebbio:2021xwu}, whose $\beta'\to 0^+$ limit recovers Eq.~(\ref{eq:V_CW}).

Throughout, unstarred parameters denote vacuum values while starred quantities refer to the homogeneous in-medium background $\chi=\Phi f_\chi$. Because $\Tr(T^0 T^a)=0$ eliminates direct bilinear mixing between the central and traceless gauge fields and no derivative coupling links $\partial_\mu\chi$ to $\partial^\mu\pi^a$, the scalar-field metric is block diagonal with $G_{\chi\pi^a}=0$: at $\omega_0=0$ in an isospin-symmetric background, the isovector and isoscalar currents share no direct two-point mixing, although $\chi$ exchange couples the two sectors already in tree-level four-point amplitudes. Expanding $\chi=\Phi f_\chi+\tilde{\chi}$ at fixed low-energy constants canonically normalizes the pion field via $\hat{\pi}=\Phi\pi$ (only for uniform $\Phi$) and rescales the tree-level constants to $F_i^*=\Phi F_i$, $M_V^*=g^*F_\sigma^*$, and $m_\omega^*=g_\omega^* F_{\sigma,0}^*$. On this background, the bare potential gives
\begin{equation}
\begin{aligned}
V_{\mathrm{CW}}'(\Phi f_\chi) &= m_\chi^2 f_\chi\Phi^3\ln\Phi, \\
m_\chi^{*2} &\equiv V_{\mathrm{CW}}''(\Phi f_\chi) = m_\chi^2\Phi^2(1 + 3\ln\Phi).
\end{aligned}
\label{eq:mchi_star_def}
\end{equation}
Covariant ($\omega_0=0$) one-loop correlators at general $\Phi\neq 1$ are therefore evaluated on the background effective action (with a constraining linear source enforcing $\langle\tilde{\chi}\rangle=0$), requiring the stability condition $\Phi>e^{-1/3}$ ($m_\chi^{*2}>0$) for physical scalar propagation and two-body cuts; moreover, $m_\chi^{*2}/(\tilde{\mu}\Phi)^2=(m_\chi/\tilde{\mu})^2(1+3\ln\Phi)$ does not rescale strictly homogeneously with $\Phi$. Under the standard chiral counting $g_\omega\Omega_\mu,\mathcal{V}_\mu^0=\mathcal{O}(p)$ and $\zeta_\omega=\mathcal{O}(1)$, the $\zeta_\omega$ quartic operator in Eq.~(\ref{eq:L_ScaleHLS}) is $\mathcal{O}(p^4)$; we retain it in the classical mean field and track its one-loop insertion separately from the strict $\mathcal{O}(p^4)$ current correlators (Appendix~\ref{app:U2_rules}).

In Sec.~\ref{sec:branch}, we also examine realizing the conserved baryon current dynamically via the reduced homogeneous $\omega$--WZW coupling $\mathcal{L}_{\omega\text{-WZW}}=-g_\omega\Omega_\mu B^\mu$~\cite{Adkins:1983nw,Meissner:1986vu,Sutcliffe:2008sk,He:2015eua}, where $B^\mu=\epsilon^{\mu\nu\rho\sigma}\Tr[(U^\dagger\partial_\nu U)(U^\dagger\partial_\rho U)(U^\dagger\partial_\sigma U)]/(24\pi^2)$ is strictly $H_{\mathrm{local}}$- and classically scale-invariant ($\dim=4$). Here we adopt the matching choice $g_{\omega B}=g_\omega$ ($=N_c g_\omega^{\mathrm{quark}}/2$ in the $T^0=\mathbf{1}_2/2$ normalization; generalizations to $g_{\omega B}\neq g_\omega$ and external-source Ward completions are noted in Appendix~\ref{app:OPE_omega}). Because $\mathcal{L}_{\omega\text{-WZW}}$ carries no $\chi$ factor and begins at an odd-intrinsic-parity $\Omega\hat{\pi}^3$ vertex, it preserves $G_{\chi\pi^a}=0$ and leaves all quadratic terms unchanged (Appendix~\ref{app:OPE_omega}).

\begin{figure*}[tbp]
	\centering
	\begin{tikzpicture}[scale=0.86, >=Stealth]
		\node[font=\footnotesize\bfseries, anchor=east] at (-1.85, 4.6) {(I) Axial $\Pi_A^{(\tilde{\chi})}$:};
		\begin{scope}[shift={(0.0, 4.6)}]
			\draw[source] (-1.20,0) -- (-0.54,0);
			\draw[pion] (-0.54,0) arc (180:0:0.54);
			\draw[dilaton] (-0.54,0) arc (-180:0:0.54);
			\draw[source] (0.54,0) -- (1.20,0);
			\node[effvertex] at (-0.54,0) {};
			\node[effvertex] at (0.54,0) {};
			\node[font=\scriptsize] at (0,-0.92) {(a)};
		\end{scope}
		\begin{scope}[shift={(3.6, 4.6)}]
			\draw[source] (-1.20,0) -- (-0.54,0);
			\draw[pion] (-0.54,0) -- (0.54,0);
			\draw[source] (0.54,0) -- (1.20,0);
			\draw[dilaton] (0,0.44) circle (0.44);
			\node[effvertex] at (0,0) {};
			\node[mixvertex] at (-0.54,0) {};
			\node[mixvertex] at (0.54,0) {};
			\node[font=\scriptsize] at (0,-0.92) {(b)};
		\end{scope}

		\node[font=\footnotesize\bfseries, anchor=east] at (-1.85, 2.3) {(II) Vector $\Pi_V^{(\tilde{\chi})}$:};
		\begin{scope}[shift={(0.0, 2.3)}]
			\draw[source] (-1.20,0) -- (-0.54,0);
			\draw[proca] (-0.54,0) arc (180:0:0.54);
			\draw[dilaton] (-0.54,0) arc (-180:0:0.54);
			\draw[source] (0.54,0) -- (1.20,0);
			\node[effvertex] at (-0.54,0) {};
			\node[effvertex] at (0.54,0) {};
			\node[font=\scriptsize] at (0,-0.92) {(c)};
		\end{scope}
		\begin{scope}[shift={(3.6, 2.3)}]
			\draw[source] (-1.20,0) -- (-0.64,0);
			\draw[proca] (-0.64,0) -- (0.64,0);
			\draw[source] (0.64,0) -- (1.20,0);
			\draw[dilaton] (0,0.44) circle (0.44);
			\node[effvertex] at (0,0) {};
			\node[mixvertex] at (-0.64,0) {};
			\node[mixvertex] at (0.64,0) {};
			\node[font=\scriptsize] at (0,-0.92) {(d)};
		\end{scope}

		\node[font=\footnotesize\bfseries, anchor=east] at (-1.85, 0.0) {(III) Isoscalar $\Pi_\Omega$:};
		\begin{scope}[shift={(0.0, 0.0)}]
			\draw[source] (-1.20,0) -- (-0.54,0);
			\draw[omega] (-0.54,0) arc (180:0:0.54);
			\draw[dilaton] (-0.54,0) arc (-180:0:0.54);
			\draw[source] (0.54,0) -- (1.20,0);
			\node[effvertex] at (-0.54,0) {};
			\node[effvertex] at (0.54,0) {};
			\node[font=\scriptsize] at (0,-0.92) {(e)};
		\end{scope}
		\begin{scope}[shift={(3.6, 0.0)}]
			\draw[source] (-1.20,0) -- (-0.64,0);
			\draw[omega] (-0.64,0) -- (0.64,0);
			\draw[source] (0.64,0) -- (1.20,0);
			\draw[dilaton] (0,0.44) circle (0.44);
			\node[effvertex] at (0,0) {};
			\node[mixvertex] at (-0.64,0) {};
			\node[mixvertex] at (0.64,0) {};
			\node[font=\scriptsize] at (0,-0.92) {(f)};
		\end{scope}
		\begin{scope}[shift={(7.2, 0.0)}]
			\draw[source] (-1.20,0) -- (-0.64,0);
			\draw[omega] (-0.64,0) -- (0.64,0);
			\draw[source] (0.64,0) -- (1.20,0);
			\draw[omega] (0,0.44) circle (0.44);
			\node[effvertex] at (0,0) {};
			\node[mixvertex] at (-0.64,0) {};
			\node[mixvertex] at (0.64,0) {};
			\node[font=\scriptsize] at (0,-0.92) {(g)};
		\end{scope}

		\begin{scope}[shift={(5.3, 2.05)}]
			\draw[draw=gray!55, fill=black!2, rounded corners=3pt] (0,0) rectangle (6.70,3.25);
			\node[font=\scriptsize\bfseries, anchor=west] at (0.20,2.92) {Legend};
			\draw[pion] (0.25,2.45) -- (0.95,2.45);
			\node[font=\scriptsize, anchor=west] at (1.05,2.45) {$\hat{\pi}$ (pion)};
			\draw[dilaton] (3.55,2.45) -- (4.25,2.45);
			\node[font=\scriptsize, anchor=west] at (4.35,2.45) {$\tilde{\chi}$ (dilaton)};
			\draw[proca] (0.25,1.92) -- (0.95,1.92);
			\node[font=\scriptsize, anchor=west] at (1.05,1.92) {$\mathbb{V}$ (isovector)};
			\draw[omega] (3.55,1.92) -- (4.25,1.92);
			\node[font=\scriptsize, anchor=west] at (4.35,1.92) {$\Omega$ (isoscalar)};
			\draw[source] (0.25,1.38) -- (0.95,1.38);
			\node[font=\scriptsize, anchor=west] at (1.05,1.38) {External sources ($\mathcal{A},\mathcal{V},\mathcal{V}^0$)};
			\node[effvertex] at (0.60,0.84) {};
			\node[font=\scriptsize, anchor=west] at (1.05,0.84) {Transverse effective / quartic vertex};
			\node[mixvertex] at (0.60,0.34) {};
			\node[font=\scriptsize, anchor=west] at (1.05,0.34) {Source--meson bilinear mixing};
		\end{scope}
	\end{tikzpicture}
	\caption{Normal-parity dilaton one-loop diagrams in the $\mathrm{U}(2)_V$ FMS physical basis at $\omega_0 = 0$ and $\langle\tilde{\chi}\rangle=0$, supplementing the pure-meson $(\hat{\pi},\mathbb{V})$ set of Ref.~\cite{Lin:2026fms}: (a)--(f) lowest-order $\mathcal{O}(p^4)$ dilaton bubbles and $\tilde{\chi}^2$ tadpoles in the axial, isovector, and isoscalar channels, together with (g) the selected $\mathcal{O}(p^6)$ $\mathrm{U}(1)_V$-covariant $(\mathcal{V}^0 - g_\omega^*\Omega)^4$ insertion. Each tadpole diagram (b), (d), (f), and (g) represents the gauge-invariant sum of internal self-energy, source-leg mixing, and two-source seagull insertions.}
	\label{fig:dilaton_omega_1loop}
\end{figure*}
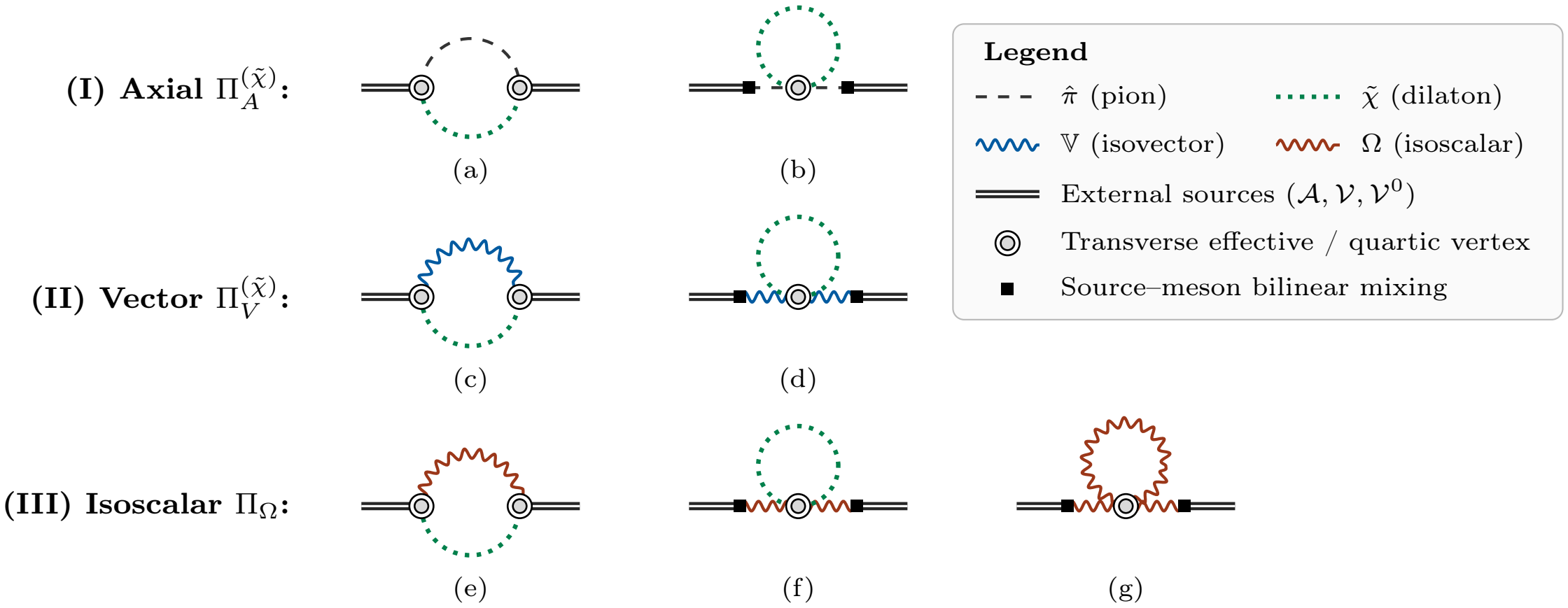

\section{Covariant One-Loop Dilaton Correlators and VM Continuum Degeneracy}\label{sec:correlators}

We first evaluate the Lorentz-covariant two-point current correlators at $\omega_0=0$ on a stable scalar background ($\Phi>e^{-1/3}$, $m_\chi^{*2}>0$) in $d=4-2\varepsilon$ dimensions, defining $1/\bar{\epsilon}=1/\varepsilon-\gamma_E+\ln(4\pi)$, spacelike momentum $Q^2=-q^2>0$, $z=Q^2/M_V^{*2}$, and $z_\omega=Q^2/m_\omega^{*2}$. Absorbing one-point insertions into the constrained background via $\langle\tilde{\chi}\rangle=0$, the pure-meson contribution reproduces Ref.~\cite{Lin:2026fms} (consistent with earlier one-loop resonance and HLS evaluations~\cite{Tanabashi:1993sr,Guo:2014yva}), while Fig.~\ref{fig:dilaton_omega_1loop} collects the complete $\mathcal{O}(p^4)$ normal-parity dilaton diagrams together with the selected $\mathcal{O}(p^6)$ $\mathrm{U}(1)_V$ quartic insertion. Odd-intrinsic-parity vertices~\cite{Fujiwara:1984mp,Harada:2003jx} do not affect the two-point correlators at one loop at $\mathcal{O}(p^4)$: $\mathcal{L}_{\omega\text{-WZW}}$ begins at $\Omega\hat{\pi}^3$ and vanishes identically in one-loop two-point functions when $\omega_0=0$ (entering first at two loops, $\mathcal{O}(p^{10})$ in the generating functional $W$ and $\mathcal{O}(p^8)$ in the current tensor $\Pi_{\Omega,\mu\nu}$; Appendix~\ref{app:OPE_omega}), while external-source-completed anomalous vertices enter two-point one-loop diagrams from $\mathcal{O}(p^8)$ in $W$ ($\mathcal{O}(p^6)$ in $\Pi_{\mu\nu}$).

In the axial channel, combining the direct $\mathcal{A}\tilde{\chi}\hat{\pi}$ contact vertex with massless-pion pole exchange yields a strictly transverse effective emission vertex $\mathcal{M}_\mu^{\mathrm{eff}}=-(2F_\pi^*/f_\chi^*)P_{\mu\alpha}^T(q)k^\alpha$, where $P_{\mu\alpha}^T=g_{\mu\alpha}-q_\mu q_\alpha/q^2$. Including the source seagull and pion-pole insertions in Fig.~\ref{fig:dilaton_omega_1loop}(b), the $\tilde{\chi}^2$ tadpole cancels the $m_\chi^{*2}/Q^2$ UV pole of bubble~(a) identically, leaving the constant residue $\Pi_A^{(\tilde{\chi})}|_{\mathrm{div}}=F_\pi^{*2}/[3(4\pi)^2 f_\chi^{*2}\bar{\epsilon}]$ and a vanishing logarithmic shift of $F_\pi^{*2}$ (Appendix~\ref{app:PiA_chi}).

In the vector channel, summing the direct $\mathcal{V}\mathbb{V}\tilde{\chi}$ contact term with internal Proca exchange yields the transverse conversion vertex $\Gamma_{V,\mu\alpha}^{\mathrm{eff}}=-i(2M_V^*F_\sigma^*/f_\chi^*)[z/(1+z)]P_{\mu\alpha}^T$. The $(\mathbb{V},\tilde{\chi})$ bubble~(c) and the $\tilde{\chi}^2$ tadpole~(d) likewise cancel the $m_\chi^{*2}$ divergence and produce the simple UV pole (Appendix~\ref{app:PiV_Omega})
\begin{equation}
\Pi_V^{(\tilde{\chi})}(Q^2)\Big|_{\mathrm{div}} = \frac{F_\sigma^{*2}}{(4\pi)^2 f_\chi^{*2}\bar{\epsilon}}\left[\frac{1}{3} - \frac{11/3}{1 + z} + \frac{10/3}{(1 + z)^2}\right].
\label{eq:PiV_chi_div}
\end{equation}
The transverse structure of both channels exposes a sharp spectral criterion for chiral partner degeneracy. Taking the timelike discontinuities at $q^2=s+i\epsilon$ on a stable background ($m_\chi^*>0$) yields the positive continuum spectral densities (Appendices~\ref{app:PiA_chi} and~\ref{app:PiV_Omega})
\begin{equation}
\begin{aligned}
\operatorname{Im}\Pi_A^{(\tilde{\chi}\hat{\pi})}(s) &= \frac{F_\pi^{*2}}{48\pi f_\chi^{*2}}\left(1 - \frac{m_\chi^{*2}}{s}\right)^3\theta(s - m_\chi^{*2}), \\
\operatorname{Im}\Pi_V^{(\tilde{\chi}\mathbb{V})}(s) &= \frac{F_\sigma^{*2}}{48\pi f_\chi^{*2}}\,\frac{\sqrt{\lambda}\,(\lambda/s + 12 M_V^{*2})}{(s - M_V^{*2})^2} \\
&\quad \times \theta\!\left(s - (M_V^* + m_\chi^*)^2\right),
\end{aligned}
\label{eq:ImPi_dilaton}
\end{equation}
with $\lambda=(s-M_V^{*2}-m_\chi^{*2})^2-4M_V^{*2}m_\chi^{*2}$. At large $s$, the normalized axial spectral profile behaves as $1-3m_\chi^{*2}/s+\mathcal{O}(s^{-2})$, whereas the vector profile behaves as $1+(11M_V^{*2}-3m_\chi^{*2})/s+\mathcal{O}(s^{-2})$. Imposing $a^*=1$ alone therefore matches only the leading $1/3$ UV residue in Eq.~(\ref{eq:PiV_chi_div}); at any finite $M_V^*$, the two thresholds remain separated and mass-suppressed logarithms persist at spacelike momenta. For nonvanishing finite $\kappa_\chi\equiv F_\pi^{*2}/f_\chi^{*2}$ and stable $m_\chi^*>0$, pointwise coincidence of the nontrivial dilaton cuts and complete nonlocal correlators across a common spacelike window $Q^2>0$ requires $M_V^*\to 0$ together with $a^*\to 1$ (leaving $g^*\to 0$ whenever $F_\sigma^*$ stays finite and nonzero at the matching scale), where $\lambda\to(s-m_\chi^{*2})^2$ and the second line of Eq.~(\ref{eq:ImPi_dilaton}) collapses onto the first. Full equality of $\Pi_V$ and $\Pi_A$ at the VM point then also requires matching their pole residues and local counterterms.

Before turning on a baryon-driven background $\omega_0\neq 0$ in Sec.~\ref{sec:dense}, we confirm that the $\mathrm{U}(1)_V$ sector stays decoupled at $\omega_0=0$. Its dilaton diagrams (e) and (f) follow from (c) and (d) under $(M_V^*,F_\sigma^*,g^*)\to(m_\omega^*,F_{\sigma,0}^*,g_\omega^*)$. Contracting two quantum vector fields inside the $\zeta_\omega$ quartic interaction yields a purely local shift of $F_{\sigma,0}^{*2}$ at fixed $g_\omega^*$ ($\delta m_\omega^{*2}=g_\omega^{*2}\delta F_{\sigma,0}^{*2}$), giving
\begin{equation}
\begin{aligned}
\Pi_\Omega^{(\tilde{\chi},\zeta_\omega)}\Big|_{\mathrm{div}} &= \frac{F_{\sigma,0}^{*2}}{(4\pi)^2 f_\chi^{*2}\bar{\epsilon}}\left[\frac{1}{3} - \frac{11/3}{1 + z_\omega} + \frac{10/3}{(1 + z_\omega)^2}\right] \\
&\quad + \frac{3\zeta_\omega g_\omega^{*2}}{4(4\pi)^2\bar{\epsilon}}\left[\frac{1}{1 + z_\omega} - \frac{1}{(1 + z_\omega)^2}\right].
\end{aligned}
\label{eq:PiOmega_div}
\end{equation}
Thus, at $\omega_0=0$ the $\mathrm{U}(1)_V$ sector remains decoupled from isovector correlators, and the $\zeta_\omega$ tadpole renormalizes only pole parameters without opening an additional two-body cut (Appendix~\ref{app:PiV_Omega}).

\section{Constant-Background SIDR, Wilsonian RGEs, and On-Shell Zero-Slope Locus}\label{sec:RGE}

To track scale evolution on the homogeneous background $\langle\chi\rangle=\Phi f_\chi$ at fixed baryon density, we separate the four-dimensional constant-background $\overline{\mathrm{MS}}$ subtraction of SIDR~\cite{Englert:1976ep,Shaposhnikov:2008xi,Gretsch:2013ooa,Ghilencea:2016ckm} from the two-dimensional Wilsonian power-divergence prescription. In $d=4-2\varepsilon$ dimensions, the compensator scale
\begin{equation}
\begin{aligned}
\mu(\chi) &\equiv \tilde{\mu}\left(\frac{\chi}{f_\chi}\right)^{\frac{1}{1-\varepsilon}}, \\
\frac{[\mu(\Phi f_\chi)]^{2\varepsilon}}{\tilde{\mu}^{2\varepsilon}} &= 1 + 2\varepsilon\ln\Phi + \mathcal{O}(\varepsilon^2) \qquad (\Phi > 0)
\end{aligned}
\label{eq:SIDR}
\end{equation}
shifts the finite part of any simple $1/\bar{\epsilon}$ pole of residue $C_0$ by $2C_0\ln\Phi$ (while $\Phi^{2\varepsilon/(1-\varepsilon)}$ exhibits an essential singularity at $\varepsilon=1$ for $\Phi\neq 1$). When all mesonic masses and the subtraction scale rescale by the same factor $\Phi$ at fixed dimensionless boundary couplings, SIDR preserves the RG trajectory; note, however, that Eq.~(\ref{eq:mchi_star_def}) leaves $m_\chi^{*2}/(\tilde{\mu}\Phi)^2=(m_\chi/\tilde{\mu})^2(1+3\ln\Phi)$, so the bare CW scalar threshold does not rescale strictly homogeneously.

Define $\kappa_\chi\equiv F_\pi^{*2}/f_\chi^{*2}$ at the scale under consideration and $X(\mu)\equiv \mu^2/F_\pi^{*2}(\mu)$. Normalizing the hidden connection as $g^*\mathbb{V}_\mu$, the logarithmic poles yield $\mu\,\dd(z_1-z_2)/\dd\mu=(a^*-1)[N_f(a^*-5)/24+\kappa_\chi/3]/(4\pi)^2$. In the independent Wilsonian prescription of Ref.~\cite{Harada:2000at}, after fixing the four-dimensional background scale, quadratic divergences are extracted from the Ward-identity-preserving $d=2$ Veltman pole ($A_0|_{d=2}=-I_2$, $I_2=\Lambda^2/(4\pi)^2$). Dilaton loops contribute the exact same fractional quadratic running $+2\kappa_\chi X(\mu)/(4\pi)^2$ to both $\mu\,\dd\ln F_\pi^{*2}/\dd\mu$ and $\mu\,\dd\ln F_\sigma^{*2}/\dd\mu$ (Appendix~\ref{app:SIDR_RGE}), so these quadratic dilaton terms cancel identically in $a^*=F_\sigma^{*2}/F_\pi^{*2}$. For $N_f=2$ above active-particle thresholds, the quotient rule gives
\begin{equation}
\begin{aligned}
\mu\frac{\dd a^*}{\dd\mu} &= \frac{a^* - 1}{(4\pi)^2}\bigl[(3a^* - 1)X(\mu) - 3 a^*(a^* + 1)g^{*2}\bigr] \\
&\quad + \frac{6 a^{*2} g^{*2} \kappa_\chi}{(4\pi)^2}.
\end{aligned}
\label{eq:rge_a}
\end{equation}
Because the dilaton correction is purely logarithmic and proportional to $g^{*2}\kappa_\chi$, Eq.~(\ref{eq:rge_a}) and the full coupled $\mathrm{U}(2)_V$ system in Appendix~\ref{app:SIDR_RGE} preserve the VM fixed manifold $(a^*,g^*,z_1-z_2)=(1,0,0)$ identically (while $\kappa_\chi$ itself runs with $F_\pi^{*2}/f_\chi^{*2}$).

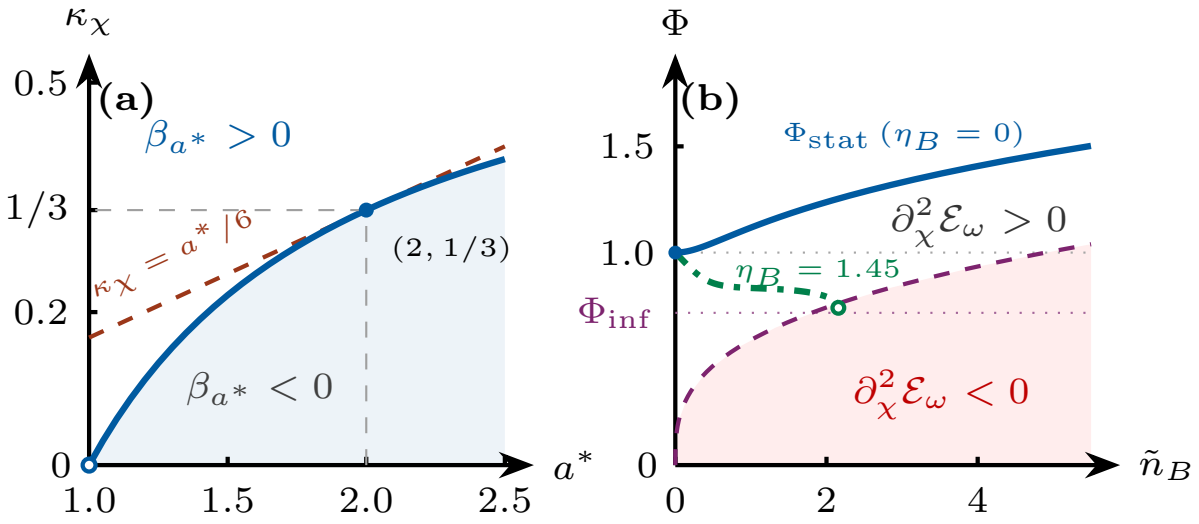
\begin{figure}[tbp]
	\centering
	\begin{tikzpicture}[scale=0.55, >=Stealth]
		\begin{scope}[shift={(0.0, 0.0)}]
			\fill[fmsnew!7] (0,0) -- plot coordinates {(0.0000,0.0000) (0.3333,0.5576) (0.6667,1.0222) (1.0000,1.4154) (1.3333,1.7524) (1.6667,2.0444) (2.0000,2.3000) (2.3333,2.5255) (2.6667,2.7259) (3.0000,2.9053) (3.3333,3.0667) (3.6667,3.2127) (4.0000,3.3455) (4.3333,3.4667) (4.6667,3.5778) (5.0000,3.6800)} -- (5.0,0) -- cycle;
			\draw[->, thick] (0,0) -- (5.35,0) node[right, font=\scriptsize] {$a^*$};
			\draw[->, thick] (0,0) -- (0,4.95) node[above, font=\scriptsize] {$\kappa_\chi$};
			\draw[thick] (0,0) -- (0,0.10); \node[below, font=\scriptsize] at (0,-0.06) {$1.0$};
			\draw[thick] (1.6667,0) -- (1.6667,0.10); \node[below, font=\scriptsize] at (1.6667,-0.06) {$1.5$};
			\draw[thick] (3.3333,0) -- (3.3333,0.10); \node[below, font=\scriptsize] at (3.3333,-0.06) {$2.0$};
			\draw[thick] (5.0,0) -- (5.0,0.10); \node[below, font=\scriptsize] at (5.0,-0.06) {$2.5$};
			\node[left, font=\scriptsize] at (0,0) {$0$};
			\draw[thick] (0,1.84) -- (0.10,1.84); \node[left, font=\scriptsize] at (-0.04,1.84) {$0.2$};
			\draw[thick] (0,3.0667) -- (0.10,3.0667); \node[left, font=\scriptsize] at (-0.04,3.0667) {$1/3$};
			\draw[thick] (0,4.6) -- (0.10,4.6); \node[left, font=\scriptsize] at (-0.04,4.6) {$0.5$};
			\draw[thick, fmsomega, dashed] (0.0, 1.5333) -- node[pos=0.24, sloped, above=1pt, font=\tiny, color=fmsomega] {$\kappa_\chi = a^*/6$} (5.0, 3.8333);
			\draw[very thick, fmsnew] plot coordinates {(0.0000,0.0000) (0.1667,0.2921) (0.3333,0.5576) (0.5000,0.8000) (0.6667,1.0222) (0.8333,1.2267) (1.0000,1.4154) (1.1667,1.5901) (1.3333,1.7524) (1.5000,1.9034) (1.6667,2.0444) (1.8333,2.1763) (2.0000,2.3000) (2.1667,2.4162) (2.3333,2.5255) (2.5000,2.6286) (2.6667,2.7259) (2.8333,2.8180) (3.0000,2.9053) (3.1667,2.9880) (3.3333,3.0667) (3.5000,3.1415) (3.6667,3.2127) (3.8333,3.2806) (4.0000,3.3455) (4.1667,3.4074) (4.3333,3.4667) (4.5000,3.5234) (4.6667,3.5778) (4.8333,3.6299) (5.0000,3.6800)};
			\draw[dashed, gray!75] (3.3333,0) -- (3.3333,3.0667) -- (0,3.0667);
			\filldraw[fmsnew] (3.3333,3.0667) circle (2.2pt);
			\filldraw[white, draw=fmsnew, thick] (0,0) circle (2.2pt);
			\node[font=\scriptsize\bfseries] at (0.45,4.38) {(a)};
			\node[font=\scriptsize, color=fmsnew] at (1.55,3.95) {$\beta_{a^*} > 0$};
			\node[font=\scriptsize, color=black!75] at (2.05,0.92) {$\beta_{a^*} < 0$};
			\node[font=\tiny, anchor=north west] at (3.42,2.96) {$(2,1/3)$};
		\end{scope}

		\begin{scope}[shift={(7.05, 0.0)}]
			\fill[red!7] (0,0) -- plot coordinates {(0.0000,0.0000) (0.0401,0.5316) (0.1509,0.8269) (0.3771,1.1222) (0.7600,1.4175) (1.2068,1.6537) (1.8015,1.8900) (2.5650,2.1262) (3.5185,2.3625) (4.6831,2.5987) (5.0000,2.6561)} -- (5.0,0) -- cycle;
			\draw[->, thick] (0,0) -- (5.35,0) node[right, font=\scriptsize] {$\tilde{n}_B$};
			\draw[->, thick] (0,0) -- (0,4.95) node[above, font=\scriptsize] {$\Phi$};
			\draw[thick] (0,0) -- (0,0.10); \node[below, font=\scriptsize] at (0,-0.06) {$0$};
			\draw[thick] (1.8182,0) -- (1.8182,0.10); \node[below, font=\scriptsize] at (1.8182,-0.06) {$2$};
			\draw[thick] (3.6364,0) -- (3.6364,0.10); \node[below, font=\scriptsize] at (3.6364,-0.06) {$4$};
			\node[left, font=\scriptsize] at (0,0) {$0$};
			\draw[dotted, gray!70] (0,2.5556) -- (5.0,2.5556);
			\node[left, font=\scriptsize] at (-0.04,2.5556) {$1.0$};
			\draw[dotted, fmspurple!70] (0,1.8311) -- (5.0,1.8311);
			\node[left, font=\scriptsize, color=fmspurple] at (-0.04,1.8311) {$\Phi_{\mathrm{inf}}$};
			\draw[thick] (0,3.8333) -- (0.10,3.8333); \node[left, font=\scriptsize] at (-0.04,3.8333) {$1.5$};
			\draw[thick, fmspurple, dashed] plot coordinates {(0.0000,0.0000) (0.0001,0.0591) (0.0004,0.1181) (0.0015,0.1772) (0.0035,0.2362) (0.0069,0.2953) (0.0119,0.3544) (0.0189,0.4134) (0.0281,0.4725) (0.0401,0.5316) (0.0550,0.5906) (0.0732,0.6497) (0.0950,0.7087) (0.1208,0.7678) (0.1509,0.8269) (0.1855,0.8859) (0.2252,0.9450) (0.2701,1.0040) (0.3206,1.0631) (0.3771,1.1222) (0.4398,1.1812) (0.5091,1.2403) (0.5854,1.2994) (0.6689,1.3584) (0.7600,1.4175) (0.8590,1.4765) (0.9663,1.5356) (1.0821,1.5947) (1.2068,1.6537) (1.3408,1.7128) (1.4844,1.7719) (1.6378,1.8309) (1.8015,1.8900) (1.9757,1.9490) (2.1608,2.0081) (2.3571,2.0672) (2.5650,2.1262) (2.7847,2.1853) (3.0167,2.2443) (3.2611,2.3034) (3.5185,2.3625) (3.7890,2.4215) (4.0731,2.4806) (4.3710,2.5397) (4.6831,2.5987) (5.0000,2.6561)};
			\draw[very thick, fmsnew] plot coordinates {(0.0000,2.5556) (0.0339,2.5564) (0.0684,2.5591) (0.1034,2.5636) (0.1392,2.5700) (0.1758,2.5781) (0.2141,2.5881) (0.2541,2.5999) (0.2962,2.6137) (0.3407,2.6294) (0.3875,2.6469) (0.4381,2.6666) (0.4924,2.6883) (0.5510,2.7121) (0.6144,2.7381) (0.6825,2.7659) (0.7576,2.7963) (0.8398,2.8291) (0.9300,2.8642) (1.0293,2.9018) (1.1376,2.9416) (1.2586,2.9844) (1.3927,3.0300) (1.5417,3.0785) (1.7075,3.1300) (1.8905,3.1840) (2.0970,3.2418) (2.3283,3.3029) (2.5877,3.3676) (2.8792,3.4361) (3.2037,3.5075) (3.5734,3.5838) (3.9909,3.6644) (4.4633,3.7494) (4.9988,3.8390)};
			\draw[very thick, fmsdil, dash dot] plot coordinates {(0.0000,2.5556) (0.0632,2.4904) (0.1182,2.4335) (0.1674,2.3838) (0.2127,2.3406) (0.2554,2.3032) (0.2968,2.2711) (0.3378,2.2437) (0.3793,2.2205) (0.4218,2.2010) (0.4660,2.1848) (0.5124,2.1715) (0.5617,2.1607) (0.6137,2.1521) (0.6689,2.1454) (0.7277,2.1400) (0.7901,2.1358) (0.8563,2.1324) (0.9262,2.1294) (0.9997,2.1266) (1.0764,2.1236) (1.1560,2.1200) (1.2378,2.1156) (1.3217,2.1100) (1.4057,2.1030) (1.4890,2.0942) (1.5705,2.0833) (1.6486,2.0701) (1.7218,2.0542) (1.7883,2.0355) (1.8464,2.0136) (1.8943,1.9885) (1.9304,1.9598) (1.9529,1.9276) (1.9608,1.8914)};
			\filldraw[fmsnew] (0,2.5556) circle (2.0pt);
			\filldraw[white, draw=fmsdil, thick] (1.9608,1.8914) circle (2.0pt);
			\node[font=\scriptsize\bfseries] at (0.42,4.38) {(b)};
			\node[font=\tiny, color=fmsnew, anchor=south] at (2.75,3.58) {$\Phi_{\mathrm{stat}}\,(\eta_B=0)$};
			\node[font=\tiny, color=fmsdil, anchor=west] at (0.50,2.31) {$\eta_B=1.45$};
			\node[font=\scriptsize, color=black!80] at (3.65,2.92) {$\partial_\chi^2\mathcal{E}_\omega > 0$};
			\node[font=\scriptsize, color=red!75!black] at (3.20,0.85) {$\partial_\chi^2\mathcal{E}_\omega < 0$};
		\end{scope}
	\end{tikzpicture}
	\caption{Analytic constraints from Eqs.~(\ref{eq:rge_a}), (\ref{eq:mchi_eff}), (\ref{eq:Phi_eq}), and~(\ref{eq:Phi_param}). (a)~Instantaneous on-shell zero-slope locus $\beta_{a^*} = 0$, i.e., $\kappa_\chi = 2(a^* - 1)/(3a^*)$ at $X(M_V^*) = a^* g^{*2}$ (solid), tangent at $(2,1/3)$ to the $I=0$ tree-level scattering cancellation line $\kappa_\chi = a^*/6$ (dashed) and terminating at the curve endpoint $(1,0)$. (b)~Stationary curves of the uniform Hartree functional at $\lambda_{\mathrm{CW}} \equiv \zeta_\omega g_\omega^4 m_\chi^2 f_\chi^2/m_\omega^4 = 4$: the pure-vector Eq.~(\ref{eq:Phi_eq}) branch ($\eta_B = 0$, solid) and the vacuum-connected fixed-density local-minimum branch ($\eta_B = 1.45$, dash-dotted) from Eq.~(\ref{eq:Phi_param}) terminating at its fixed-density scalar turning point $m_\chi^{*2,\mathrm{eff}} = 0$ (open circle). The purple dashed curve marks $\partial_\chi^2\mathcal{E}_\omega = 0$ ($\tilde{n}_B = 2\sqrt{6}\Phi^3$) and $\Phi_{\mathrm{inf}} = e^{-1/3}$ is the bare CW inflection line; along the $\eta_B = 1.45$ branch, $\partial_\chi^2\mathcal{E}_\omega = 0$, variable-density convexity loss ($\dd^2 e_{\min}/\dd\tilde{n}_B^2 = 0$), and $m_\chi^{*2,\mathrm{eff}} = 0$ lie at $(\tilde{n}_B,\Phi) = (2.141,0.759)$, $(2.155,0.747)$, and $(2.157,0.740)$ (Appendix~\ref{app:OPE_omega}).}
	\label{fig:constraints}
\end{figure}

Evaluating Eq.~(\ref{eq:rge_a}) at the on-shell vector scale $\mu=M_V^*$, where $X(M_V^*)=a^*g^{*2}$, yields $(4\pi)^2\beta_{a^*}=a^*g^{*2}[-4(a^*-1)+6a^*\kappa_\chi]$. Provided $a^*g^{*2}\neq 0$ and both $\mathbb{V}$ and $\tilde{\chi}$ remain active, $\beta_{a^*}$ vanishes instantaneously along the zero-slope locus $\kappa_\chi=2(a^*-1)/(3a^*)$ plotted in Fig.~\ref{fig:constraints}(a). Unlike pure HLS ($\kappa_\chi=0$), where $\beta_{a^*}<0$ for every $a^*>1$, the positive dilaton logarithmic term opposes this drift and cancels $\beta_{a^*}|_{a^*=2}=8(3\kappa_\chi-1)g^{*2}/(4\pi)^2$ at $\kappa_\chi=1/3$ ($f_\chi^*=\sqrt{3}F_\pi^*$). Care is needed, however, in interpreting stability along this curve: fixing $X=2g^{*2}$ gives $\partial\beta_{a^*}/\partial a^*=-9g^{*2}/(4\pi)^2$, whereas along the actual RG trajectory $\dd X/\dd\ln\mu = X(2-\beta_{\ln F_\pi^{*2}})$ generates $(4\pi)^2\dd\beta_{a^*}/\dd\ln\mu\simeq +20g^{*2}$ at leading order (Appendix~\ref{app:SIDR_RGE}). Thus $\kappa_\chi=2(a^*-1)/(3a^*)$ is an instantaneous on-shell zero-slope locus rather than an infrared fixed-point attractor, and $(1,0)$ is merely its $a^*\to 1$ endpoint (VM is specified independently by $g^*=0$, $a^*=1$, $z_1-z_2=0$ for any bounded $\kappa_\chi$). Whether a low-density $a^*(0)\simeq 2$ plateau emerges depends on integrating the coupled boundary data down to the respective vector and scalar thresholds~\cite{Harada:2001rf}.

As an independent cross-check linking this one-loop zero-slope point to tree-level scattering~\cite{Lin:2026fms}, consider $\pi\pi\to\mathbb{V}_L\mathbb{V}_L$ in the $N_f=2$ chiral-limit EFT window ($2M_V^*,m_\chi^*\ll\sqrt{s}\ll\Lambda_\chi$). Adding the $s$-channel dilaton exchange $\mathcal{M}_{\tilde{\chi}}^{LL}=[s(s-2M_V^{*2})/(f_\chi^{*2}(s-m_\chi^{*2}))]\delta^{ab}\delta^{cd}$ leaves the $I=1$ amplitude unchanged (so canceling the leading $P$-wave growth still selects $a^*=2$) while modifying the fixed-angle $I=0$ amplitude to $(3\kappa_\chi-a^*/2)s/F_\pi^{*2}$. Remarkably, its zero-growth line $\kappa_\chi=a^*/6$ satisfies
\begin{equation}
\frac{a^*}{6} - \frac{2(a^* - 1)}{3a^*} = \frac{(a^* - 2)^2}{6a^*} \ge 0,
\label{eq:tangency}
\end{equation}
so the tree-level $I=0$ cancellation line and the one-loop on-shell zero-slope curve are tangent precisely at $(a^*,\kappa_\chi)=(2,1/3)$ [Fig.~\ref{fig:constraints}(a)], where both $I=1$ and $I=0$ leading growths vanish simultaneously (though the $I=2$ growth $+a^*s/(4F_\pi^{*2})$ remains and the high-energy scattering scale lies above $\mu=M_V^*$; Appendix~\ref{app:SIDR_RGE}).

\section{VM Matching Endpoint, Finite-\texorpdfstring{$\omega_0$}{omega_0} Mixing, and Equilibrium Branches}\label{sec:dense}

\subsection{Covariant OPE matching and VM endpoint conditions}\label{sec:OPE}

Before introducing the isoscalar background $\omega_0$, we specify the high-density VM target in the covariant sector. Combining the tree poles with the renormalized one-loop corrections yields the correlator difference at spacelike momentum $Q^2$:
\begin{equation}
\begin{aligned}
\Pi_V^{\mathrm{FMS}} - \Pi_A^{\mathrm{FMS}} &=
\frac{F_\sigma^{*2}(1 - 2g^{*2}z_3)}{Q^2 + M_V^{*2}} - \frac{F_\pi^{*2}}{Q^2} \\
&\quad - 2(z_1 - z_2) + \bigl(\Pi_V - \Pi_A\bigr)_{\mathrm{loop}},
\end{aligned}
\label{eq:OPE_diff}
\end{equation}
where $(\Pi_V-\Pi_A)_{\mathrm{loop}}$ sums the pure-meson~\cite{Lin:2026fms} and dilaton loops collected in Appendices~\ref{app:PiA_chi}--\ref{app:OPE_omega}; these loops generate mass-dependent logarithms at subleading powers in $1/Q^2$. In Wilsonian matching~\cite{Harada:2000at,Harada:2003jx}, the bare tree ansatz is matched across a UV window $Q^2\approx\Lambda^2$ to the QCD OPE~\cite{Hatsuda:1991ez,Kim:2017nyg}, cleanly separated from subsequent scale running and finite low-energy loop remainders. Requiring the bare vector and axial functions to coincide across the matching window at $\langle\bar{q}q\rangle\to 0$---with finite nonzero $F_\pi^*(\Lambda)$ and regular $z_3$---selects the VM endpoint $(g^*,a^*,z_1-z_2)\to(0,1,0)$~\cite{Georgi:1989gp,Harada:2001it,Harada:2005br,Harada:2006dq,Rapp:1999ej,Leupold:2009kz}. On this trajectory, the pole contributions to the first two Weinberg moments vanish (Appendix~\ref{app:OPE_omega}), and the dilaton term proportional to $g^{*2}\kappa_\chi$ in Eq.~(\ref{eq:rge_a}) decouples automatically for bounded $\kappa_\chi$.

In the standard dropping-condensate scenario departing from a SIDR plateau toward this VM endpoint, a descending condensate $\Phi(n_B)<1$ is accompanied by a separation between the effective matching scale and $\Phi\Lambda_0$ (a polynomial matching identity at one scale does not by itself determine $\dd\Phi/\dd n_B$). We now turn on the baryon-current-driven field $\omega_0(n_B)$ to examine whether Eq.~(\ref{eq:L_ScaleHLS}) produces a descending branch on its own.

\subsection{Finite-\texorpdfstring{$\omega_0$}{omega_0} mixing and exact dilaton curvature boundary}\label{sec:omega_mix}

At fixed baryon density $n_B$, extremizing the classical isoscalar energy density with respect to the timelike background $\Omega_\mu=\omega_0 u_\mu+\tilde{\Omega}_\mu$ ($u^\mu=(1,\bm{0})$) gives $m_\omega^2\Phi^2\omega_0+(\zeta_\omega/6)g_\omega^4\omega_0^3=g_\omega n_B$. Because $\omega_0\neq 0$ breaks Lorentz invariance, the mass term mixes $\tilde{\chi}$ with $\tilde{\Omega}_0$, while the source-free Maxwell term couples $\tilde{\Omega}_0$ to the spatial longitudinal mode $\tilde{\Omega}_L=\hat{\bm{k}}\cdot\tilde{\bm{\Omega}}$. Taking the Schur complement of the resulting $3\times 3$ quadratic kernel yields the exact mixed scalar propagator $D_{\tilde{\chi}\tilde{\chi}}(k_0,\bm{k})$ derived in Appendix~\ref{app:PiV_Omega}. On this homogeneous ($\hat{\pi}=0$) background at constant $\omega_0$, the topological $\mathcal{L}_{\omega\text{-WZW}}$ term gives $-g_\omega\omega_0 B^0$, which in the trivial topological sector reduces at cubic pion order to a spatial total derivative ($\epsilon^{ijk}k_{1i}k_{2j}k_{3k}=0$ by momentum conservation) and leaves the $(\tilde{\chi},\tilde{\Omega}_0,\tilde{\Omega}_L)$ quadratic kernel and Eq.~(\ref{eq:mchi_eff}) unchanged (Appendix~\ref{app:OPE_omega}).

This mixing leaves two distinct imprints at one loop. In the isovector correlators, the background shift carried by the internal dilaton line starts at $1/K^4$ at large Euclidean loop momentum $K$ and introduces a traceless four-dimensional angular tensor proportional to $m_\omega^2\omega_0^2/f_\chi^2$ (signaling an in-medium anisotropic counterterm rather than alone fixing renormalized temporal and spatial decay constants~\cite{Harada:2003at}). In the singlet sector, retaining the $\mathcal{O}(p^4)$ quartic vertex beyond strict chiral-order expansion generates background-induced cubic vertices $\propto\zeta_\omega g_\omega^{*3}\omega_0$ whose bubble carries an anisotropic momentum-dependent UV pole differing for temporal and spatial external momentum (Appendix~\ref{app:PiV_Omega}).

In the static limit, $-D_{\tilde{\chi}\tilde{\chi}}^{-1}(0,\bm{0})$ yields the exact effective dilaton curvature (Appendix~\ref{app:OPE_omega}):
\begin{equation}
m_\chi^{*2,\mathrm{eff}}(n_B) = V_{\mathrm{CW}}''(\Phi f_\chi) + \frac{m_\omega^2\omega_0^2}{f_\chi^2}\left(\frac{4 m_\omega^{*2}}{M_{\Omega,0}^2} - 1\right),
\label{eq:mchi_eff}
\end{equation}
where $M_{\Omega,0}^2=m_\omega^{*2}+\zeta_\omega g_\omega^4\omega_0^2/2$. Inside the parentheses, $+4m_\omega^{*2}/M_{\Omega,0}^2$ arises from eliminating the mixed $\tilde{\Omega}_0$ mode, while $-1$ comes from the explicit curvature of the $\Phi^2\omega_0^2$ mass term. For $\zeta_\omega=0$, the vector shift is strictly positive, $+3m_\omega^2\omega_0^2/f_\chi^2$. For $\zeta_\omega>0$, the growing denominator $M_{\Omega,0}^2$ suppresses the mixing term so that the vector shift turns from positive to negative across $\zeta_\omega g_\omega^4\omega_0^2=6m_\omega^{*2}$, or equivalently $\tilde{n}_B=2\sqrt{6}\Phi^3$ in terms of $\tilde{n}_B\equiv\sqrt{\zeta_\omega}\,g_\omega^3 n_B/m_\omega^3$ [dashed curve in Fig.~\ref{fig:constraints}(b)]. At fixed $n_B>0$ and $\zeta_\omega>0$, sending $\Phi\to 0$ yields a finite vector energy $\mathcal{E}_\omega\to\frac{3}{4}(6/\zeta_\omega)^{1/3}n_B^{4/3}$ and a negative limiting curvature because $V_{\mathrm{CW}}''(\Phi f_\chi)\to 0$. (Static stability at nonvanishing spatial wavenumber $|\bm{k}|$ is noted in Appendix~\ref{app:PiV_Omega}.)

\subsection{Fixed-coupling ascending-branch constraint and Hartree topological-baryon model}\label{sec:branch}

A negative vector-curvature shift at prescribed small $\Phi$ does not by itself produce an equilibrium condensate $\Phi_{\mathrm{stat}}<1$: a physical ground state must also satisfy the first-derivative stationarity condition. Restricting attention within our truncated model to four explicit premises---(i)~fixed bare low-energy constants, (ii)~a homogeneous timelike mean field, (iii)~pure-vector baryon coupling $-g_\omega\Omega_\mu j_B^\mu$ with prescribed $j_B^0=n_B$, and (iv)~the Coleman--Weinberg potential Eq.~(\ref{eq:V_CW})---the classical energy density is $\mathcal{E}_{\mathrm{tot}}(\Phi)=V_{\mathrm{CW}}(\Phi f_\chi)+\mathcal{E}_\omega(\Phi,n_B)$, with constrained vector energy $\mathcal{E}_\omega=m_\omega^{*2}\omega_0^2/2+\zeta_\omega g_\omega^4\omega_0^4/8$. Because $\partial_\Phi\mathcal{E}_\omega=-m_\omega^2\Phi\omega_0^2<0$ (Appendix~\ref{app:OPE_omega}), stationarity $\partial_\Phi\mathcal{E}_{\mathrm{tot}}=0$ enforces
\begin{equation}
\frac{f_\chi V_{\mathrm{CW}}'(f_\chi\Phi)}{\Phi} = m_\chi^2 f_\chi^2 \Phi^2 \ln\Phi = m_\omega^2 \omega_0^2 > 0.
\label{eq:Phi_eq}
\end{equation}
Equation~(\ref{eq:Phi_eq}) imposes an exact ascending-branch constraint within the homogeneous ansatz. For all $0<\Phi<1$, the left-hand side is strictly negative while the right-hand side is strictly positive, ruling out any stationary solution in the descending region. For $\Phi>1$, the left-hand side increases strictly from zero to infinity while the right-hand side decreases monotonically with $\Phi$ along the vector constraint. At any fixed $n_B>0$, there is therefore a unique stationary solution $\Phi_{\mathrm{stat}}(n_B)>1$ that rises monotonically with density [solid curve in Fig.~\ref{fig:constraints}(b)] and retains strictly positive total curvature $m_\chi^{*2,\mathrm{eff}}>0$; although for $\zeta_\omega>0$ this ascending branch crosses $\tilde{n}_B=2\sqrt{6}\Phi^3$ at very high density ($u=\sqrt{6}$, $\Phi=e^{6/\lambda_{\mathrm{CW}}}$, e.g., $\tilde{n}_B\approx 441$ at $\lambda_{\mathrm{CW}}=4$), $V_{\mathrm{CW}}''-m_\omega^2\omega_0^2/f_\chi^2=m_\chi^2\Phi^2(1+2\ln\Phi)>0$ keeps the total curvature positive everywhere (Appendix~\ref{app:OPE_omega}).

This obstruction does not rely on the vanishing anomalous dimension of Eq.~(\ref{eq:V_CW}). Generalizing to the power-law potential $V_{\beta'}(\chi)$ ($\beta'>0$)~\cite{Crewther:2013vea,Li:2016uzn} replaces $\Phi^2\ln\Phi$ in Eq.~(\ref{eq:Phi_eq}) by $\Phi^2(\Phi^{\beta'}-1)/\beta'$, which stays strictly negative on $0<\Phi<1$ and strictly increasing on $\Phi>1$ (Appendix~\ref{app:OPE_omega}), leaving the ascending-branch constraint intact.

To obtain a descending condensate within pure-meson Scale-HLS, we relax premise~(ii) by realizing the baryon current dynamically through the reduced $\omega$--WZW coupling $\mathcal{L}_{\omega\text{-WZW}}=-g_\omega\Omega_\mu B^\mu$~\cite{Adkins:1983nw,Meissner:1986vu,Sutcliffe:2008sk,He:2015eua} (in the trivial sector at constant $\omega_0$, $B^0\equiv 0$ or prescribing $B^0=n_B$ recovers Eq.~(\ref{eq:Phi_eq})). Using a global topological section supporting odd winding number $N_B=1$, an isolated static soliton stabilized by Yang--Mills and $\omega$--WZW repulsion at any $\zeta_\omega\ge 0$ in a frozen uniform condensate $\Phi>0$ (neglecting local $\chi(\bm{x})$ backreaction) obeys an exact rescaling under $\tilde{\bm{x}}=\Phi\bm{x}$, $\tilde{\mathbb{V}}_i(\tilde{\bm{x}})=\mathbb{V}_i(\bm{x})/\Phi$, and $\tilde{\Omega}_0(\tilde{\bm{x}})=\Omega_0(\bm{x})/\Phi$ (Appendix~\ref{app:OPE_omega}), giving $M_B^*(\Phi)=\Phi M_B^{(0)}$ and $R_B^*(\Phi)=R_B^{(0)}/\Phi$. Adopting an effective Hartree mean-field functional with $\Omega_0(\bm{x})=\bar{\omega}_0+\delta\Omega_0(\bm{x})$ (dropping nonlinear fluctuation averages $\langle\delta\Omega_0^2\rangle,\langle\delta\Omega_0^3\rangle$ and subtracting soliton self-energies already counted in $M_B^{(0)}$) gives $\mathcal{E}_{\mathrm{tot}}^{\mathrm{eff}}=V_{\mathrm{CW}}(\Phi f_\chi)+\Phi M_B^{(0)} n_B+\mathcal{E}_\omega^{\mathrm{MF}}(\Phi,n_B)$, with $m_\omega^2\Phi^2\bar{\omega}_0+(\zeta_\omega/6)g_\omega^4\bar{\omega}_0^3=g_\omega n_B$. Stationarity within this Hartree functional replaces Eq.~(\ref{eq:Phi_eq}) by
\begin{equation}
m_\chi^2 f_\chi^2 \Phi^3 \ln\Phi = m_\omega^2 \Phi \bar{\omega}_0^2 - M_B^{(0)} n_B.
\label{eq:Phi_eq_WZW}
\end{equation}
Because $\partial_\Phi^2(\Phi M_B^{(0)} n_B)=0$, the effective dilaton curvature Eq.~(\ref{eq:mchi_eff}) and the vector sign boundary $\tilde{n}_B=2\sqrt{6}\Phi^3$ in Fig.~\ref{fig:constraints}(b) remain unchanged. Introducing $u\equiv\sqrt{\zeta_\omega}\,g_\omega^2\bar{\omega}_0/m_\omega^*$ and $\eta_B\equiv\sqrt{\zeta_\omega}\,g_\omega M_B^{(0)}/m_\omega$, the factor $\Phi^3$ cancels identically from Eq.~(\ref{eq:Phi_eq_WZW}), yielding the exact parametric stationary curve of the Hartree model:
\begin{equation}
\begin{aligned}
\Phi_{\mathrm{stat}}(u) &= \exp\!\left[\frac{u^2 - \eta_B(u + u^3/6)}{\lambda_{\mathrm{CW}}}\right], \\
\tilde{n}_B(u) &= \Phi_{\mathrm{stat}}^3(u)\left(u + \frac{u^3}{6}\right).
\end{aligned}
\label{eq:Phi_param}
\end{equation}
Implicit differentiation yields the identity $\dd\tilde{n}_B/\dd u=[(u^2+2)/(2\lambda_{\mathrm{CW}})]\Phi_{\mathrm{stat}}(u)(\zeta_\omega g_\omega^4 f_\chi^2/m_\omega^4)m_\chi^{*2,\mathrm{eff}}(u)$, so the fixed-density turning point $\dd\tilde{n}_B/\dd u=0$ coincides with $m_\chi^{*2,\mathrm{eff}}=0$ (Appendix~\ref{app:OPE_omega}). Along the entire parametric curve $u\in(0,\infty)$, $\Phi_{\mathrm{stat}}(u)<1$ holds if and only if $\eta_B>\sqrt{3/2}$, and $\dd\Phi_{\mathrm{stat}}/\dd u<0$ holds everywhere (except for a horizontal inflection at $\eta_B=\sqrt{2}$, $u=\sqrt{2}$) if and only if $\eta_B>\sqrt{2}$. Hence $\eta_B>\sqrt{3/2}$ and $\eta_B>\sqrt{2}$ serve as $\lambda_{\mathrm{CW}}$-independent sufficient conditions ensuring that the vacuum-connected local-minimum branch ($m_\chi^{*2,\mathrm{eff}}>0$) stays below unity and descends strictly monotonically up to its fixed-density scalar turning point [dash-dotted curve in Fig.~\ref{fig:constraints}(b) for $\lambda_{\mathrm{CW}}=4$, $\eta_B=1.45$; for small $\lambda_{\mathrm{CW}}$, the turning point can precede the derivative zero even below $\eta_B=\sqrt{2}$]. Here $\zeta_\omega>0$ reduces the fixed-$\Phi$ vector push from $\mathcal{O}(n_B^2/\Phi^3)$ (which at $\zeta_\omega=0$ crosses back through $\Phi=1$ at $n_B=m_\omega^2 M_B^{(0)}/g_\omega^2$) to sublinear $\mathcal{O}(\Phi n_B^{2/3})$ while activating the $\tilde{n}_B=2\sqrt{6}\Phi^3$ curvature boundary; nevertheless, for $\eta_B<\sqrt{3/2}$ (e.g., $\lambda_{\mathrm{CW}}=4$, $\eta_B=1$) a locally stable branch can still rebound above $\Phi=1$ at intermediate density (Appendix~\ref{app:OPE_omega}).

Three caveats bound this Hartree resolution. First, once density fluctuations are also allowed, variable-density thermodynamic convexity $\dd^2 e_{\min}/\dd\tilde{n}_B^2>0$ is stronger than fixed-density scalar stability $m_\chi^{*2,\mathrm{eff}}>0$ and vanishes slightly before the scalar turning point [Fig.~\ref{fig:constraints}(b)], while global ground-state determination requires full periodic-cell minimization and convex-hull analysis. Second, under strong soliton overlap at fixed cell size $L=n_B^{-1/3}$, the core gradient energy crosses over from $\Phi M_B^{(0)} n_B$ to $\propto F_\pi^2\Phi^2 n_B^{2/3}$, competing at the same $\Phi n_B^{2/3}$ power with $\zeta_\omega>0$ repulsion (Appendix~\ref{app:OPE_omega}). Third, combining Secs.~\ref{sec:OPE}--\ref{sec:branch}, a descending $\Phi(n_B)<1$ generated by soliton scaling does not by itself break homogeneous SIDR evolution: driving $(g^*,a^*,z_1-z_2)\to(0,1,0)$ and shifting the effective matching scale toward $\Lambda_{\mathrm{OPE}}$ (illustrated conditionally by $w_{\mathrm{OPE}}$ in Appendix~\ref{app:OPE_omega}) still requires independent density-dependent QCD matching data~\cite{Braun:2020ada,Zhang:2024iye,Xiong:2025jxq}.

\section{Summary}\label{sec:summary}

Formulating dense Scale-HLS on the gauge-invariant $\mathrm{U}(2)_V$ FMS physical basis with the single-term Coleman--Weinberg trace-anomaly potential eliminates direct two-point mixing between isovector and isoscalar currents at zero vector background while exposing exact constraints across low- and high-density regimes. At $\omega_0=0$ on a stable scalar background ($m_\chi^{*2}>0$) under constant-background $\overline{\mathrm{MS}}$ subtraction, the dilaton one-loop current correlators admit strictly transverse effective vertices and positive two-body cuts; the vector and axial dilaton continua remain threshold-split at finite $M_V^*$ even at $a^*=1$ and coincide pointwise only in the full VM limit $(a^*,g^*)\to(1,0)$ (with finite nonzero $F_\sigma^*$), while the $\mathrm{U}(1)_V$ quartic interaction induces a purely local pole shift. Separating constant-background SIDR from the $d=2$ Veltman pole prescription, identical dilaton quadratic divergences cancel in $a^*$, yielding the instantaneous on-shell zero-slope locus $\kappa_\chi=2(a^*-1)/(3a^*)$ through $(a^*,\kappa_\chi)=(2,1/3)$, where it lies tangent to the $I=0$ tree-level $\pi\pi\to\mathbb{V}_L\mathbb{V}_L$ cancellation line $\kappa_\chi=a^*/6$. At finite density, inverting the $(\tilde{\chi},\tilde{\Omega}_0,\tilde{\Omega}_L)$ mixing matrix yields the vector-curvature sign boundary $\tilde{n}_B=2\sqrt{6}\Phi^3$, yet fixed couplings with pure-vector baryon coupling lock the homogeneous stationary state onto a unique positive-curvature ascending branch $\Phi_{\mathrm{stat}}(n_B)>1$ (preserved under $\beta'>0$ power-law potentials). Realizing the baryon current through the reduced $\omega$--WZW coupling $-g_\omega\Omega_\mu B^\mu$ leaves all $\mathcal{O}(p^4)$ covariant correlators and homogeneous mixing kernels intact while yielding the isolated-soliton scaling $M_B^*(\Phi)=\Phi M_B^{(0)}$; the resulting Hartree functional admits a descending branch controlled by $\eta_B$ and $\lambda_{\mathrm{CW}}$, with $\zeta_\omega>0$ suppressing the fixed-$\Phi$ vector push to sublinear $\mathcal{O}(\Phi n_B^{2/3})$. Determining a complete VM crossover therefore centers on full periodic-cell soliton dynamics combined with independent density-dependent QCD matching data.

\begin{acknowledgments}
	The work of F.~L. was supported by the Special Youth Science and Technology Fund of Anhui University of Science and Technology (AUST) under Grant No.~2026JBQN0006, by the Scientific Research Foundation for Introduced Talents of AUST under Grant No.~2025yjrc0143, and by the National Natural Science Foundation of China (NSFC) under Grant No.~12547138. The work of X.~W. was supported by the Scientific Research Foundation for Introduced Talents of AUST under Grant No.~YJ20240001 and by the NSFC under Grants No.~12675170 and No.~12635010.
\end{acknowledgments}

\appendix

\section{\texorpdfstring{$\mathrm{U}(2)_V$}{U(2)V} FMS Basis and Feynman Rules}\label{app:U2_rules}

We work in Minkowskian signature $g_{\mu\nu}=\operatorname{diag}(+1,-1,-1,-1)$ and normalize the $\mathrm{U}(N_f)_V$ generators $T^A=(T^0,T^a)$ ($a=1,\dots,N_f^2-1$) by $T^0=\mathbf{1}_{N_f}/\sqrt{2N_f}$, $\Tr(T^A T^B)=\delta^{AB}/2$, and $[T^a,T^b]=if^{abc}T^c$, with $f^{acd}f^{bcd}=N_f\delta^{ab}$ and the central Abelian identities $[T^0,T^a]=0$ and $\Tr(T^0 T^a)=0$. While the $N_f$-dimensional Lie-algebra structure holds for general $N_f\ge 2$, the explicit two-flavor identities $T^a=\tau^a/2$, $T^0=\mathbf{1}_2/2$, $f^{abc}=\epsilon^{abc}$, and the $\mathrm{SU}(2)$ topological winding expansion below are specialized to $N_f=2$; furthermore, $\mathcal{V}_\mu^0$ couples to the flavor-singlet quark current, which differs from the unit baryon-number current $j_B^\mu$ by $N_c/2$.

In the FMS construction, we polarize the chiral coset variables as $\xi_{L,R}=U_\sigma^{\mathrm{U}(2)}\tilde{\xi}_{L,R}$, where $\tilde{\xi}_{R,L}=\exp(\pm i\pi/F_\pi)$ carry the physical pions $\pi=\pi^a T^a$ and $U_\sigma^{\mathrm{U}(2)}=\exp(i\sigma_0 T^0/F_{\sigma,0})\exp(i\sigma/F_\sigma)$ collects the $\mathrm{U}(2)_V$ St\"uckelberg fields ($\sigma=\sigma^a T^a$, $F_\sigma^2=a F_\pi^2$, $F_{\sigma,0}^2=a_\omega F_\pi^2$). Under a local hidden gauge transformation $h=e^{i\theta_0 T^0}h_{\mathrm{SU}}\in H_{\mathrm{local}}$ and global chiral transformation $(g_L,g_R)\in G_{\mathrm{global}}$ (inducing the nonlinear compensator $K(\pi,g_L,g_R)\in\mathrm{SU}(N_f)_V$ with $[T^0,K]=0$), the fields transform as
\begin{equation}
\begin{aligned}
\tilde{\xi}_{L,R} &\longrightarrow K\tilde{\xi}_{L,R}g_{L,R}^\dagger, \quad
U_\sigma^{\mathrm{U}(2)} \longrightarrow h U_\sigma^{\mathrm{U}(2)} K^\dagger, \\
V_\mu &\longrightarrow h_{\mathrm{SU}}V_\mu h_{\mathrm{SU}}^\dagger + \frac{i}{g}h_{\mathrm{SU}}\partial_\mu h_{\mathrm{SU}}^\dagger, \\
\omega_\mu &\longrightarrow \omega_\mu + \frac{1}{g_\omega}\partial_\mu\theta_0.
\end{aligned}
\end{equation}
Because $(i/g_\omega)e^{i\theta_0 T^0}\partial_\mu e^{-i\theta_0 T^0}=+(1/g_\omega)(\partial_\mu\theta_0)T^0$ cancels the shift $\sigma_0\to\sigma_0+F_{\sigma,0}\theta_0$, the dressed Proca composites
\begin{equation}
\begin{aligned}
\mathbb{V}_\mu &\equiv U_\sigma^\dagger V_\mu U_\sigma + \frac{i}{g}U_\sigma^\dagger\partial_\mu U_\sigma, \\
\Omega_\mu &\equiv \omega_\mu - \frac{1}{m_\omega}\partial_\mu\sigma_0,
\end{aligned}
\end{equation}
with $U_\sigma=\exp(i\sigma/F_\sigma)$ and $m_\omega=g_\omega F_{\sigma,0}$, are strictly $H_{\mathrm{local}}$ invariant. Because $\mathfrak{u}(2)_V=\mathfrak{su}(2)_V\oplus\mathfrak{u}(1)_V$ is non-simple, the Abelian parameters $(g_\omega,a_\omega)$ remain independent of $(g,a)$.

Coupling external sources $(\mathcal{V}_\mu,\mathcal{A}_\mu,\mathcal{V}_\mu^0)$ through the dressed covariant derivative
\begin{equation}
\begin{aligned}
D_\mu^{\mathbb{V},\Omega}\tilde{\xi}_{R,L} &= \partial_\mu\tilde{\xi}_{R,L} - i\bigl(g\mathbb{V}_\mu + g_\omega\Omega_\mu T^0\bigr)\tilde{\xi}_{R,L} \\
&\quad + i\tilde{\xi}_{R,L}\bigl(\mathcal{V}_\mu \pm \mathcal{A}_\mu + \mathcal{V}_\mu^0 T^0\bigr),
\end{aligned}
\end{equation}
the centrality of $T^0$ ensures that isoscalar fields cancel identically in the axial 1-form ($\hat{\alpha}_{\perp\mu}^{\mathbb{V},\Omega}=\hat{\alpha}_{\perp\mu}^{\mathbb{V}}\in\mathfrak{su}(N_f)$) and split orthogonally in the vector 1-form,
\begin{equation}
\hat{\alpha}_{\parallel\mu}^{\mathbb{V},\Omega} = \hat{\alpha}_{\parallel\mu}^{\mathbb{V}} + \bigl(\mathcal{V}_\mu^0 - g_\omega\Omega_\mu\bigr)T^0.
\end{equation}
Orthogonality under the flavor trace eliminates any direct bilinear mixing between $\mathbb{V}_\mu$ and $\Omega_\mu$, so at $\omega_0=0$ in an isospin-symmetric background the isovector and isoscalar currents share no direct two-point mixing. Moreover, at vanishing sources and vector fields, the pion kinetic action involves only $\partial_\mu U$ and the pion connection $\hat{\alpha}_{\parallel\mu}^{\mathbb{V}}|_{\mathbb{V}=0}=\mathcal{O}(\pi\partial\pi)$, neither of which contains $\partial_\mu\chi$; hence $G_{\chi\pi^a}=0$, although $\tilde{\chi}(\partial\hat{\pi})^2/f_\chi^*$ still couples pions to dilaton fluctuations and $\chi$ exchange connects the two flavor sectors in four-point processes. (The St\"uckelberg-dressed variables are constructed for nonzero vector masses, and the VM endpoint is approached as a limit.)

Expanding around a uniform fixed-density background $\chi=f_\chi^*+\tilde{\chi}$ ($f_\chi^*=\Phi f_\chi$; non-uniform $\Phi(x)$ generates additional gradient terms) and canonically normalizing $\hat{\pi}^a=\Phi\pi^a$ rescales the tree-level constants to $F_\pi^*=\Phi F_\pi$, $F_\sigma^{*2}=a^*F_\pi^{*2}$, $F_{\sigma,0}^{*2}=a_\omega^*F_\pi^{*2}$, $M_V^*=g^*F_\sigma^*$, and $m_\omega^*=g_\omega^*F_{\sigma,0}^*$:
\begin{equation}
\begin{aligned}
\mathcal{L}_{\mathrm{Scale\text{-}HLS}}^{\mathrm{U}(2)_V} &= \frac{1}{2}(\partial_\mu\tilde{\chi})^2 - V_{\mathrm{CW}}(f_\chi^*+\tilde{\chi}) + \mathcal{L}_{\mathrm{YM}}(\mathbb{V}) \\
&\quad - \frac{1}{4}\Omega_{\mu\nu}^2 + \frac{\zeta_\omega}{24}\bigl[(\mathcal{V}_\mu^0 - g_\omega^*\Omega_\mu)^2\bigr]^2 - g_\omega^*\Omega_\mu j_B^\mu \\
&\quad + \left(1 + \frac{\tilde{\chi}}{f_\chi^*}\right)^2\mathcal{L}_{\mathrm{mat}}^{\mathrm{U}(2)_V},
\end{aligned}
\end{equation}
where $\mathcal{L}_{\mathrm{YM}}(\mathbb{V})$ denotes the scale-invariant isovector Yang--Mills term~\cite{Lin:2026fms} (not multiplied by $(\chi/f_\chi)^2$) and the $\mathcal{O}(p^2)$ matter Lagrangian takes the form
\begin{equation}
\begin{aligned}
\mathcal{L}_{\mathrm{mat}}^{\mathrm{U}(2)_V} &= \frac{1}{2}(\partial_\mu\hat{\pi}^a + F_\pi^*\mathcal{A}_\mu^a)^2 + \frac{1}{2}F_\sigma^{*2}(\mathcal{V}_\mu^a - g^*\mathbb{V}_\mu^a)^2 \\
&\quad + \frac{1}{2}F_{\sigma,0}^{*2}(\mathcal{V}_\mu^0 - g_\omega^*\Omega_\mu)^2 \\
&\quad + \mathcal{L}_{\mathrm{HLS}}^{(3),\mathrm{mat}} + \mathcal{L}_{\mathrm{HLS}}^{(4),\mathrm{mat}},
\end{aligned}
\end{equation}
where $\mathcal{L}_{\mathrm{HLS}}^{(3,4),\mathrm{mat}}$ retain exclusively the matter-sector $\hat{\pi}/\mathbb{V}$ and external-source vertices of Ref.~\cite{Lin:2026fms} (excluding the pure-$\mathbb{V}$ Yang--Mills terms already in $\mathcal{L}_{\mathrm{YM}}$). Applying the Baker--Campbell--Hausdorff expansion in powers of $\hat{\pi}/F_\pi^*$ and taking positive functional variation $J_{\{V,A\},\mu}^a=+\delta S/\delta\{\mathcal{V},\mathcal{A}\}^{a,\mu}|_0$ and $J_{V,\mu}^0=+\delta S/\delta\mathcal{V}^{0,\mu}|_0$ (matching the conventions of Ref.~\cite{Lin:2026fms}; source vertices still follow from differentiating $iS$, leaving two-point correlators invariant under overall current-sign conventions), together with the kinetic-mixing counterterms $\frac{1}{2}g^*z_3\mathcal{V}_{\mu\nu}^a F^{\mathbb{V},a,\mu\nu}$ and $\frac{1}{2}g_\omega^*z_{3,\omega}\mathcal{V}_{\mu\nu}^0\Omega^{\mu\nu}$, gives the physical currents:
\begin{align}
J_{V,\mu}^a &= \left(1 + \frac{\tilde{\chi}}{f_\chi^*}\right)^2\biggl[-M_V^* F_\sigma^*\mathbb{V}_\mu^a + \left(1 - \frac{a^*}{2}\right)f^{abc}\hat{\pi}^b\partial_\mu\hat{\pi}^c \nonumber \\
&\quad - \frac{a^* g^*}{2}f^{abe}f^{cde}\hat{\pi}^b\hat{\pi}^c\mathbb{V}_\mu^d\biggr] - g^*z_3\partial^\nu F_{\nu\mu}^{\mathbb{V},a} + \dots, \\
J_{A,\mu}^a &= \left(1 + \frac{\tilde{\chi}}{f_\chi^*}\right)^2\biggl[F_\pi^*\partial_\mu\hat{\pi}^a + a^* g^* F_\pi^* f^{abc}\mathbb{V}_\mu^b\hat{\pi}^c \nonumber \\
&\quad + \left(\frac{a^*}{2} - \frac{2}{3}\right)\frac{1}{F_\pi^*}f^{abe}f^{cde}(\hat{\pi}^b\partial_\mu\hat{\pi}^c)\hat{\pi}^d\biggr] + \dots, \\
J_{V,\mu}^0 &= -\left(1 + \frac{\tilde{\chi}}{f_\chi^*}\right)^2 m_\omega^* F_{\sigma,0}^*\Omega_\mu \nonumber \\
&\quad - \frac{\zeta_\omega}{6}g_\omega^{*3}(\Omega_\nu\Omega^\nu)\Omega_\mu - g_\omega^*z_{3,\omega}\partial^\nu\Omega_{\nu\mu} + \dots.
\end{align}

Table~\ref{tab:SM_rules} summarizes the propagators and vertices at $\omega_0=0$ entering the diagrams of Fig.~\ref{fig:dilaton_omega_1loop}. Every operator in $\mathcal{L}_{\mathrm{mat}}^{\mathrm{U}(2)_V}$ multiplies $(1+\tilde{\chi}/f_\chi^*)^2$, so attaching one or two external $\tilde{\chi}$ legs simply scales the corresponding zero-dilaton vertex by $2/f_\chi^*$ or $2/f_\chi^{*2}$. With an outgoing pion carrying momentum $k$, the axial derivative yields $+ik_\mu$ and combines with the action factor $i$ into the real conversion vertex $-F_\pi^* q_\mu$; together with the axial seagull $iF_\pi^{*2}g_{\mu\nu}$, pion exchange reproduces the transverse tree correlator $\Pi_A^{(\mathrm{tree})}=F_\pi^{*2}/Q^2$. The modified propagators for $\omega_0\neq 0$ are derived in Appendix~\ref{app:PiV_Omega}.

\begin{table*}[htbp]
\centering
\caption{Propagators and selected source, dilaton, and isoscalar vertices at $\omega_0=0$ (momenta flow as indicated; $N_\Omega$ counts dynamical $\Omega_\mu$ legs in the last row, and $\tilde{\chi}^2$ vertices follow from multiplying the zero-dilaton quadratic couplings by $2/f_\chi^{*2}$).}
\label{tab:SM_rules}
\renewcommand{\arraystretch}{1.28}
\begin{tabular}{@{}ll@{}}
\toprule
Field / Vertex & Momentum-space expression \\
\midrule
$\mathbb{V}_\mu^a(k)$ Proca propagator & $-i\delta^{ab}(g_{\mu\nu} - k_\mu k_\nu/M_V^{*2})/(k^2 - M_V^{*2} + i\epsilon)$ \\
$\Omega_\mu(k)$ Proca propagator & $-i(g_{\mu\nu} - k_\mu k_\nu/m_\omega^{*2})/(k^2 - m_\omega^{*2} + i\epsilon)$ \\
$\hat{\pi}^a(k)$ / $\tilde{\chi}(k)$ scalar propagators & $i\delta^{ab}/(k^2 + i\epsilon)$ \quad / \quad $i/(k^2 - m_\chi^{*2} + i\epsilon)$ \\
$\mathcal{A}_\mu^a(q_{\mathrm{in}})\to\hat{\pi}^c$ / $\hat{\pi}^d\to\mathcal{A}_\nu^b(q_{\mathrm{out}})$ & $-F_\pi^* q_\mu\delta^{ac}$ \quad / \quad $+F_\pi^* q_\nu\delta^{db}$ \\
$\mathcal{A}_\mu^a(q_{\mathrm{in}})\,\tilde{\chi}\,\hat{\pi}^b(k_{\mathrm{out}})$ / $\mathcal{A}_\mu^a\,\mathcal{A}_\nu^b\,\tilde{\chi}^2$ & $-(2 F_\pi^*/f_\chi^*) k_\mu\delta^{ab}$ \quad / \quad $i(2F_\pi^{*2}/f_\chi^{*2})g_{\mu\nu}\delta^{ab}$ \\
$\tilde{\chi}\,\hat{\pi}^a(q_{\mathrm{in}})\,\hat{\pi}^b(k_{\mathrm{out}})$ / $\tilde{\chi}^2\,\hat{\pi}^a(q_{\mathrm{in}})\,\hat{\pi}^b(k_{\mathrm{out}})$ & $+(2i/f_\chi^*)(q\cdot k)\delta^{ab}$ \quad / \quad $+(2i/f_\chi^{*2})(q\cdot k)\delta^{ab}$ \\
$\tilde{\chi}\,\mathbb{V}_\mu^a\,\mathbb{V}_\nu^b$ / $\tilde{\chi}^2\,\mathbb{V}_\mu^a\,\mathbb{V}_\nu^b$ & $+2i(M_V^{*2}/f_\chi^*) g_{\mu\nu}\delta^{ab}$ \quad / \quad $+2i(M_V^{*2}/f_\chi^{*2}) g_{\mu\nu}\delta^{ab}$ \\
$\mathcal{V}_\mu^a\,\mathbb{V}_\nu^b$ / $\mathcal{V}_\mu^a\,\mathbb{V}_\nu^b\,\tilde{\chi}$ / $\mathcal{V}_\mu^a\,\mathbb{V}_\nu^b\,\tilde{\chi}^2$ & $-i M_V^* F_\sigma^* g_{\mu\nu}\delta^{ab}$ \quad / \quad $-i(2 M_V^* F_\sigma^*/f_\chi^*) g_{\mu\nu}\delta^{ab}$ \quad / \quad $-i(2 M_V^* F_\sigma^*/f_\chi^{*2}) g_{\mu\nu}\delta^{ab}$ \\
$\mathcal{V}_\mu^a\,\mathcal{V}_\nu^b\,\tilde{\chi}^2$ / $\mathcal{V}_\mu^0\,\mathcal{V}_\nu^0\,\tilde{\chi}^2$ & $+i(2F_\sigma^{*2}/f_\chi^{*2})g_{\mu\nu}\delta^{ab}$ \quad / \quad $+i(2F_{\sigma,0}^{*2}/f_\chi^{*2})g_{\mu\nu}$ \\
$\tilde{\chi}\,\Omega_\mu\,\Omega_\nu$ / $\tilde{\chi}^2\,\Omega_\mu\,\Omega_\nu$ & $+2i(m_\omega^{*2}/f_\chi^*) g_{\mu\nu}$ \quad / \quad $+2i(m_\omega^{*2}/f_\chi^{*2}) g_{\mu\nu}$ \\
$\mathcal{V}_\mu^0\,\Omega_\nu$ / $\mathcal{V}_\mu^0\,\Omega_\nu\,\tilde{\chi}$ / $\mathcal{V}_\mu^0\,\Omega_\nu\,\tilde{\chi}^2$ & $-i m_\omega^* F_{\sigma,0}^* g_{\mu\nu}$ \quad / \quad $-i(2 m_\omega^* F_{\sigma,0}^*/f_\chi^*) g_{\mu\nu}$ \quad / \quad $-i(2 m_\omega^* F_{\sigma,0}^*/f_\chi^{*2}) g_{\mu\nu}$ \\
Quartic $(\mathcal{V}^0 - g_\omega^*\Omega)^4$ vertex & $i(\zeta_\omega/3)(g_{\mu\nu}g_{\rho\sigma}+g_{\mu\rho}g_{\nu\sigma}+g_{\mu\sigma}g_{\nu\rho})(-g_\omega^*)^{N_\Omega}$ \\
\bottomrule
\end{tabular}
\end{table*}

\section{Dilaton One-Loop Axial Correlator \texorpdfstring{$\Pi_A^{(\tilde{\chi})}(Q^2)$}{Pi_A^(chi)(Q2)}}\label{app:PiA_chi}

At $\omega_0=0$ and in the chiral limit ($m_\pi^*=0$), we evaluate the axial two-point function $\Pi_{A,\mu\nu}^{ab}(q)=\delta^{ab}Q^2 P_{\mu\nu}^T(q)\Pi_A(Q^2)$ ($Q^2=-q^2>0$, $P_{\mu\nu}^T=g_{\mu\nu}-q_\mu q_\nu/q^2$) on the constrained background effective action with a stable scalar mode ($m_\chi^{*2}\equiv V_{\mathrm{CW}}''(\Phi f_\chi)>0$, i.e., $\Phi>e^{-1/3}$). Differentiating $W[\mathcal{V},\mathcal{A},\mathcal{V}^0]$ twice with respect to $\mathcal{A}_\mu^a$ automatically includes the two-source contact seagull alongside the $T^*$-ordered current product, while imposing the renormalized tadpole condition $\langle\tilde{\chi}\rangle=0$ reduces the $\mathcal{O}(p^4)$ dilaton contribution from $\frac{1}{2}(1+\tilde{\chi}/f_\chi^*)^2(\partial_\mu\hat{\pi}^a+F_\pi^*\mathcal{A}_\mu^a)^2$ strictly to bubble~(a) and the $\tilde{\chi}^2$ tadpole sum~(b) in Fig.~\ref{fig:dilaton_omega_1loop}.

For single-current emission $J_{A,\mu}^a(q)\to\hat{\pi}^b(k)\tilde{\chi}(q-k)$ with incoming momentum $q$ and outgoing pion momentum $k$, summing the direct $\mathcal{A}\tilde{\chi}\hat{\pi}$ contact vertex and the massless-pion pole graph yields
\begin{equation}
\begin{aligned}
\mathcal{M}_\mu^{\mathrm{eff},ab}(q;k) &= \left[-\frac{2F_\pi^*}{f_\chi^*}k_\mu + \frac{2F_\pi^*}{f_\chi^*}\frac{q_\mu(q\cdot k)}{q^2}\right]\delta^{ab} \\
&= -\frac{2F_\pi^*}{f_\chi^*}\delta^{ab} P_{\mu\alpha}^T(q)k^\alpha,
\end{aligned}
\end{equation}
which satisfies $q^\mu\mathcal{M}_\mu^{\mathrm{eff},ab}\equiv 0$ identically. Combining the left vertex with the conjugate right vertex (carrying opposite momentum flow) aggregates all four contact and pole pairings into bubble~(a):
\begin{equation}
\begin{aligned}
\Pi_{A,\mu\nu}^{(\mathrm{a}),ab}(q) &= \frac{4F_\pi^{*2}}{f_\chi^{*2}}\delta^{ab} P_{\mu\alpha}^T(q) P_{\nu\beta}^T(q) \\
&\quad \times \int\frac{\mu^{4-d}\dd^d k}{i(2\pi)^d}\,\frac{k^\alpha k^\beta}{k^2\bigl[(q-k)^2 - m_\chi^{*2}\bigr]}.
\end{aligned}
\end{equation}

Introducing a Feynman parameter $x\in[0,1]$ and shifting $k=\ell+xq$ yields the denominator $(\ell^2-\Delta_\chi(x)+i\epsilon)^2$ with $\Delta_\chi(x)=xm_\chi^{*2}+x(1-x)Q^2$. The transverse projectors annihilate terms proportional to $xq$, while symmetric Wick-rotated integration ($k^0=i k_{E4}$, $\ell^\alpha\ell^\beta\to -(g^{\alpha\beta}/d)\ell_E^2$) in $d=4-2\varepsilon$ dimensions gives
\begin{equation}
\int\frac{\mu^{4-d}\dd^d\ell}{i(2\pi)^d}\,\frac{\ell^\alpha\ell^\beta}{[\ell^2 - \Delta_\chi(x) + i\epsilon]^2} = \frac{1}{2}g^{\alpha\beta}A_0\bigl(\Delta_\chi(x)\bigr),
\end{equation}
where the scalar tadpole integral is normalized as
\begin{equation}
\begin{aligned}
A_0(\Delta) &\equiv \mu^{4-d}\int\frac{\dd^d k}{i(2\pi)^d}\,\frac{1}{k^2 - \Delta + i\epsilon} \\
&= \frac{\Delta}{(4\pi)^2}\left(\frac{1}{\bar{\epsilon}} + 1 - \ln\frac{\Delta}{\mu^2}\right) + \mathcal{O}(\varepsilon),
\end{aligned}
\end{equation}
with $1/\bar{\epsilon}=1/\varepsilon-\gamma_E+\ln(4\pi)$. Consequently, bubble~(a) reduces compactly to
\begin{equation}
\Pi_{A,\mu\nu}^{(\mathrm{a}),ab}(q) = \frac{2F_\pi^{*2}}{f_\chi^{*2}}\delta^{ab} P_{\mu\nu}^T(q)\int_0^1 \dd x\,A_0\bigl(\Delta_\chi(x)\bigr).
\end{equation}
Integrating $\int_0^1\dd x\,\Delta_\chi(x)=\frac{1}{2}m_\chi^{*2}+\frac{1}{6}Q^2$ isolates the UV pole cleanly into a $m_\chi^{*2}/Q^2$ pole divergence and a constant non-pole coefficient:
\begin{equation}
\begin{aligned}
\Pi_A^{(\mathrm{a})}(Q^2) &= \frac{F_\pi^{*2}}{(4\pi)^2 f_\chi^{*2}}\biggl[\left(\frac{m_\chi^{*2}}{Q^2} + \frac{1}{3}\right)\frac{1}{\bar{\epsilon}} \\
&\quad + \frac{2}{Q^2}\int_0^1 \dd x\,\Delta_\chi(x)\left(1 - \ln\frac{\Delta_\chi(x)}{\mu^2}\right)\biggr].
\end{aligned}
\end{equation}
Above threshold ($q^2=s+i\epsilon>m_\chi^{*2}$), the logarithm acquires the imaginary part $\operatorname{Im}\ln\Delta_\chi(-s-i\epsilon)=-\pi\,\theta[x(1-x)s-xm_\chi^{*2}]$, supported on $0<x<1-m_\chi^{*2}/s$. Evaluating $\int_0^{1-m_\chi^{*2}/s}\dd x\,[x(1-x)s-xm_\chi^{*2}]=\frac{s}{6}(1-m_\chi^{*2}/s)^3$ immediately establishes the positive $P$-wave spectral density of Eq.~(\ref{eq:ImPi_dilaton}),
\begin{equation}
\operatorname{Im}\Pi_A^{(\tilde{\chi}\hat{\pi})}(s) = \frac{F_\pi^{*2}}{48\pi f_\chi^{*2}}\left(1 - \frac{m_\chi^{*2}}{s}\right)^3\theta(s - m_\chi^{*2}).
\end{equation}

The remaining $\tilde{\chi}^2$ insertion from $\frac{1}{2}(\tilde{\chi}^2/f_\chi^{*2})(\partial_\mu\hat{\pi}^a+F_\pi^*\mathcal{A}_\mu^a)^2$ multiplies the pion kinetic term, both source--pion mixings, and the two-source seagull by $\langle\tilde{\chi}^2\rangle=-A_0(m_\chi^{*2})$. Eliminating the pion in the resulting quadratic functional sums the internal self-energy, external leg insertions, and two-source seagull of Fig.~\ref{fig:dilaton_omega_1loop}(b) into the strictly transverse tadpole
\begin{equation}
\Pi_{A,\mu\nu}^{(\mathrm{b}),ab}(q) = -\frac{F_\pi^{*2}}{f_\chi^{*2}}\delta^{ab} P_{\mu\nu}^T(q)\,A_0(m_\chi^{*2}).
\end{equation}
Because $2\int_0^1\dd x\,\Delta_\chi(x)-m_\chi^{*2}=Q^2/3$, adding~(a) and~(b) cancels the $m_\chi^{*2}/Q^2$ UV pole identically, leaving
\begin{equation}
\Pi_A^{(\tilde{\chi})}(Q^2)\Big|_{\mathrm{div}} = \frac{F_\pi^{*2}}{3(4\pi)^2 f_\chi^{*2}\bar{\epsilon}},
\end{equation}
so that dilaton loops induce zero logarithmic shift of $F_\pi^{*2}$ ($\delta F_\pi^{*2}|_{\tilde{\chi},\log}\equiv 0$) at fixed background. At small $Q^2$, expanding $\Delta_\chi(x)=xm_\chi^{*2}+\mathcal{O}(Q^2)$ with $-2\int_0^1\dd x\,x\ln x=1/2$ leaves a finite pion-pole shift $+F_\pi^{*2}m_\chi^{*2}/[2(4\pi)^2 f_\chi^{*2}Q^2]$ in this subtraction convention (which is absorbed into the physical $F_\pi^2(0)$ in Eq.~(\ref{eq:OPE_diff})). In the separate Veltman $d=2$ prescription ($A_0|_{d=2}=-I_2$), combining~(a) and~(b) yields $\Pi_A^{(\tilde{\chi})}|_{I_2}=-(F_\pi^{*2}/f_\chi^{*2})I_2/Q^2$.

\section{Vector Dilaton Correlator, Isoscalar Sector, and Finite-\texorpdfstring{$\omega_0$}{omega_0} Mixing}\label{app:PiV_Omega}

\subsection{Covariant vector and isoscalar correlators at $\omega_0=0$}

At $\omega_0=0$ on a stable background ($m_\chi^{*2}>0$), the parity-even vector bilinear functional reads $\frac{1}{2}(1+\tilde{\chi}/f_\chi^*)^2 F_\sigma^{*2}(\mathcal{V}_\mu^a-g^*\mathbb{V}_\mu^a)^2$ (with no $\mathcal{V}^a\tilde{\chi}\hat{\pi}^b$ vertex). Summing the direct $\mathcal{V}\mathbb{V}\tilde{\chi}$ contact vertex with internal $\mathbb{V}$ exchange produces a strictly transverse external conversion vertex:
\begin{equation}
\begin{aligned}
\Gamma_{V,\mu\alpha}^{\mathrm{eff},ac}(q) &= -i\frac{2M_V^* F_\sigma^*}{f_\chi^*}\delta^{ac}\biggl[g_{\mu\alpha} \\
&\quad + \frac{M_V^{*2}}{q^2 - M_V^{*2}}\left(g_{\mu\alpha} - \frac{q_\mu q_\alpha}{M_V^{*2}}\right)\biggr] \\
&= -i\frac{2M_V^* F_\sigma^*}{f_\chi^*}\delta^{ac}\frac{Q^2}{Q^2 + M_V^{*2}}\,P_{\mu\alpha}^T(q),
\end{aligned}
\end{equation}
guaranteeing $q^\mu\Pi_{V,\mu\nu}^{(\mathrm{c})}\equiv 0$ at arbitrary momentum. Contracting $\tilde{\chi}^2\to -A_0(m_\chi^{*2})$ in diagram~(d) shifts $F_\sigma^{*2}$ uniformly at fixed $g^{*2}$, preserving exact transversality as well.

Writing the internal Proca self-energy as $\Sigma_{\mathbb{V},\mu\nu}(q)=-\Sigma_{\mathbb{V}}^T(q^2)P_{\mu\nu}^T(q)-\Sigma_{\mathbb{V}}^L(q^2)P_{\mu\nu}^L(q)$, the $(\mathbb{V},\tilde{\chi})$ bubble reads
\begin{equation}
-i\Sigma_{\mathbb{V},\mu\nu}^{(\mathrm{c})}(q) = -i\frac{4M_V^{*4}}{f_\chi^{*2}}\left[g_{\mu\nu}J_0(q^2) - \frac{1}{M_V^{*2}}J_{\mu\nu}(q^2)\right],
\end{equation}
where $J_0$ and $J_{\mu\nu}$ are the scalar and tensor two-point integrals with denominators $D_1=k^2-M_V^{*2}+i\epsilon$ and $D_2=(q-k)^2-m_\chi^{*2}+i\epsilon$. Its transverse coefficient $J_{00}\equiv P_T^{\mu\nu}J_{\mu\nu}/(d-1)$ follows cleanly in two equivalent ways. Using Feynman parametrization ($k=\ell+xq$, $\Delta_V(x)=(1-x)M_V^{*2}+xm_\chi^{*2}-x(1-x)q^2$) and Wick-rotated integration yields $J_0=\int_0^1\dd x\,A_0'(\Delta_V(x))$ and $J_{00}=\frac{1}{2}\int_0^1\dd x\,A_0(\Delta_V(x))$. Alternatively, contracting $g^{\mu\nu}J_{\mu\nu}=A_0(m_\chi^{*2})+M_V^{*2}J_0$ and reducing $2q\cdot k=D_1-D_2+q^2+M_V^{*2}-m_\chi^{*2}$ inside $(q^\mu q^\nu/q^2)J_{\mu\nu}$ gives the algebraic Passarino--Veltman identity
\begin{equation}
\begin{aligned}
J_{00}(q^2) &= -\frac{\lambda}{4(d-1)q^2}J_0(q^2) \\
&\quad + \frac{1}{4(d-1)}\bigl[A_0(M_V^{*2}) + A_0(m_\chi^{*2})\bigr] \\
&\quad + \frac{M_V^{*2} - m_\chi^{*2}}{4(d-1)q^2}\bigl[A_0(M_V^{*2}) - A_0(m_\chi^{*2})\bigr],
\end{aligned}
\end{equation}
where $\lambda=(q^2+M_V^{*2}-m_\chi^{*2})^2-4q^2M_V^{*2}$. Either form confirms that in $d=4-2\varepsilon$ dimensions all kinematic $1/q^2$ poles cancel identically in the UV residue, giving $J_{00}|_{\mathrm{div}}=[(M_V^{*2}+m_\chi^{*2})/4-q^2/12]/[(4\pi)^2\bar{\epsilon}]$.

The $\tilde{\chi}^2$ tadpole from $\frac{1}{2}(M_V^{*2}/f_\chi^{*2})\tilde{\chi}^2\mathbb{V}_\mu^a\mathbb{V}^{a,\mu}$ (symmetry factor $1/2$) gives
\begin{equation}
-i\Sigma_{\mathbb{V},\mu\nu}^{(\mathrm{d})}(q) = -i\frac{M_V^{*2}}{f_\chi^{*2}}\,g_{\mu\nu}\,A_0(m_\chi^{*2}),
\end{equation}
fixing $\Sigma_{\mathbb{V}}^{T,(\mathrm{d})}=-(M_V^{*2}/f_\chi^{*2})A_0(m_\chi^{*2})$. Adding~(c) and~(d), the $m_\chi^{*2}$ divergence cancels identically:
\begin{equation}
\begin{aligned}
\Sigma_{\mathbb{V}}^{T,(\tilde{\chi})}(q^2) &= -\frac{M_V^{*2}}{f_\chi^{*2}}A_0(m_\chi^{*2}) - \frac{4M_V^{*4}}{f_\chi^{*2}}\left(J_0 - \frac{J_{00}}{M_V^{*2}}\right), \\
\Sigma_{\mathbb{V}}^{T,(\tilde{\chi})}(q^2)\Big|_{\mathrm{div}} &= -\frac{M_V^{*2}}{(4\pi)^2 f_\chi^{*2}\bar{\epsilon}}\left(3M_V^{*2} + \frac{q^2}{3}\right).
\end{aligned}
\end{equation}
Attaching both transverse conversion factors and the external tadpoles yields
\begin{equation}
\begin{aligned}
\Pi_V^{(\tilde{\chi})}(Q^2) &= \frac{F_\sigma^{*2}}{f_\chi^{*2}}\,\frac{Q^2}{(Q^2 + M_V^{*2})^2} \\
&\quad \times \bigl[4J_{00} - A_0(m_\chi^{*2}) - 4M_V^{*2}J_0\bigr],
\end{aligned}
\end{equation}
whose $d=4$ UV pole reproduces Eq.~(\ref{eq:PiV_chi_div}) directly. Above threshold ($s>(M_V^*+m_\chi^*)^2$), the branch cut $\Delta_V(x)<0$ spans $x\in[(s+M_V^{*2}-m_\chi^{*2}-\sqrt{\lambda})/(2s),(s+M_V^{*2}-m_\chi^{*2}+\sqrt{\lambda})/(2s)]$; integrating $-\pi/(4\pi)^2$ and $\pi\Delta_V(x)/[2(4\pi)^2]$ over this interval produces $\operatorname{Im}J_0=\sqrt{\lambda}/(16\pi s)$ and $\operatorname{Im}J_{00}=-\lambda^{3/2}/(192\pi s^2)$, establishing the positive continuum spectral density in Eq.~(\ref{eq:ImPi_dilaton}):
\begin{equation}
\begin{aligned}
\operatorname{Im}\Pi_V^{(\tilde{\chi}\mathbb{V})}(s) &= \frac{F_\sigma^{*2}}{48\pi f_\chi^{*2}}\,\frac{\sqrt{\lambda}\,(\lambda/s + 12M_V^{*2})}{(s - M_V^{*2})^2} \\
&\quad \times \theta\!\left(s - (M_V^* + m_\chi^*)^2\right).
\end{aligned}
\end{equation}
As $M_V^*\to 0$ at fixed $Q^2>0$, $M_V^{*2}J_0\to 0$ and $4J_{00}\to 2\int_0^1\dd x\,A_0(\Delta_\chi(x))$, collapsing $\Pi_V^{(\tilde{\chi})}$ pointwise onto $\Pi_A^{(\tilde{\chi})}$ (including the local tadpole) whenever $F_\sigma^{*2}/f_\chi^{*2}\to F_\pi^{*2}/f_\chi^{*2}$. Note that at the marginal CW inflection boundary $m_\chi^*\to 0$ with $M_V^*>0$, the vector threshold degenerates to $s\downarrow M_V^{*2}$ and exhibits a $12M_V^{*2}/(s-M_V^{*2})$ infrared singularity, underscoring why covariant spectral comparisons require $m_\chi^*>0$. At large $s$ with finite $M_V^*$ and $m_\chi^*>0$, expanding the normalized vector spectral ratio gives
\begin{equation}
\begin{aligned}
\frac{\sqrt{\lambda}\,(\lambda/s + 12M_V^{*2})}{(s - M_V^{*2})^2} &= 1 + \frac{11M_V^{*2} - 3m_\chi^{*2}}{s} \\
&\quad + \frac{12M_V^{*4} - 18M_V^{*2}m_\chi^{*2} + 3m_\chi^{*4}}{s^2} \\
&\quad + \mathcal{O}(s^{-3}),
\end{aligned}
\end{equation}
compared with $1-3m_\chi^{*2}/s+3m_\chi^{*4}/s^2+\mathcal{O}(s^{-3})$ in the axial channel, proving that $a^*=1$ alone leaves mass-suppressed logarithms at finite $M_V^*$. In the Veltman $d=2$ prescription ($J_0$ finite, $J_{00}|_{d=2}=-I_2/2$), we obtain $\Pi_V^{(\tilde{\chi})}|_{I_2}=-(F_\sigma^{*2}/f_\chi^{*2})[z/(1+z)]^2 I_2/Q^2$.

In the Abelian $\mathrm{U}(1)_V$ sector at $\omega_0=0$, diagrams~(e) and~(f) follow from~(c) and~(d) under $(M_V^*,F_\sigma^*,g^*)\to(m_\omega^*,F_{\sigma,0}^*,g_\omega^*)$. For the quartic tadpole~(g), contracting two quantum $\Omega_\mu$ fields inside $\frac{\zeta_\omega}{24}[(\mathcal{V}_\mu^0-g_\omega^*\Omega_\mu)^2]^2$ via $\langle\Omega_\alpha\Omega_\beta\rangle_{\mathrm{loop}}=\frac{d-1}{d}g_{\alpha\beta}A_0(m_\omega^{*2})$ multiplies $2(\mathcal{V}^0-g_\omega^*\Omega)^2\langle\Omega^2\rangle+4(\mathcal{V}_\alpha^0-g_\omega^*\Omega_\alpha)(\mathcal{V}_\beta^0-g_\omega^*\Omega_\beta)\langle\Omega^\alpha\Omega^\beta\rangle$ by $\zeta_\omega g_\omega^{*2}/24$, yielding a purely local shift of $F_{\sigma,0}^{*2}$ at fixed $g_\omega^*$:
\begin{equation}
\begin{aligned}
\delta\mathcal{L}_{\Omega,\mathrm{eff}}^{(\zeta_\omega)} &= \frac{1}{2}\,\delta F_{\sigma,0}^{2,\mathrm{loop}}(\mathcal{V}_\mu^0 - g_\omega^*\Omega_\mu)^2, \\
\delta F_{\sigma,0}^{2,\mathrm{loop}} &= \frac{(d-1)(d+2)}{6d}\,\zeta_\omega g_\omega^{*2} A_0(m_\omega^{*2}).
\end{aligned}
\end{equation}
The prefactor evaluates to $3/4-3\varepsilon/8+\mathcal{O}(\varepsilon^2)$ in $d=4-2\varepsilon$ and $1/3$ at $d=2$. Varying $F_{\sigma,0}^{*2}/(Q^2+g_\omega^{*2}F_{\sigma,0}^{*2})$ at fixed $g_\omega^*$ produces
\begin{equation}
\Pi_\Omega^{(\mathrm{g})}(Q^2) = \frac{Q^2\,\delta F_{\sigma,0}^{2,\mathrm{loop}}}{(Q^2 + m_\omega^{*2})^2},
\end{equation}
which yields the second line of Eq.~(\ref{eq:PiOmega_div}) at $d=4$ and $-(\zeta_\omega g_\omega^{*2}/3)[z_\omega/(1+z_\omega)]^2 I_2/Q^2$ at $d=2$, with no two-particle cut. Under standard chiral counting ($\mathcal{V}_\mu^0-g_\omega^*\Omega_\mu=\mathcal{O}(p)$), this single-quartic insertion starts at $\mathcal{O}(p^6)$ in the generating functional.

\subsection{Finite-$\omega_0$ mixing kernel, isovector UV tail, and anisotropic singlet bubble}

Expanding around a homogeneous timelike background $\Omega_\mu=\omega_0 u_\mu+\tilde{\Omega}_\mu$ ($u^\mu=(1,\bm{0})$) at fixed $n_B$ and fixed bare couplings breaks Lorentz invariance: the mass term couples $\tilde{\chi}$ to $\tilde{\Omega}_0$, while the Maxwell term couples $\tilde{\Omega}_0$ to the longitudinal mode $\tilde{\Omega}_L=\hat{\bm{k}}\cdot\tilde{\bm{\Omega}}$. The two spatially transverse modes decouple with eigenvalue $k^2-M_{\Omega,s}^2$. Writing $m_{\chi,0}^{*2}\equiv V_{\mathrm{CW}}''(\Phi f_\chi)-m_\omega^2\omega_0^2/f_\chi^2$ and $C_{\chi\Omega}\equiv 2m_\omega^2\Phi\omega_0/f_\chi$, the Minkowskian quadratic kernel in the basis $(\tilde{\chi},\tilde{\Omega}_0,\tilde{\Omega}_L)$ reads
\begin{equation}
\mathcal{M}_{\chi\Omega} = \begin{pmatrix}
k^2 - m_{\chi,0}^{*2} & C_{\chi\Omega} & 0 \\
C_{\chi\Omega} & \bm{k}^2 + M_{\Omega,0}^2 & -k_0|\bm{k}| \\
0 & -k_0|\bm{k}| & k_0^2 - M_{\Omega,s}^2
\end{pmatrix},
\end{equation}
with $M_{\Omega,0}^2=m_\omega^{*2}+\zeta_\omega g_\omega^4\omega_0^2/2$ and $M_{\Omega,s}^2=m_\omega^{*2}+\zeta_\omega g_\omega^4\omega_0^2/6$. Because the determinant of the lower-right $2\times 2$ vector block is $M_{\Omega,0}^2 k_0^2-M_{\Omega,s}^2\bm{k}^2-M_{\Omega,0}^2 M_{\Omega,s}^2$, taking its Schur complement yields the exact inverse scalar propagator (with Feynman factor $i$ removed):
\begin{equation}
\begin{aligned}
D_{\tilde{\chi}\tilde{\chi}}^{-1}(k_0,\bm{k}) &= k^2 - V_{\mathrm{CW}}''(\Phi f_\chi) + \frac{m_\omega^2\omega_0^2}{f_\chi^2} \\
&\quad - \frac{C_{\chi\Omega}^2\,(k_0^2 - M_{\Omega,s}^2)}{M_{\Omega,0}^2 k_0^2 - M_{\Omega,s}^2\bm{k}^2 - M_{\Omega,0}^2 M_{\Omega,s}^2}.
\end{aligned}
\label{eq:app_D_chi_omega}
\end{equation}
At $k_0=0$ and $\bm{k}=\bm{0}$, $-D_{\tilde{\chi}\tilde{\chi}}^{-1}(0,\bm{0})$ directly yields the static curvature Eq.~(\ref{eq:mchi_eff}). At $k_0=0$ and nonvanishing spatial wavenumber $|\bm{k}|$, Eq.~(\ref{eq:app_D_chi_omega}) gives $-D_{\tilde{\chi}\tilde{\chi}}^{-1}(0,\bm{k})=\bm{k}^2+V_{\mathrm{CW}}''(\Phi f_\chi)-m_\omega^2\omega_0^2/f_\chi^2+C_{\chi\Omega}^2/(\bm{k}^2+M_{\Omega,0}^2)$; when $|C_{\chi\Omega}|>M_{\Omega,0}^2$, the minimum of this static dispersion shifts to finite momentum $\bm{k}^2=|C_{\chi\Omega}|-M_{\Omega,0}^2$ with curvature lowered by $(|C_{\chi\Omega}|-M_{\Omega,0}^2)^2/M_{\Omega,0}^2$, so stability against inhomogeneous condensation requires verifying positivity across EFT wavenumbers.

After Wick rotation ($k_0=iK_4$, $K_4=K\cos\theta_E$), the large-$K$ expansion reads $D_{\tilde{\chi}\tilde{\chi}}^E=K^{-2}-\bigl[V_{\mathrm{CW}}''(\Phi f_\chi)+(m_\omega^2\omega_0^2/f_\chi^2)\mathcal{K}(\theta_E)\bigr]K^{-4}+\mathcal{O}(K^{-6})$, where
\begin{equation}
\mathcal{K}(\theta_E) \equiv -1 + \frac{4m_\omega^{*2}\cos^2\theta_E}{M_{\Omega,0}^2\cos^2\theta_E + M_{\Omega,s}^2\sin^2\theta_E}.
\end{equation}
Averaging over the four-dimensional sphere with normalized measure $\frac{2}{\pi}\sin^2\theta_E\,\dd\theta_E$ gives $\langle\cos^2\theta_E/[M_{\Omega,0}^2\cos^2\theta_E+M_{\Omega,s}^2\sin^2\theta_E]\rangle_{S^3}=(M_{\Omega,0}+M_{\Omega,s})^{-2}$, leading to
\begin{equation}
\begin{aligned}
\langle\mathcal{K}\rangle_{S^3} &= -1 + \frac{4m_\omega^{*2}}{(M_{\Omega,0} + M_{\Omega,s})^2}, \\
\langle\mathcal{K}\cos^2\theta_E - \frac{1}{3}\mathcal{K}\sin^2\theta_E\rangle_{S^3} &= \frac{8m_\omega^{*2}M_{\Omega,s}}{3(M_{\Omega,0} + M_{\Omega,s})^3}.
\end{aligned}
\end{equation}
Notice that the second combination equals $1/3$ at $\omega_0=0$ and receives $\zeta_\omega$-dependent corrections starting at $\mathcal{O}(\omega_0^2)$. Combining the $K^\alpha K^\beta$ isovector bubble integrand with the tadpole shift $\langle\mathcal{K}\rangle_{S^3}\delta_{\alpha\beta}$ multiplies the common background prefactor $m_\omega^2\omega_0^2/f_\chi^2$ by $4\langle\hat{K}_\alpha\hat{K}_\beta\mathcal{K}\rangle_{S^3}-\delta_{\alpha\beta}\langle\mathcal{K}\rangle_{S^3}$, yielding the anisotropic traceless tensor
\begin{equation}
\frac{m_\omega^2\omega_0^2}{f_\chi^2}\,\frac{8m_\omega^{*2}M_{\Omega,s}}{3(M_{\Omega,0} + M_{\Omega,s})^3}\,P_{\mu\alpha}^T(4u_\alpha u_\beta - \delta_{\alpha\beta})P_{\beta\nu}^T.
\end{equation}
Its trace vanishes identically before transverse projection and evaluates to $1-4(u\cdot q)^2/q^2$ after projection, vanishing smoothly as $\omega_0\to 0$; this UV pole signals an in-medium anisotropic counterterm rather than independently determining renormalized temporal and spatial decay constants. For the zero-derivative one-loop Euclidean effective potential of this $(\tilde{\chi},\tilde{\Omega}_\mu)$ sector at $\zeta_\omega=0$, expanding $\frac{1}{2}\Tr\ln\mathcal{M}_{\chi\Omega}^E$ via $\langle(4\cos^2\theta_E-1)^2\rangle_{S^3}=1$ and adding the three vector polarizations isolates the UV pole
\begin{equation}
\begin{aligned}
\mathcal{V}_{1,\mathrm{div}}\Big|_{\zeta_\omega=0} &= -\frac{1}{4(4\pi)^2\bar{\epsilon}}\biggl[3m_\omega^{*4} + V_{\mathrm{CW}}''^2 \\
&\quad + \left(\frac{m_\omega^2\omega_0^2}{f_\chi^2}\right)^2 - 6m_\omega^{*2}\frac{m_\omega^2\omega_0^2}{f_\chi^2}\biggr],
\end{aligned}
\end{equation}
which at $\omega_0=0$ recovers the counting of one scalar and three degenerate vector polarizations.

In the singlet sector, retaining the $\mathcal{O}(p^4)$ quartic vertex $\frac{\zeta_\omega}{24}[(\mathcal{V}_\mu^0-g_\omega^*\Omega_\mu)^2]^2$ around $\Omega_\mu=\omega_0 u_\mu+\tilde{\Omega}_\mu$ (where the background shifts $\mathcal{V}_\mu^0-g_\omega^*\Omega_\mu\to -g_\omega^*\omega_0 u_\mu+\mathcal{V}_\mu^0-g_\omega^*\tilde{\Omega}_\mu$) generates background-induced cubic vertices coupling one external spatial source $\mathcal{V}_i^0$ ($i\perp u$) to two dynamical $\tilde{\Omega}_\alpha,\tilde{\Omega}_\beta$ lines with strength $\Gamma_{i;\alpha\beta}=(\zeta_\omega g_\omega^{*3}\omega_0/3)(u_\alpha\delta_{i\beta}+u_\beta\delta_{i\alpha})$ (carrying $g_\omega^{*4}\omega_0$ if the external leg is $\tilde{\Omega}_i$). Choosing $i\perp u,q$ (while $i\parallel q$ maps onto $q\parallel u$ by symmetry of the internal vertex under $u\leftrightarrow e_i$), contracting two Euclidean Proca propagators $G^E_{\alpha\beta}(K)=(\delta_{\alpha\beta}+K_\alpha K_\beta/m_\omega^{*2})/(K^2+m_\omega^{*2})$ in the one-particle-irreducible bubble produces $[G^E_{00}(K)G^E_{ii}(K+q)+G^E_{ii}(K)G^E_{00}(K+q)+2G^E_{0i}(K)G^E_{0i}(K+q)]$. Shifting $\ell=K+yq$ with $\Delta_\omega=m_\omega^{*2}+y(1-y)q_E^2$ yields the polynomial numerator coefficients $1,-2\Delta_\omega,3\Delta_\omega^2$ for $1,\ell^2,\ell^4$ in units of $1/[(4\pi)^2\bar{\epsilon}]$; integrating $y\in[0,1]$ isolates the anisotropic UV poles in units of $-\frac{1}{2}(\zeta_\omega g_\omega^{*3}\omega_0/3)^2/[(4\pi)^2\bar{\epsilon}]$:
\begin{equation}
\begin{aligned}
q \parallel u &: \quad \frac{1}{2} + \frac{q_E^2}{3m_\omega^{*2}}, \\
q \perp u &: \quad \frac{1}{2} - \frac{q_E^2}{6m_\omega^{*2}} + \frac{q_E^4}{60m_\omega^{*4}},
\end{aligned}
\end{equation}
with an isotropic $+13/4$ constant from the accompanying $\mathcal{V}_i^0\mathcal{V}_i^0\tilde{\Omega}^2$ seagull contraction (giving $15/4$ in both directions at $q_E=0$ while leaving all momentum-dependent residues unchanged). Analytic continuation back to the real Minkowskian timelike background flips the overall sign of $\omega_0^2$. Because this two-quartic bubble enters at $\mathcal{O}(p^8)$ in the generating functional (and constitutes only a subset of $\mathcal{O}(p^8)$ diagrams), vacuum two-point counterterms do not by themselves renormalize a resummed finite-$\omega_0$ singlet response; corresponding higher-derivative local operators must be supplied at that order.

\section{SIDR Expansion, Coupled \texorpdfstring{$\mathrm{U}(2)_V$}{U(2)V} RGEs, and \texorpdfstring{$I=0$}{I=0} Scattering Tangency}\label{app:SIDR_RGE}

\subsection{Constant-background SIDR, off-shell poles, and coupled RGEs}

In $d=4-2\varepsilon$ dimensions, the compensator $\chi$ has engineering dimension $1-\varepsilon$, so the scale-invariant subtraction scale reads $\mu(\chi)=\tilde{\mu}(\chi/f_\chi)^{1/(1-\varepsilon)}$ with $\tilde{\mu}=\mu(f_\chi)$. On a uniform background $\chi=\Phi f_\chi$ ($\Phi>0$), multiplying a simple $1/\bar{\epsilon}$ pole of residue $C_0$ by $[\mu(\Phi f_\chi)/\tilde{\mu}]^{2\varepsilon}=\exp[2\varepsilon\ln\Phi/(1-\varepsilon)]=1+2\varepsilon\ln\Phi+\mathcal{O}(\varepsilon^2)$ shifts the finite part by $+2C_0\ln\Phi$ (which cancels against $-2C_0\ln\Phi$ in ordinary $\overline{\mathrm{MS}}$ logarithms whenever masses rescale uniformly by $\Phi$). If $\mu(\chi)$ is promoted to a fluctuating-field operator (e.g., in $\mu(\chi)^{2\varepsilon}V(\chi)$), differentiating $\mu(\chi)^{2\varepsilon}$ introduces $\mathcal{O}(\varepsilon)$ evanescent vertices yielding finite local shifts when multiplying simple poles~\cite{Ghilencea:2016ckm}; furthermore, $\Phi^{2\varepsilon/(1-\varepsilon)}$ carries an essential singularity at $\varepsilon=1$ ($d=2$) for $\Phi\neq 1$. Accordingly, all four-dimensional current correlators here are renormalized in constant-background $\overline{\mathrm{MS}}$ with $\langle\tilde{\chi}\rangle=0$, while quadratic power divergences are extracted separately via the $d=2$ Veltman pole ($A_0|_{d=2}=-I_2$, $I_2=\Lambda^2/(4\pi)^2$) after fixing the four-dimensional background scale.

Before eliminating the isovector field $\mathbb{V}_\mu$, the off-shell $(\mathbb{V},\tilde{\chi})$ bubble plus $\tilde{\chi}^2$ tadpole in Appendices~\ref{app:PiA_chi}--\ref{app:PiV_Omega} yields the quadratic UV pole kernel in the combination $\mathcal{B}_\mu^a\equiv\mathcal{V}_\mu^a-g^*\mathbb{V}_\mu^a$:
\begin{equation}
\frac{F_\sigma^{*2}}{2(4\pi)^2 f_\chi^{*2}\bar{\epsilon}}\,\mathcal{B}^{a,\mu}\!\left(\frac{Q^2}{3}P_{\mu\nu}^T(q) - 3M_V^{*2}g_{\mu\nu} + q_\mu q_\nu\right)\!\mathcal{B}^{a,\nu},
\end{equation}
where the longitudinal $+q_\mu q_\nu$ term arises from $J_{11}|_{\mathrm{div}}=(4\int_0^1 x^2\dd x)/[4(4\pi)^2\bar{\epsilon}]=1/[3(4\pi)^2\bar{\epsilon}]$ combining with $(Q^2/3)P_{\mu\nu}^T=(q_\mu q_\nu-q^2 g_{\mu\nu})/3$. Substituting the tree-level source equation $q\cdot\mathcal{B}^a=0$ eliminates the longitudinal $+q_\mu q_\nu$ piece (leaving a strictly transverse $Q^2/3$ kinetic shift for $(\mathcal{V}_\mu^a-g^*\mathbb{V}_\mu^a)_T^2$ and $-3M_V^{*2}$ mass shift, matching Ref.~\cite{Lin:2026fms}'s transverse 1PI decomposition), while off-shell renormalization absorbs $+q_\mu q_\nu$ via longitudinal equation-of-motion operators. Reading off the coefficients of $\mathcal{V}^2$, $\mathcal{V}\mathbb{V}$, $\mathbb{V}^2$, $\mathcal{A}^2$, and $F_\sigma^{*2}$ and adding the standard pure-meson HLS poles~\cite{Harada:2000at,Harada:2003jx,Lin:2026fms} gives the coupled logarithmic RGEs (with $\kappa_\chi\equiv F_\pi^{*2}/f_\chi^{*2}$):
\begin{equation}
\begin{aligned}
\mu\frac{\dd z_1}{\dd\mu} &= \frac{1}{(4\pi)^2}\left(N_f\frac{5 - 4a^* + a^{*2}}{24} + \frac{a^*}{3}\kappa_\chi\right), \\
\mu\frac{\dd z_2}{\dd\mu} &= \frac{1}{(4\pi)^2}\left(N_f\frac{a^*}{12} + \frac{1}{3}\kappa_\chi\right), \\
\mu\frac{\dd z_3}{\dd\mu} &= \frac{1}{(4\pi)^2}\left(N_f\frac{1 + 2a^* - a^{*2}}{12} - \frac{2a^*}{3}\kappa_\chi\right), \\
\mu\frac{\dd g^{*2}}{\dd\mu} &= -\frac{g^{*4}}{(4\pi)^2}\left(N_f\frac{87 - a^{*2}}{12} - \frac{2a^*}{3}\kappa_\chi\right),
\end{aligned}
\end{equation}
which verify $\mu\,\dd(z_1-z_2)/\dd\mu=(a^*-1)[N_f(a^*-5)/24+\kappa_\chi/3]/(4\pi)^2=c_0/(4\pi)^2$ in direct agreement with Eq.~(\ref{eq:c_coeff}) of Appendix~\ref{app:OPE_omega}.

In the separate Veltman $d=2$ prescription~\cite{Veltman:1980mj,Harada:2000at}, Appendices~\ref{app:PiA_chi}--\ref{app:PiV_Omega} give dilaton quadratic residues $-\kappa_\chi I_2/Q^2$ in $\Pi_A$ and $-a^*\kappa_\chi[z/(1+z)]^2 I_2/Q^2$ in $\Pi_V$, summing with the pure-meson residues~\cite{Harada:2000at,Lin:2026fms} to yield, for $N_f=2$ with $X(\mu)\equiv\mu^2/F_\pi^{*2}(\mu)$,
\begin{equation}
\begin{aligned}
\mu\frac{\dd F_\pi^{*2}}{\dd\mu} &= \frac{F_\pi^{*2}}{(4\pi)^2}\bigl[3a^{*2}g^{*2} + 2(2 - a^*)X(\mu) + 2\kappa_\chi X(\mu)\bigr], \\
\mu\frac{\dd F_\sigma^{*2}}{\dd\mu} &= \frac{F_\sigma^{*2}}{(4\pi)^2}\biggl[3g^{*2}(1 + 2a^*\kappa_\chi) \\
&\quad + \frac{1 + a^{*2}}{a^*}X(\mu) + 2\kappa_\chi X(\mu)\biggr].
\end{aligned}
\end{equation}
Forming $a^*\,\dd\ln(F_\sigma^{*2}/F_\pi^{*2})/\dd\ln\mu$ cancels the identical $+2\kappa_\chi X(\mu)/(4\pi)^2$ terms and yields Eq.~(\ref{eq:rge_a}), while $\kappa_\chi$ itself satisfies $\mu\,\dd\ln\kappa_\chi/\dd\mu=\mu\,\dd\ln F_\pi^{*2}/\dd\mu-\mu\,\dd\ln f_\chi^{*2}/\dd\mu$ and requires a scalar renormalization condition. Evaluating Eq.~(\ref{eq:rge_a}) at $\mu=M_V^*$ ($X=a^*g^{*2}$) gives $(4\pi)^2\beta_{a^*}=a^*g^{*2}[-4(a^*-1)+6a^*\kappa_\chi]$, vanishing at $(a^*,\kappa_\chi)=(2,1/3)$. Note that fixing $X=2g^{*2}$ gives $(4\pi)^2\partial\beta_{a^*}/\partial a^*=-9g^{*2}$, whereas differentiating along the actual RG trajectory with $\dd X/\dd\ln\mu=X(2-\beta_{\ln F_\pi^{*2}})$ produces $(4\pi)^2\dd\beta_{a^*}/\dd\ln\mu\simeq +20g^{*2}$ from the explicit $X(\mu)$ running alone, confirming that $\kappa_\chi=2(a^*-1)/(3a^*)$ is an instantaneous zero-slope locus rather than an IR attractor. Below vector and scalar thresholds, decoupling freezes the heavy modes and finite threshold matching~\cite{Harada:2001rf} fixes $a^*(0)$.

In the decoupled $\mathrm{U}(1)_V$ sector at $\omega_0=0$, replacing $(M_V^*,F_\sigma^*,g^*,a^*)\to(m_\omega^*,F_{\sigma,0}^*,g_\omega^*,a_\omega^*)$ and adding the selected $\zeta_\omega$ quartic tadpole shifts $\delta F_{\sigma,0}^{2,\mathrm{loop}}|_{\log}=3\zeta_\omega g_\omega^{*2}m_\omega^{*2}/[4(4\pi)^2\bar{\epsilon}]$ and $\delta F_{\sigma,0}^{2,\mathrm{loop}}|_{d=2}=-\zeta_\omega g_\omega^{*2}I_2/3$ yields the Abelian two-point parameter equations:
\begin{equation}
\begin{aligned}
\mu\frac{\dd z_{1,\omega}}{\dd\mu} &= \frac{a_\omega^*\kappa_\chi}{3(4\pi)^2}, \qquad
\mu\frac{\dd z_{3,\omega}}{\dd\mu} = -\frac{2a_\omega^*\kappa_\chi}{3(4\pi)^2}, \\
\mu\frac{\dd g_\omega^{*2}}{\dd\mu} &= \frac{2a_\omega^*\kappa_\chi}{3(4\pi)^2}\,g_\omega^{*4}, \\
\mu\frac{\dd F_{\sigma,0}^{*2}}{\dd\mu} &= \frac{F_{\sigma,0}^{*2}}{(4\pi)^2}\biggl[6a_\omega^* g_\omega^{*2}\kappa_\chi - \frac{3\zeta_\omega}{2}g_\omega^{*4} \\
&\quad + \left(2\kappa_\chi + \frac{2\zeta_\omega g_\omega^{*2}}{3a_\omega^*}\right)X(\mu)\biggr],
\end{aligned}
\end{equation}
which track the selected single-quartic insertion alongside the dilaton (a complete $\mathcal{O}(p^6)$ analysis would require all other vertices of that order, two-loop graphs, and a four-point condition for $\zeta_\omega$).

\subsection{Tree-level $\pi\pi\to\mathbb{V}_L\mathbb{V}_L$ dilaton exchange and tangency at $(2,1/3)$}

To establish Eq.~(\ref{eq:tangency}), consider tree-level $\pi^a(p_1)+\pi^b(p_2)\to\mathbb{V}^c(p_3,0)+\mathbb{V}^d(p_4,0)$ in the two-flavor chiral limit ($p_1^2=p_2^2=0$, $p_3^2=p_4^2=M_V^{*2}$, $s=(p_1+p_2)^2$). Compared with the pure-HLS $s$-channel $\mathbb{V}$ and $t,u$-channel $\pi$ exchanges of Ref.~\cite{Lin:2026fms}, Eq.~(\ref{eq:L_ScaleHLS}) adds a single $s$-channel dilaton diagram. Taking both incoming pion momenta inward gives vertices $-is\delta^{ab}/f_\chi^*$ for $\hat{\pi}^a\hat{\pi}^b\tilde{\chi}$ and $+2iM_V^{*2}g_{\mu\nu}\delta^{cd}/f_\chi^*$ for $\tilde{\chi}\mathbb{V}_\mu^c\mathbb{V}_\nu^d$ (Table~\ref{tab:SM_rules}), while longitudinal polarizations satisfy $\epsilon_L^*(p_3)\cdot\epsilon_L^*(p_4)=(s-2M_V^{*2})/(2M_V^{*2})$. Multiplying by $i/(s-m_\chi^{*2})$ gives the covariant dilaton amplitude
\begin{equation}
\mathcal{M}_{\tilde{\chi}}^{abcd}(L,L) = \frac{s(s - 2M_V^{*2})}{f_\chi^{*2}(s - m_\chi^{*2})}\,\delta^{ab}\delta^{cd}.
\end{equation}
In the $N_f=2$ weak-coupling EFT window $2M_V^*, m_\chi^*\ll\sqrt{s}\ll\Lambda_\chi$ at fixed angle ($\Delta\cos\theta\gg M_V^{*4}/s^2$), the projector onto the $s$-channel $I=0$ state contracts $\delta^{ab}\delta^{cd}$ with factor $3$, adding $3s/f_\chi^{*2}=3\kappa_\chi s/F_\pi^{*2}$ to the pure-HLS $I=0$ amplitude $-a^*s/(2F_\pi^{*2})$ of Ref.~\cite{Lin:2026fms}:
\begin{equation}
\begin{aligned}
\mathcal{M}^{(I=0)}(L,L) &\simeq \left(3\kappa_\chi - \frac{a^*}{2}\right)\frac{s}{F_\pi^{*2}}, \\
\mathcal{M}^{(I=1)}(L,L) &\simeq \frac{(a^* - 2)s\cos\theta}{4F_\pi^{*2}}, \\
\mathcal{M}^{(I=2)}(L,L) &\simeq \frac{a^* s}{4F_\pi^{*2}}.
\end{aligned}
\end{equation}
Setting the leading $I=0$ slope to zero yields $\kappa_\chi=a^*/6$. Subtracting the one-loop on-shell zero-slope locus Eq.~(\ref{eq:rge_a}) gives
\begin{equation}
\frac{a^*}{6} - \frac{2(a^* - 1)}{3a^*} = \frac{(a^* - 2)^2}{6a^*} \ge 0,
\end{equation}
proving second-order tangency at $(a^*,\kappa_\chi)=(2,1/3)$, where the $I=1$ $P$-wave, fixed-angle mixed-helicity $\mathbb{V}_T\mathbb{V}_L$, and $I=0$ $S$-wave leading $\mathcal{O}(s)$ growths cancel simultaneously alongside $\beta_{a^*}|_{\mu=M_V^*}=0$ (though the $I=2$ growth $+a^* s/(4F_\pi^{*2})$ persists and the scattering energy $\sqrt{s}\gg M_V^*$ differs from $\mu=M_V^*$).

\section{Spectral Asymptotics, Finite-\texorpdfstring{$\omega_0$}{omega_0} Equilibrium, and \texorpdfstring{$\omega$}{omega}--WZW Solitons}\label{app:OPE_omega}

\subsection{High-energy spectral asymptotics and Weinberg sum rules}

A subtraction-independent check of Eq.~(\ref{eq:OPE_diff}) follows from the timelike two-body discontinuities above threshold, evaluated away from the bare vector pole $s=M_V^{*2}$ (where finite-width or perturbative self-energy resummation is required for integrated spectral integrals). From Ref.~\cite{Lin:2026fms}, in units of $\pi N_f/(4\pi)^2$, the pure-meson $\hat{\pi}\hat{\pi}$, $\mathbb{V}\mathbb{V}$, and $\hat{\pi}\mathbb{V}$ cuts read
\begin{equation}
\begin{aligned}
\hat{\pi}\hat{\pi} &: \quad \frac{1}{6}\left(1 - \frac{a^*}{2} + \frac{a^* M_V^{*2}}{2(M_V^{*2} - s)}\right)^2, \\
\mathbb{V}\mathbb{V} &: \quad \frac{(1 - 4M_V^{*2}/s)^{3/2}(1 + 20M_V^{*2}/s + 12M_V^{*4}/s^2)}{24(1 - M_V^{*2}/s)^2}, \\
\hat{\pi}\mathbb{V} &: \quad \frac{a^*}{12}\left(1 - \frac{M_V^{*2}}{s}\right)\left(1 + \frac{10M_V^{*2}}{s} + \frac{M_V^{*4}}{s^2}\right).
\end{aligned}
\end{equation}
Combining these with the dilaton cuts of Eq.~(\ref{eq:ImPi_dilaton}) and expanding $(4\pi)^2\operatorname{Im}(\Pi_V-\Pi_A)/\pi=c_0+c_1/s+c_2/s^2+\cdots$ at large $s$ gives
\begin{equation}
\begin{aligned}
c_0 &= (a^* - 1)\left[\frac{N_f(a^* - 5)}{24} + \frac{\kappa_\chi}{3}\right], \\
c_1 &= \frac{N_f M_V^{*2}}{12}(a^{*2} - 11a^* + 8) \\
&\quad + \frac{\kappa_\chi}{3}\bigl[11a^* M_V^{*2} - 3(a^* - 1)m_\chi^{*2}\bigr], \\
c_2 &= \frac{N_f M_V^{*4}}{24}(3a^{*2} + 14a^* - 71) \\
&\quad + \frac{\kappa_\chi}{3}\bigl[12a^* M_V^{*4} - 18a^* M_V^{*2} m_\chi^{*2} + 3(a^* - 1)m_\chi^{*4}\bigr].
\end{aligned}
\label{eq:c_coeff}
\end{equation}
Via a subtracted dispersion relation over large $s$, these control the spacelike logarithmic asymptotics $[-c_0+c_1/Q^2-c_2/Q^4]\ln(Q^2/\mu^2)/(4\pi)^2$ inside the EFT scaling window (while full correlators also carry polynomial subtraction terms).

In chiral-limit QCD with $N_c=3$, the perturbative logarithm $-(1+\alpha_s/\pi)\ln(Q^2/\mu_{\mathrm{QCD}}^2)/(8\pi^2)$ and gluon condensate $\langle(\alpha_s/\pi)G^2\rangle/(24Q^4)$~\cite{Harada:2000at} cancel in $\Pi_V^{\mathrm{QCD}}-\Pi_A^{\mathrm{QCD}}$, leaving in the vacuum-saturation approximation the dimension-six difference $-32\pi\alpha_s\langle\bar{q}q\rangle^{*2}/(9Q^6)$ (at finite density, Lorentz-breaking tensor structures require separate longitudinal/transverse OPE and matrix-element inputs~\cite{HaradaKimRhoDense}). In the minimal bare pole ansatz, multiplying $\Pi_V^{\mathrm{bare}}-\Pi_A^{\mathrm{bare}}$ across a matching window $Q^2\approx\Lambda^2$ by $Q^2(Q^2+M_V^{*2})$ yields the polynomial $-2(z_1-z_2)Q^2(Q^2+M_V^{*2})+[F_\sigma^{*2}(1-2g^{*2}z_3)-F_\pi^{*2}]Q^2-M_V^{*2}F_\pi^{*2}=0$; equating powers of $Q^2$ for nonzero $F_\pi^{*2}(\Lambda)$ and regular $z_3$ forces $z_1=z_2$, $F_\sigma^{*2}(1-2g^{*2}z_3)=F_\pi^{*2}$, and $M_V^*=0$, hence $(g^*,a^*,z_1-z_2)\to(0,1,0)$. On this boundary, the pole contributions to the first two Weinberg moments~\cite{Weinberg:1967kj} (with $\rho=\operatorname{Im}\Pi/\pi$ including one massless pion pole) vanish identically:
\begin{equation}
\begin{aligned}
\int_0^\infty\frac{\dd s}{\pi}\,\bigl[\operatorname{Im}(\Pi_V - \Pi_A)\bigr]_{\mathrm{pole}} &= F_\sigma^{*2}(1 - 2g^{*2}z_3) - F_\pi^{*2}, \\
\int_0^\infty\frac{\dd s}{\pi}\,s\,\bigl[\operatorname{Im}(\Pi_V - \Pi_A)\bigr]_{\mathrm{pole}} &= M_V^{*2}F_\sigma^{*2}(1 - 2g^{*2}z_3),
\end{aligned}
\end{equation}
though full QCD moments also sample continuum spectral strength above $\Lambda$. At the bare axial matching scale, matching $-Q^2\dd\Pi_A/\dd Q^2$ fixes $F_\pi^{*2}(\Lambda)/\Lambda^2$ in terms of perturbative and gluon terms; for $N_f=2$, $a^*=1$, $g^*=0$, and constant $\kappa_\chi$ with both fields active everywhere, the Wilsonian flow gives $F_\pi^{*2}(\Lambda)-F_\pi^{*2}(0)=(1+\kappa_\chi)\Lambda^2/(4\pi)^2$, whereas for $m_\chi^*<\Lambda$ step decoupling replaces the dilaton piece by $\int_{m_\chi^{*2}}^{\Lambda^2}\kappa_\chi(\sqrt{t})\,\dd t/(4\pi)^2$ plus finite threshold matching.

\subsection{Constrained vector curvature and potential robustness}

At fixed baryon density $n_B$, extremizing $-\mathcal{L}_\omega=-\frac{1}{2}m_\omega^2\Phi^2\omega_0^2-\frac{\zeta_\omega}{24}g_\omega^4\omega_0^4+g_\omega\omega_0 n_B$ yields the constraint $m_\omega^{*2}\omega_0+\frac{\zeta_\omega}{6}g_\omega^4\omega_0^3=g_\omega n_B$, on which the constrained vector energy density becomes $\mathcal{E}_\omega=\frac{1}{2}m_\omega^{*2}\omega_0^2+\frac{\zeta_\omega}{8}g_\omega^4\omega_0^4$. Differentiating with respect to $\Phi$ at fixed couplings gives $\partial_\Phi\mathcal{E}_\omega=-m_\omega^2\Phi\omega_0^2<0$ and $\partial_\Phi\omega_0=-2m_\omega^2\Phi\omega_0/M_{\Omega,0}^2$, where $M_{\Omega,0}^2=m_\omega^{*2}+\frac{\zeta_\omega}{2}g_\omega^4\omega_0^2$. A second differentiation yields
\begin{equation}
\frac{\partial^2\mathcal{E}_\omega}{\partial\chi^2} = \frac{m_\omega^2\omega_0^2}{f_\chi^2}\left(\frac{4m_\omega^{*2}}{M_{\Omega,0}^2} - 1\right),
\end{equation}
matching $-D_{\tilde{\chi}\tilde{\chi}}^{-1}(0,\bm{0})=V_{\mathrm{CW}}''(\Phi f_\chi)+\partial_\chi^2\mathcal{E}_\omega$ in Eq.~(\ref{eq:mchi_eff}). The vector curvature correction flips sign across $\zeta_\omega g_\omega^4\omega_0^2=6m_\omega^{*2}$, or $\tilde{n}_B=2\sqrt{6}\Phi^3$ with $\tilde{n}_B\equiv\sqrt{\zeta_\omega}\,g_\omega^3 n_B/m_\omega^3$. At fixed $n_B>0$ and $\zeta_\omega>0$, sending $\Phi\to 0$ drives $\omega_0\to[6n_B/(\zeta_\omega g_\omega^3)]^{1/3}$ and $\mathcal{E}_\omega\to\frac{3}{4}(6/\zeta_\omega)^{1/3}n_B^{4/3}$, so the total curvature turns negative as $V_{\mathrm{CW}}''(\Phi f_\chi)\to 0$. Note that along the pure-vector ascending branch Eq.~(\ref{eq:Phi_eq}) at $\zeta_\omega>0$, substituting $u=\sqrt{\zeta_\omega}\,g_\omega^2\omega_0/m_\omega^*$ and $\lambda_{\mathrm{CW}}=\zeta_\omega g_\omega^4 m_\chi^2 f_\chi^2/m_\omega^4$ gives $\ln\Phi_{\mathrm{stat}}=u^2/\lambda_{\mathrm{CW}}$ and $\tilde{n}_B=\Phi_{\mathrm{stat}}^3(u+u^3/6)$; this ascending branch crosses $\tilde{n}_B=2\sqrt{6}\Phi^3$ at $u=\sqrt{6}$, $\Phi_{\mathrm{stat}}=e^{6/\lambda_{\mathrm{CW}}}$, $\tilde{n}_B=2\sqrt{6}\,e^{18/\lambda_{\mathrm{CW}}}$ ($\tilde{n}_B\simeq 440.99$ at $\lambda_{\mathrm{CW}}=4$), yet its total curvature satisfies $m_\chi^{*2,\mathrm{eff}}>V_{\mathrm{CW}}''-m_\omega^2\omega_0^2/f_\chi^2=m_\chi^2\Phi_{\mathrm{stat}}^2(1+2\ln\Phi_{\mathrm{stat}})>0$ everywhere.

The ascending-branch constraint Eq.~(\ref{eq:Phi_eq}) persists under the anomalous-dimension power-law potential~\cite{Crewther:2013vea,Golterman:2016lsd,Appelquist:2022mjb,DelDebbio:2021xwu,Li:2016uzn}
\begin{equation}
V_{\beta'}(\Phi f_\chi) = \frac{m_\chi^2 f_\chi^2}{\beta'}\left(\frac{\Phi^{4+\beta'}}{4 + \beta'} - \frac{\Phi^4}{4}\right), \qquad \beta' > 0,
\end{equation}
normalized by $V_{\beta'}'(f_\chi)=0$ and $V_{\beta'}''(f_\chi)=m_\chi^2>0$. Its stationarity function $f_\chi V_{\beta'}'(f_\chi\Phi)/\Phi=m_\chi^2 f_\chi^2\Phi^2(\Phi^{\beta'}-1)/\beta'$ smoothly recovers $m_\chi^2 f_\chi^2\Phi^2\ln\Phi$ as $\beta'\to 0^+$, remains strictly negative on $0<\Phi<1$ and strictly increasing from zero to infinity on $\Phi>1$, and therefore admits a unique positive-curvature solution $\Phi_{\mathrm{stat}}(n_B)>1$ rising monotonically with $n_B$ (above both bare inflection points $e^{-1/3}$ and $[3/(3+\beta')]^{1/\beta'}$).

\subsection{Topological \texorpdfstring{$\omega$}{omega}--WZW baryon realization, stability checkpoints, and conditional OPE interpolation}

To incorporate $N_B=1$ topological solitons cleanly, note that a globally symmetric smooth slice $\tilde{\xi}_R=\tilde{\xi}_L^\dagger=\xi$ maps $U=\xi^2$ with even winding $N[U]=2N[\xi]$ on compactified $S^3$; odd-winding configurations ($N_B=1$) are represented globally on the one-sided section $(\tilde{\xi}_L,\tilde{\xi}_R)=(1,U)$ (related locally away from singularities by a compensating rotation $K=\xi$ mapping $\mathbb{V}_i\to K\mathbb{V}_i K^\dagger+(i/g)K\partial_i K^\dagger$). Expanding $U^\dagger\partial_\nu U=(2i/F_\pi^*)\partial_\nu\hat{\pi}^a T^a+\mathcal{O}(\hat{\pi}^2)$ for $N_f=2$ with $\Tr(T^a T^b T^c)=(i/4)\epsilon^{abc}$ gives the leading term of the reduced homogeneous $\omega$--WZW coupling ($\dim=4$, setting $g_{\omega B}=g_\omega$; for $g_{\omega B}\neq g_\omega$, replacing $g_\omega$ by $g_{\omega B}$ on the constraint source rescales $\tilde{n}_B$ and $\eta_B$ by $g_{\omega B}/g_\omega$, while full external-source Ward identities require the complete gauged WZW action):
\begin{equation}
\begin{aligned}
\mathcal{L}_{\omega\text{-WZW}} &= -\frac{g_\omega}{12\pi^2 F_\pi^{*3}}\,\epsilon^{\mu\nu\rho\sigma}\epsilon^{abc}\,\Omega_\mu \\
&\quad \times (\partial_\nu\hat{\pi}^a)(\partial_\rho\hat{\pi}^b)(\partial_\sigma\hat{\pi}^c) + \mathcal{O}(\Omega\hat{\pi}^5).
\end{aligned}
\end{equation}
At $\omega_0=0$, its single $\Omega\hat{\pi}^3$ insertion vanishes identically in one-loop two-point functions by $\epsilon^{abc}\delta^{bc}=0$ and $\epsilon^{\mu\nu\rho\sigma}g_{\rho\sigma}=0$. Two $\Omega\hat{\pi}^3$ vertices connected by three internal pion lines form a two-loop diagram ($L=2$); by Weinberg power counting ($D_W=2+2L+\sum_i(d_i-2)=10$), it enters at $\mathcal{O}(p^{10})$ in the generating functional $W$ ($\mathcal{O}(p^8)$ in the current tensor $\Pi_{\Omega,\mu\nu}$), whereas external-source-completed anomalous vertices enter one-loop diagrams from $\mathcal{O}(p^8)$ in $W$ ($\mathcal{O}(p^6)$ in $\Pi_{\mu\nu}$). On a uniform background $\Omega_\mu=\omega_0 u_\mu+\tilde{\Omega}_\mu$ with $\hat{\pi}=0$, $-g_\omega\omega_0 B^0$ yields $\propto \epsilon^{ijk}(\partial_i\hat{\pi}^a)(\partial_j\hat{\pi}^b)(\partial_k\hat{\pi}^c)$, which is a spatial total derivative in the trivial topological sector ($\epsilon^{ijk}k_{1i}k_{2j}k_{3k}=0$ by momentum conservation) and leaves all $(\tilde{\chi},\tilde{\Omega}_0,\tilde{\Omega}_L)$ quadratic kernels, $D_{\tilde{\chi}\tilde{\chi}}$, and Eq.~(\ref{eq:mchi_eff}) completely unchanged.

For an isolated static $N_B=1$ soliton ($\int\dd^3 x\,B^0=1$) in a frozen uniform condensate $\chi=\Phi f_\chi$ (neglecting local $\chi(\bm{x})$ gradients, which would otherwise introduce $\ln\Phi$ scale-breaking corrections from $V_{\mathrm{CW}}$), the static mesonic energy functional outside $V_{\mathrm{CW}}(\Phi f_\chi)$ is
\begin{equation}
\begin{aligned}
E_{\mathrm{sol}} &= \int\dd^3 x\,\biggl[\Phi^2 F_\pi^2\Tr\bigl(\hat{\alpha}_{\perp i}^{\mathbb{V}}\hat{\alpha}_{\perp i}^{\mathbb{V}} + a\,\hat{\alpha}_{\parallel i}^{\mathbb{V}}\hat{\alpha}_{\parallel i}^{\mathbb{V}}\bigr) \\
&\quad + \frac{1}{2}\Tr\bigl(F_{ij}^{\mathbb{V}}F_{ij}^{\mathbb{V}}\bigr) - \frac{1}{2}(\nabla\Omega_0)^2 - \frac{1}{2}\Phi^2 m_\omega^2\Omega_0^2 \\
&\quad - \frac{\zeta_\omega}{24}g_\omega^4\Omega_0^4 + g_\omega\Omega_0 B^0\biggr].
\end{aligned}
\end{equation}
Multiplying the constraint $(-\nabla^2+\Phi^2 m_\omega^2)\Omega_0+\frac{\zeta_\omega}{6}g_\omega^4\Omega_0^3=g_\omega B^0$ by $\Omega_0$ and integrating by parts gives the positive on-shell vector energy $E_\Omega=\int\dd^3 x\bigl[\frac{1}{2}(\nabla\Omega_0)^2+\frac{1}{2}\Phi^2 m_\omega^2\Omega_0^2+\frac{\zeta_\omega}{8}g_\omega^4\Omega_0^4\bigr]>0$. For a fixed radial profile scaled by size $R$, $B_R^0(\bm{x})=R^{-3}b(\bm{x}/R)$ and $\Omega_{0,R}(\bm{x})=R^{-1}w_R(\bm{x}/R)$ obey $(-\nabla_y^2+m_\omega^2\Phi^2 R^2)w_R+\frac{\zeta_\omega}{6}g_\omega^4 w_R^3=g_\omega b(\bm{y})$ ($\bm{y}=\bm{x}/R$), confirming the $R^{-1}\to+\infty$ Derrick barrier against collapse for all $\zeta_\omega\ge 0$ (full stability also requires checking second variations around the self-consistent solution). Under the exact rescaling $\tilde{\bm{x}}=\Phi\bm{x}$, $\tilde{U}(\tilde{\bm{x}})=U(\bm{x})$, $\tilde{\mathbb{V}}_i(\tilde{\bm{x}})=\mathbb{V}_i(\bm{x})/\Phi$, and $\tilde{\Omega}_0(\tilde{\bm{x}})=\Omega_0(\bm{x})/\Phi$, the volume element contributes $\Phi^{-3}$ while every integrand scales as $\Phi^4$, establishing $M_B^*(\Phi)=\Phi M_B^{(0)}$ and $R_B^*(\Phi)=R_B^{(0)}/\Phi$.

When solitons are treated in a periodic cell $\Omega_0=\bar{\omega}_0+\delta\Omega_0$ ($\langle\delta\Omega_0\rangle=0$), averaging the nonlinear constraint gives $m_\omega^{*2}\bar{\omega}_0+\frac{\zeta_\omega}{6}g_\omega^4\bigl(\bar{\omega}_0^3+3\bar{\omega}_0\langle\delta\Omega_0^2\rangle+\langle\delta\Omega_0^3\rangle\bigr)=g_\omega n_B$, and the quartic energy contains $6\bar{\omega}_0^2\langle\delta\Omega_0^2\rangle+4\bar{\omega}_0\langle\delta\Omega_0^3\rangle$ while core self-energies are already absorbed in $M_B^{(0)}$. Dropping those fluctuating cross-terms defines the effective Hartree functional $\mathcal{E}_{\mathrm{tot}}^{\mathrm{eff}}$ leading to Eq.~(\ref{eq:Phi_eq_WZW}). In the dilute non-interacting limit, $\Phi^3\ln\Phi=-M_B^{(0)}n_B/(m_\chi^2 f_\chi^2)$ admits a positive-curvature branch $\Phi=\exp[W_0(-3M_B^{(0)}n_B/(m_\chi^2 f_\chi^2))/3]\in(e^{-1/3},1)$ for $0<M_B^{(0)}n_B/(m_\chi^2 f_\chi^2)<1/(3e)$ expanding as
\begin{equation}
\Phi_{\mathrm{stat}}(n_B) = 1 - \frac{M_B^{(0)}n_B}{m_\chi^2 f_\chi^2} - \frac{5}{2}\left(\frac{M_B^{(0)}n_B}{m_\chi^2 f_\chi^2}\right)^2 + \mathcal{O}(n_B^3),
\end{equation}
where the Hartree $\bar{\omega}_0$ correction enters at $\mathcal{O}(n_B^2)$ via $+g_\omega^2 n_B^2/(m_\omega^2 m_\chi^2 f_\chi^2)$.

At finite $\zeta_\omega>0$, normalizing the Hartree energy density by $\zeta_\omega g_\omega^4/m_\omega^4$ defines the dimensionless energy $e(\Phi,\tilde{n}_B)=\frac{\lambda_{\mathrm{CW}}}{4}\Phi^4(\ln\Phi-\frac{1}{4})+\eta_B\Phi\tilde{n}_B+\Phi^4(\frac{1}{2}u^2+\frac{1}{8}u^4)$ subject to $\tilde{n}_B=\Phi^3(u+u^3/6)$. Differentiating at fixed $\tilde{n}_B$ yields $\partial_\Phi e=\lambda_{\mathrm{CW}}\Phi^3\ln\Phi+\eta_B\tilde{n}_B-\Phi^3 u^2=0$, reproducing Eq.~(\ref{eq:Phi_param}) for $\Phi_{\mathrm{stat}}(u)$ and the fixed-density scalar curvature $\partial_\Phi^2 e=\Phi^2[\lambda_{\mathrm{CW}}(1+3\ln\Phi)+u^2(4/(1+u^2/2)-1)]=(\zeta_\omega g_\omega^4 f_\chi^2/m_\omega^4)m_\chi^{*2,\mathrm{eff}}$, from which implicit differentiation gives
\begin{equation}
\frac{\dd\tilde{n}_B}{\dd u} = \frac{u^2 + 2}{2\lambda_{\mathrm{CW}}}\,\Phi_{\mathrm{stat}}(u)\,\frac{\zeta_\omega g_\omega^4 f_\chi^2}{m_\omega^4}\,m_\chi^{*2,\mathrm{eff}}(u).
\end{equation}
Factoring the exponent in Eq.~(\ref{eq:Phi_param}) as $-\frac{\eta_B u}{6}(u^2-\frac{6}{\eta_B}u+6)$ shows that $\Phi_{\mathrm{stat}}(u)<1$ holds for all $u>0$ if and only if $\eta_B>\sqrt{3/2}$, while its derivative $-\frac{\eta_B}{2}(u^2-\frac{4}{\eta_B}u+2)$ stays strictly negative (with a single horizontal inflection at $u=\sqrt{2}$ when $\eta_B=\sqrt{2}$) if and only if $\eta_B>\sqrt{2}$. However, for a truncated vacuum-connected branch, the fixed-density scalar turning point $u_s$ where $m_\chi^{*2,\mathrm{eff}}=0$ can occur earlier than the derivative zero: for instance, $\lambda_{\mathrm{CW}}=0.15$ and $\eta_B=1<\sqrt{2}$ yields $u_s=0.0563<2-\sqrt{2}$ ($\tilde{n}_{B,s}=0.0195$, $\Phi_s=0.7016$), remaining strictly decreasing throughout its locally stable span. Conversely, for $\zeta_\omega>0$ with $\eta_B<\sqrt{3/2}$, intermediate-density rebound back above unity can still occur on a locally stable branch: for $\lambda_{\mathrm{CW}}=4$ and $\eta_B=1$, $\Phi_{\mathrm{stat}}$ reaches a local minimum $0.9333$ at $u=2-\sqrt{2}$, crosses back through $\Phi=1$ at $u=3-\sqrt{3}$ ($\tilde{n}_B=1.6077$), and climbs while preserving both positive scalar curvature and thermodynamic convexity. When density fluctuations are allowed along a fixed-density local minimum ($m_\chi^{*2,\mathrm{eff}}>0$), variable-density thermodynamic convexity requires the positive Schur-complement Hessian determinant
\begin{equation}
\frac{\dd^2 e_{\min}}{\dd\tilde{n}_B^2} = \frac{1}{\Phi^2(1 + u^2/2)} - \frac{\bigl[\eta_B - 2u/(1 + u^2/2)\bigr]^2}{\partial_\Phi^2 e} > 0,
\end{equation}
which vanishes prior to $\partial_\Phi^2 e=0$. Table~\ref{tab:wzw_checkpoints} lists the exact checkpoints along the $\lambda_{\mathrm{CW}}=4$, $\eta_B=1.45$ curve of Fig.~\ref{fig:constraints}(b), including for comparison the extrapolated crossing with $e(0^+,\tilde{n}_B)=\frac{3}{4}6^{1/3}\tilde{n}_B^{4/3}$ (which lies outside the dilute non-overlapping soliton regime and illustrates only why local stability does not select the global ground state). Note also that in the finite-density topological-soliton literature~\cite{Ma:2019ery,Zhang:2024iye,Xiong:2025jxq}, periodic-cell dynamics and quark-hadron matching inputs extend beyond the frozen-background Hartree approximation studied here. Once solitons overlap strongly at fixed cell size $L=n_B^{-1/3}$, the core gradient energy crosses over to $\propto F_\pi^2\Phi^2 n_B^{2/3}$, whose $\Phi$-derivative competes at the same $\Phi n_B^{2/3}$ order with the $\zeta_\omega>0$ vector push $-m_\omega^2\Phi(6/\zeta_\omega)^{2/3}g_\omega^{-2}n_B^{2/3}$.

\begin{table}[tbp]
\centering
\caption{Exact checkpoints along the Hartree stationary branch of Eq.~(\ref{eq:Phi_param}) for $\lambda_{\mathrm{CW}} = 4$ and $\eta_B = 1.45$ shown in Fig.~\ref{fig:constraints}(b).}
\label{tab:wzw_checkpoints}
\renewcommand{\arraystretch}{1.22}
\begin{tabular*}{\columnwidth}{@{\extracolsep{\fill}}lccc@{}}
\toprule
Condition & $u$ & $\tilde{n}_B$ & $\Phi$ \\
\midrule
Energy crossing ($\Phi \to 0^+$ limit) & $0.6382$ & $0.4408$ & $0.8648$ \\
Vector boundary $\partial_\chi^2\mathcal{E}_\omega = 0$ & $2.4495$ & $2.1412$ & $0.7589$ \\
Density convexity $\dd^2 e_{\min}/\dd\tilde{n}_B^2 = 0$ & $2.5166$ & $2.1550$ & $0.7469$ \\
Scalar turning point $m_\chi^{*2,\mathrm{eff}} = 0$ & $2.5513$ & $2.1568$ & $0.7402$ \\
\bottomrule
\end{tabular*}
\end{table}

Finally, once a descending condensate $\Phi(n_B)<1$ is supplied externally (whether by topological solitons or independent QCD input), an illustrative interpolation between SIDR scaling and intrinsic density dependence can be parametrized via the dimension-six four-quark ratio $\langle\bar{q}q\rangle^{*2}/\langle\bar{q}q\rangle_0^2\simeq\Phi^6$ (using vacuum-saturation factorization with $\langle\bar{q}q\rangle^*/\langle\bar{q}q\rangle_0\simeq\Phi^3$) against a threshold $\Phi_{\mathrm{th}}^6$:
\begin{equation}
\begin{aligned}
w_{\mathrm{OPE}}(n_B) &\equiv \frac{\Phi^6(n_B)}{\Phi^6(n_B) + \Phi_{\mathrm{th}}^6}, \\
\Lambda_{\mathrm{eff}}(n_B) &= w_{\mathrm{OPE}}\Phi\Lambda_0 + (1 - w_{\mathrm{OPE}})\Lambda_{\mathrm{OPE}}.
\end{aligned}
\end{equation}
For example, choosing $\Phi_{\mathrm{th}}=0.61$ gives $w_{\mathrm{OPE}}=1/2$ at $\Phi=0.61$ and $w_{\mathrm{OPE}}=0.836$ at $\Phi=0.80$ (note that $\Phi=0.61$ has negative bare curvature $V_{\mathrm{CW}}''/m_\chi^2=-0.180$ and serves purely as an interpolation parameter rather than an unstabilized physical scalar mass). If $\Lambda_{\mathrm{OPE}}\neq\Lambda_0$ and exact vacuum normalization $\Lambda_{\mathrm{eff}}(\Phi=1)=\Lambda_0$ is desired, $w_{\mathrm{OPE}}(\Phi)$ may simply be normalized by $w_{\mathrm{OPE}}(1)=1/(1+\Phi_{\mathrm{th}}^6)$ ($0.951$ at $\Phi_{\mathrm{th}}=0.61$) with $\Phi_{\mathrm{th}}$ rescaled accordingly.

\bibliography{references}

@article{Harada:2000at,
	author = "Harada, Masayasu and Yamawaki, Koichi",
	title = "{Wilsonian matching of effective field theory with underlying QCD}",
	eprint = "hep-ph/0009163",
	archivePrefix = "arXiv",
	reportNumber = "DPNU-00-29",
	doi = "10.1103/PhysRevD.64.014023",
	journal = "Phys. Rev. D",
	volume = "64",
	pages = "014023",
	year = "2001"
}

@article{Harada:2001rf,
	author = "Harada, Masayasu and Yamawaki, Koichi",
	title = "{Fate of vector dominance in the effective field theory}",
	eprint = "hep-ph/0105335",
	archivePrefix = "arXiv",
	reportNumber = "DPNU-01-09",
	doi = "10.1103/PhysRevLett.87.152001",
	journal = "Phys. Rev. Lett.",
	volume = "87",
	pages = "152001",
	year = "2001"
}

@article{Harada:2000kb,
	author = "Harada, Masayasu and Yamawaki, Koichi",
	title = "{Vector manifestation of the chiral symmetry}",
	eprint = "hep-ph/0010207",
	archivePrefix = "arXiv",
	reportNumber = "DPNU-00-38",
	doi = "10.1103/PhysRevLett.86.757",
	journal = "Phys. Rev. Lett.",
	volume = "86",
	pages = "757--760",
	year = "2001"
}

@article{Yamawaki:2016qux,
	author = "Yamawaki, Koichi",
	title = "{Hidden Local Symmetry and Beyond}",
	eprint = "1609.03715",
	archivePrefix = "arXiv",
	primaryClass = "hep-ph",
	doi = "10.1142/S0218301317400328",
	journal = "Int. J. Mod. Phys. E",
	volume = "26",
	number = "01n02",
	pages = "1740032",
	year = "2017"
}

@article{Ma:2013ela,
	author = "Ma, Yong-Liang and Harada, Masayasu and Lee, Hyun Kyu and Oh, Yongseok and Park, Byung-Yoon and Rho, Mannque",
	title = "{Dense baryonic matter in conformally-compensated hidden local symmetry: Vector manifestation and chiral symmetry restoration}",
	eprint = "1308.6476",
	archivePrefix = "arXiv",
	primaryClass = "hep-ph",
	doi = "10.1103/PhysRevD.90.034015",
	journal = "Phys. Rev. D",
	volume = "90",
	number = "3",
	pages = "034015",
	year = "2014"
}

@article{Paeng:2013xya,
	author = "Paeng, Won-Gi and Lee, Hyun Kyu and Rho, Mannque and Sasaki, Chihiro",
	title = "{Interplay between $\omega$-nucleon interaction and nucleon mass in dense baryonic matter}",
	eprint = "1303.2898",
	archivePrefix = "arXiv",
	primaryClass = "nucl-th",
	doi = "10.1103/PhysRevD.88.105019",
	journal = "Phys. Rev. D",
	volume = "88",
	pages = "105019",
	year = "2013"
}

@misc{Li:2017hqe,
	author = "Li, Yan-Ling and Ma, Yong-Liang",
	title = "{Derivation of Brown-Rho scaling from scale-chiral perturbation theory}",
	eprint = "1710.02839",
	archivePrefix = "arXiv",
	primaryClass = "hep-ph",
	month = "10",
	year = "2017"
}

@article{Li:2016uzn,
	author = "Li, Yan-Ling and Ma, Yong-Liang and Rho, Mannque",
	title = "{Chiral-scale effective theory including a dilatonic meson}",
	eprint = "1609.07014",
	archivePrefix = "arXiv",
	primaryClass = "hep-ph",
	doi = "10.1103/PhysRevD.95.114011",
	journal = "Phys. Rev. D",
	volume = "95",
	number = "11",
	pages = "114011",
	year = "2017"
}

@article{Maas:2017wzi,
	author = "Maas, Axel",
	title = "{Brout-Englert-Higgs physics: From foundations to phenomenology}",
	eprint = "1712.04721",
	archivePrefix = "arXiv",
	primaryClass = "hep-ph",
	doi = "10.1016/j.ppnp.2019.02.003",
	journal = "Prog. Part. Nucl. Phys.",
	volume = "106",
	pages = "132--209",
	year = "2019"
}

@article{Weinberg:1968de,
	author = "Weinberg, Steven",
	title = "{Nonlinear realizations of chiral symmetry}",
	doi = "10.1103/PhysRev.166.1568",
	journal = "Phys. Rev.",
	volume = "166",
	pages = "1568--1577",
	year = "1968"
}

@article{Weinberg:1978kz,
	author = "Weinberg, Steven",
	editor = "Deser, S.",
	title = "{Phenomenological Lagrangians}",
	reportNumber = "HUTP-78-A051A",
	doi = "10.1016/0378-4371(79)90223-1",
	journal = "Physica A",
	volume = "96",
	number = "1-2",
	pages = "327--340",
	year = "1979"
}

@article{Gasser:1983yg,
	author = "Gasser, J. and Leutwyler, H.",
	title = "{Chiral Perturbation Theory to One Loop}",
	reportNumber = "CERN-TH-3689",
	doi = "10.1016/0003-4916(84)90242-2",
	journal = "Annals Phys.",
	volume = "158",
	pages = "142",
	year = "1984"
}

@article{Frohlich:1980gj,
	author = "Fr{\"o}hlich, J. and Morchio, G. and Strocchi, F.",
	title = "{Higgs phenomenon without a symmetry breaking order parameter}",
	reportNumber = "Print-80-0557 (SNS,PISA)",
	doi = "10.1016/0370-2693(80)90594-8",
	journal = "Phys. Lett. B",
	volume = "97",
	pages = "249--252",
	year = "1980"
}

@article{Frohlich:1981yi,
	author = "Frohlich, J. and Morchio, G. and Strocchi, F.",
	title = "{HIGGS PHENOMENON WITHOUT SYMMETRY BREAKING ORDER PARAMETER}",
	doi = "10.1016/0550-3213(81)90448-X",
	journal = "Nucl. Phys. B",
	volume = "190",
	pages = "553--582",
	year = "1981"
}

@article{Harada:2003jx,
	author = "Harada, Masayasu and Yamawaki, Koichi",
	title = "{Hidden local symmetry at loop: A New perspective of composite gauge boson and chiral phase transition}",
	eprint = "hep-ph/0302103",
	archivePrefix = "arXiv",
	reportNumber = "DPNU-03-02, DPNU-03-02",
	doi = "10.1016/S0370-1573(03)00139-X",
	journal = "Phys. Rept.",
	volume = "381",
	pages = "1--233",
	year = "2003"
}

@article{Bando:1984ej,
	author = "Bando, M. and Kugo, T. and Uehara, S. and Yamawaki, K. and Yanagida, T.",
	title = "{Is $\rho$ Meson a Dynamical Gauge Boson of Hidden Local Symmetry?}",
	reportNumber = "RRK 84-22",
	doi = "10.1103/PhysRevLett.54.1215",
	journal = "Phys. Rev. Lett.",
	volume = "54",
	pages = "1215",
	year = "1985"
}

@article{Bando:1987br,
	author = "Bando, Masako and Kugo, Taichiro and Yamawaki, Koichi",
	title = "{Nonlinear Realization and Hidden Local Symmetries}",
	reportNumber = "DPNU-87-63, AICHI-1, KUNS-903",
	doi = "10.1016/0370-1573(88)90019-1",
	journal = "Phys. Rept.",
	volume = "164",
	pages = "217--314",
	year = "1988"
}

@article{Kondo:2018ywd,
	author = "Kondo, Kei-Ichi",
	title = "{Gauge-independent Brout-Englert-Higgs mechanism and Yang-Mills theory with a gauge-invariant gluon mass term}",
	eprint = "1804.03279",
	archivePrefix = "arXiv",
	primaryClass = "hep-th",
	journal = "Eur. Phys. J. C",
	volume = "78",
	pages = "577",
	year = "2018"
}

@article{Maas:2017xzh,
	author = "Maas, Axel and Sondenheimer, Ren{\'e} and T{\"o}rek, Pascal",
	title = "{On the observable spectrum of theories with a Brout-Englert-Higgs effect}",
	eprint = "1709.07477",
	archivePrefix = "arXiv",
	primaryClass = "hep-ph",
	journal = "Ann. Phys. (N.Y.)",
	volume = "402",
	pages = "18",
	year = "2019"
}

@article{Fujiwara:1984mp,
	author = "Fujiwara, Takanori and Kugo, Taichiro and Terao, Haruhiko and Uehara, Shozo and Yamawaki, Koichi",
	title = "{Non-Abelian Anomaly and Vector Mesons as Dynamical Gauge Bosons of Hidden Local Symmetries}",
	journal = "Prog. Theor. Phys.",
	volume = "73",
	pages = "926--941",
	year = "1985"
}

@article{Tanabashi:1993sr,
	author = "Tanabashi, Masaharu",
	title = "{Chiral perturbation to one loop including the $\rho$ meson}",
	journal = "Phys. Lett. B",
	volume = "316",
	pages = "534--540",
	year = "1993"
}

@article{Meissner:1987ge,
	author = "Mei{\ss}ner, Ulf-G.",
	title = "{Low-energy particle physics with vector mesons}",
	journal = "Phys. Rept.",
	volume = "161",
	pages = "213",
	year = "1988"
}

@article{Ecker:1988te,
	author = "Ecker, G. and Gasser, J. and Pich, A. and de Rafael, E.",
	title = "{The role of resonances in chiral perturbation theory}",
	journal = "Nucl. Phys. B",
	volume = "321",
	pages = "311",
	year = "1989"
}

@article{Weinberg:1967kj,
	author = "Weinberg, Steven",
	title = "{Precise Relations between the Spectra of Vector and Axial-Vector Mesons}",
	journal = "Phys. Rev. Lett.",
	volume = "18",
	pages = "507",
	year = "1967"
}

@article{Veltman:1980mj,
	author = "Veltman, M. J. G.",
	title = "{The infrared-ultraviolet connection}",
	journal = "Acta Phys. Pol. B",
	volume = "12",
	pages = "437",
	year = "1981"
}

@article{Brown:1991kk,
	author = "Brown, G. E. and Rho, Mannque",
	title = "{Scaling effective Lagrangians in a dense medium}",
	journal = "Phys. Rev. Lett.",
	volume = "66",
	pages = "2720",
	year = "1991"
}

@article{Harada:2006dq,
	author = "Harada, Masayasu and Sasaki, Chihiro",
	title = "{Thermal dilepton production from dropping $\rho$ based on the vector manifestation}",
	eprint = "hep-ph/0608237",
	archivePrefix = "arXiv",
	journal = "Phys. Rev. D",
	volume = "74",
	pages = "114006",
	year = "2006"
}

@article{Rapp:1999ej,
	author = "Rapp, R. and Wambach, J.",
	title = "{Chiral Symmetry Restoration and Dileptons in Relativistic Heavy-Ion Collisions}",
	eprint = "hep-ph/9909229",
	archivePrefix = "arXiv",
	journal = "Adv. Nucl. Phys.",
	volume = "25",
	pages = "1",
	year = "2000"
}

@misc{Lin:2026fms,
	author = "Lin, Fan and Wang, Xinyang",
	title = "{Reconstructing Hidden Local Symmetry within the Fr{\"o}hlich-Morchio-Strocchi Framework}",
	year = "2026",
	note = "to appear"
}

@article{Coleman:1973jx,
	author = "Coleman, Sidney R. and Weinberg, Erick J.",
	title = "{Radiative Corrections as the Origin of Spontaneous Symmetry Breaking}",
	doi = "10.1103/PhysRevD.7.1888",
	journal = "Phys. Rev. D",
	volume = "7",
	pages = "1888--1910",
	year = "1973"
}

@article{Crewther:2013vea,
	author = "Crewther, R. J. and Tunstall, Lewis C.",
	title = "{$\Delta I = 1/2$ rule for kaon decays derived from QCD infrared fixed point}",
	eprint = "1312.3319",
	archivePrefix = "arXiv",
	primaryClass = "hep-ph",
	doi = "10.1103/PhysRevD.91.034016",
	journal = "Phys. Rev. D",
	volume = "91",
	number = "3",
	pages = "034016",
	year = "2015"
}

@article{Shaposhnikov:2008xi,
	author = "Shaposhnikov, Mikhail and Zenhausern, Daniel",
	title = "{Quantum scale invariance, cosmological constant and hierarchy problem}",
	eprint = "0809.3406",
	archivePrefix = "arXiv",
	primaryClass = "hep-th",
	doi = "10.1016/j.physletb.2008.11.041",
	journal = "Phys. Lett. B",
	volume = "671",
	pages = "162--166",
	year = "2009"
}

@article{Ghilencea:2016ckm,
	author = "Ghilencea, D. M. and Lalak, Z. and Olszewski, P.",
	title = "{Two-loop scale-invariant scalar potential and quantum effective operators}",
	eprint = "1608.05336",
	archivePrefix = "arXiv",
	primaryClass = "hep-th",
	doi = "10.1140/epjc/s10052-016-4475-0",
	journal = "Eur. Phys. J. C",
	volume = "76",
	number = "12",
	pages = "656",
	year = "2016"
}

@article{Schechter:1980ak,
	author = "Schechter, J.",
	title = "{Effective Lagrangian with Two Color Singlet Gluon Fields}",
	doi = "10.1103/PhysRevD.21.3393",
	journal = "Phys. Rev. D",
	volume = "21",
	pages = "3393",
	year = "1980"
}

@article{Englert:1976ep,
	author = "Englert, F. and Truffin, C. and Gastmans, R.",
	title = "{Conformal Invariance in Quantum Gravity}",
	doi = "10.1016/0550-3213(76)90406-5",
	journal = "Nucl. Phys. B",
	volume = "117",
	pages = "407--432",
	year = "1976"
}

@article{Brown:2001nh,
	author = "Brown, G. E. and Rho, Mannque",
	title = "{On the manifestation of chiral symmetry in nuclei and dense nuclear matter}",
	eprint = "hep-ph/0103102",
	archivePrefix = "arXiv",
	doi = "10.1016/S0370-1573(01)00084-9",
	journal = "Phys. Rept.",
	volume = "363",
	pages = "85--171",
	year = "2002"
}

@article{HaradaKimRhoDense,
  author = {Harada, Masayasu and Kim, Youngman and Rho, Mannque},
  title = {Vector manifestation and fate of vector mesons in dense matter},
  journal = {Phys. Rev. D},
  volume = {66},
  pages = {016003},
  year = {2002},
  doi = {10.1103/PhysRevD.66.016003},
  eprint = {hep-ph/0111120},
  archivePrefix = {arXiv}
}

@article{Migdal:1982jp,
    author = "Migdal, Alexander A. and Shifman, Mikhail A.",
    title = "{Dilaton Effective Lagrangian in Gluodynamics}",
    reportNumber = "ITEP-15-1982",
    doi = "10.1016/0370-2693(82)90089-2",
    journal = "Phys. Lett. B",
    volume = "114",
    pages = "445--449",
    year = "1982"
}

@article{Ellis:1984jv,
    author = "Ellis, John R. and Lanik, Jozef",
    title = "{IS SCALAR GLUONIUM OBSERVABLE?}",
    reportNumber = "CERN-TH-4030/84",
    doi = "10.1016/0370-2693(85)91013-5",
    journal = "Phys. Lett. B",
    volume = "150",
    pages = "289--294",
    year = "1985"
}

@article{Ecker:1989yg,
    author = "Ecker, G. and Gasser, J. and Leutwyler, H. and Pich, A. and de Rafael, E.",
    title = "{Chiral Lagrangians for Massive Spin 1 Fields}",
    reportNumber = "BUTP-89/4-BERN, UWThPh-1989-9, FTUV/89-7, CPT-89/PE-2243",
    doi = "10.1016/0370-2693(89)91627-4",
    journal = "Phys. Lett. B",
    volume = "223",
    pages = "425--432",
    year = "1989"
}

@article{Hatsuda:1991ez,
    author = "Hatsuda, Tetsuo and Lee, Su Houng",
    title = "{QCD sum rules for vector mesons in the nuclear medium}",
    reportNumber = "DOE-ER-40561-05, INT91-00-02, YSTP-91-10",
    doi = "10.1103/PhysRevC.46.R34",
    journal = "Phys. Rev. C",
    volume = "46",
    number = "1",
    pages = "R34",
    year = "1992"
}

@article{Adkins:1983nw,
    author = "Adkins, Gregory S. and Nappi, Chiara R.",
    title = "{Stabilization of Chiral Solitons via Vector Mesons}",
    reportNumber = "Print-84-0053 (PRINCETON)",
    doi = "10.1016/0370-2693(84)90239-9",
    journal = "Phys. Lett. B",
    volume = "137",
    pages = "251--256",
    year = "1984"
}

@article{Meissner:1986vu,
    author = "Meissner, U. G. and Zahed, I.",
    title = "{Skyrmions in the Presence of Vector Mesons}",
    reportNumber = "TPR-85-19",
    doi = "10.1103/PhysRevLett.56.1035",
    journal = "Phys. Rev. Lett.",
    volume = "56",
    pages = "1035",
    year = "1986"
}

@article{Georgi:1989gp,
    author = "Georgi, H.",
    title = "{New Realization of Chiral Symmetry}",
    doi = "10.1103/PhysRevLett.63.1917",
    journal = "Phys. Rev. Lett.",
    volume = "63",
    pages = "1917--1919",
    year = "1989"
}

@article{Matsuzaki:2013eva,
    author = "Matsuzaki, Shinya and Yamawaki, Koichi",
    title = "{Dilaton Chiral Perturbation Theory: Determining the Mass and Decay Constant of the Technidilaton on the Lattice}",
    eprint = "1311.3784",
    archivePrefix = "arXiv",
    primaryClass = "hep-lat",
    doi = "10.1103/PhysRevLett.113.082002",
    journal = "Phys. Rev. Lett.",
    volume = "113",
    number = "8",
    pages = "082002",
    year = "2014"
}

@article{Golterman:2016lsd,
    author = "Golterman, Maarten and Shamir, Yigal",
    title = "{Low-energy effective action for pions and a dilatonic meson}",
    eprint = "1603.04575",
    archivePrefix = "arXiv",
    primaryClass = "hep-ph",
    doi = "10.1103/PhysRevD.94.054502",
    journal = "Phys. Rev. D",
    volume = "94",
    number = "5",
    pages = "054502",
    year = "2016"
}

@article{Golterman:2018mfm,
    author = "Golterman, Maarten and Shamir, Yigal",
    title = "{Large-mass regime of the dilaton-pion low-energy effective theory}",
    eprint = "1805.00198",
    archivePrefix = "arXiv",
    primaryClass = "hep-ph",
    doi = "10.1103/PhysRevD.98.056025",
    journal = "Phys. Rev. D",
    volume = "98",
    number = "5",
    pages = "056025",
    year = "2018"
}

@article{Appelquist:2022mjb,
    author = "Appelquist, Thomas and Ingoldby, James and Piai, Maurizio",
    title = "{Dilaton Effective Field Theory}",
    eprint = "2209.14867",
    archivePrefix = "arXiv",
    primaryClass = "hep-ph",
    doi = "10.3390/universe9010010",
    journal = "Universe",
    volume = "9",
    number = "1",
    pages = "10",
    year = "2023"
}

@article{Cata:2018wzl,
    author = "Cat{\`a}, O. and Crewther, R. J. and Tunstall, Lewis C.",
    title = "{Crawling technicolor}",
    eprint = "1803.08513",
    archivePrefix = "arXiv",
    primaryClass = "hep-ph",
    reportNumber = "SI-HEP-2018-09, QFET-2018-05, ADP-18-3/T1051, ADP-18-3-T1051",
    doi = "10.1103/PhysRevD.100.095007",
    journal = "Phys. Rev. D",
    volume = "100",
    number = "9",
    pages = "095007",
    year = "2019"
}

@article{DelDebbio:2021xwu,
    author = "Del Debbio, Luigi and Zwicky, Roman",
    title = "{Dilaton and massive hadrons in a conformal phase}",
    eprint = "2112.11363",
    archivePrefix = "arXiv",
    primaryClass = "hep-ph",
    doi = "10.1007/JHEP08(2022)007",
    journal = "JHEP",
    volume = "08",
    pages = "007",
    year = "2022"
}

@article{Xiong:2025jxq,
    author = "Xiong, Jia-Ying and Ma, Yao and Sheng, Bing-Kai and Ma, Yong-Liang",
    title = "{Chiral-scale effective field theory for dense and thermal systems}",
    eprint = "2511.04353",
    archivePrefix = "arXiv",
    primaryClass = "nucl-th",
    doi = "10.1103/cqvy-b67w",
    journal = "Phys. Rev. D",
    volume = "113",
    number = "5",
    pages = "054020",
    year = "2026"
}

@article{Zhang:2024iye,
    author = "Zhang, Lu-Qi and Ma, Yao and Ma, Yong-Liang",
    title = "{Nuclear matter properties from chiral-scale effective theory including a dilatonic scalar meson}",
    eprint = "2412.19023",
    archivePrefix = "arXiv",
    primaryClass = "nucl-th",
    doi = "10.1088/1674-1137/ae18ae",
    journal = "Chin. Phys. C",
    volume = "50",
    number = "2",
    pages = "024108",
    year = "2026"
}

@article{Ma:2019ery,
    author = "Ma, Yong-Liang and Rho, Mannque",
    title = "{Towards the hadron{\textendash}quark continuity via a topology change in compact stars}",
    eprint = "1909.05889",
    archivePrefix = "arXiv",
    primaryClass = "nucl-th",
    doi = "10.1016/j.ppnp.2020.103791",
    journal = "Prog. Part. Nucl. Phys.",
    volume = "113",
    pages = "103791",
    year = "2020"
}

@article{Maas:2020kda,
    author = "Maas, Axel and Sondenheimer, Ren{\'e}",
    title = "{Gauge-invariant description of the Higgs resonance and its phenomenological implications}",
    eprint = "2009.06671",
    archivePrefix = "arXiv",
    primaryClass = "hep-ph",
    doi = "10.1103/PhysRevD.102.113001",
    journal = "Phys. Rev. D",
    volume = "102",
    pages = "113001",
    year = "2020"
}

@article{Birse:1996hd,
    author = "Birse, Michael C.",
    title = "{Effective chiral Lagrangians for spin 1 mesons}",
    eprint = "hep-ph/9603251",
    archivePrefix = "arXiv",
    reportNumber = "MC-TH-96-11",
    doi = "10.1007/s002180050105",
    journal = "Z. Phys. A",
    volume = "355",
    pages = "231--246",
    year = "1996"
}

@article{Dudal:2019pyg,
    author = "Dudal, David and van Egmond, Duive Maria and Guimaraes, Marcelo Santos and Holanda, Ozorio and Palhares, Leticia F. and Peruzzo, Giovani and Sorella, Silvio Paolo",
    title = "{Gauge-invariant spectral description of the $U(1)$ Higgs model from local composite operators}",
    eprint = "1912.11390",
    archivePrefix = "arXiv",
    primaryClass = "hep-th",
    doi = "10.1007/JHEP02(2020)188",
    journal = "JHEP",
    volume = "02",
    pages = "188",
    year = "2020"
}

@article{Parganlija:2012fy,
    author = "Parganlija, Denis and Kovacs, Peter and Wolf, Gyorgy and Giacosa, Francesco and Rischke, Dirk H.",
    title = "{Meson vacuum phenomenology in a three-flavor linear sigma model with (axial-)vector mesons}",
    eprint = "1208.0585",
    archivePrefix = "arXiv",
    primaryClass = "hep-ph",
    doi = "10.1103/PhysRevD.87.014011",
    journal = "Phys. Rev. D",
    volume = "87",
    number = "1",
    pages = "014011",
    year = "2013"
}

@article{Ikeda:2023kcf,
    author = "Ikeda, Ryu and Kato, Seikou and Kondo, Kei-Ichi and Shibata, Akihiro",
    title = "{Gauge-independent transition separating confinement and Higgs phases~in lattice SU(2) gauge theory with a scalar field in~the~fundamental~representation}",
    eprint = "2308.13430",
    archivePrefix = "arXiv",
    primaryClass = "hep-lat",
    reportNumber = "CHIBA-EP-259, KEK Preprint 2023-27",
    doi = "10.1103/PhysRevD.109.054505",
    journal = "Phys. Rev. D",
    volume = "109",
    number = "5",
    pages = "054505",
    year = "2024"
}

@article{Guo:2014yva,
    author = "Guo, Zhi-Hui and Sanz-Cillero, Juan Jose",
    title = "{Resonance effects in pion and kaon decay constants}",
    eprint = "1403.0855",
    archivePrefix = "arXiv",
    primaryClass = "hep-ph",
    reportNumber = "FTUAM-14-4, IFT-UAM-CSIC-14-010",
    doi = "10.1103/PhysRevD.89.094024",
    journal = "Phys. Rev. D",
    volume = "89",
    number = "9",
    pages = "094024",
    year = "2014"
}

@article{Gretsch:2013ooa,
    author = "Gretsch, Frederic and Monin, Alexander",
    title = "{Perturbative conformal symmetry and dilaton}",
    eprint = "1308.3863",
    archivePrefix = "arXiv",
    primaryClass = "hep-th",
    doi = "10.1103/PhysRevD.92.045036",
    journal = "Phys. Rev. D",
    volume = "92",
    number = "4",
    pages = "045036",
    year = "2015"
}

@article{Kim:2017nyg,
    author = "Kim, HyungJoo and Gubler, Philipp and Lee, Su Houng",
    title = "{Light vector correlator in medium: Wilson coefficients up to dimension 6 operators}",
    eprint = "1703.04848",
    archivePrefix = "arXiv",
    primaryClass = "hep-ph",
    doi = "10.1016/j.physletb.2017.06.047",
    journal = "Phys. Lett. B",
    volume = "772",
    pages = "194--199",
    year = "2017",
    note = "[Erratum: Phys.Lett.B 779, 498--498 (2018)]"
}

@article{Harada:2001it,
    author = "Harada, Masayasu and Sasaki, Chihiro",
    title = "{Vector manifestation in hot matter}",
    eprint = "hep-ph/0109034",
    archivePrefix = "arXiv",
    reportNumber = "DPNU-01-27",
    doi = "10.1016/S0370-2693(02)01940-8",
    journal = "Phys. Lett. B",
    volume = "537",
    pages = "280--286",
    year = "2002"
}

@article{Harada:2005br,
    author = "Harada, Masayasu and Sasaki, Chihiro",
    title = "{Dropping rho and A(1) meson masses at chiral phase transition in the generalized hidden local symmetry}",
    eprint = "hep-ph/0511312",
    archivePrefix = "arXiv",
    reportNumber = "DPNU-05-18",
    doi = "10.1103/PhysRevD.73.036001",
    journal = "Phys. Rev. D",
    volume = "73",
    pages = "036001",
    year = "2006"
}

@article{Harada:2003at,
    author = "Harada, Masayasu and Kim, Youngman and Rho, Mannque and Sasaki, Chihiro",
    title = "{The Pion velocity at chiral restoration and the vector manifestation}",
    eprint = "hep-ph/0308237",
    archivePrefix = "arXiv",
    reportNumber = "DPNU-03-19",
    doi = "10.1016/j.nuclphysa.2003.10.021",
    journal = "Nucl. Phys. A",
    volume = "730",
    pages = "379--391",
    year = "2004"
}

@article{Leupold:2009kz,
    author = "Leupold, Stefan and Metag, Volker and Mosel, Ulrich",
    title = "{Hadrons in strongly interacting matter}",
    eprint = "0907.2388",
    archivePrefix = "arXiv",
    primaryClass = "nucl-th",
    doi = "10.1142/S0218301310014728",
    journal = "Int. J. Mod. Phys. E",
    volume = "19",
    pages = "147--224",
    year = "2010"
}

@article{Braun:2020ada,
    author = {Braun, Jens and Fu, Wei-jie and Pawlowski, Jan M. and Rennecke, Fabian and Rosenbl{\"u}h, Daniel and Yin, Shi},
    title = "{Chiral susceptibility in ( 2+1 )-flavor QCD}",
    eprint = "2003.13112",
    archivePrefix = "arXiv",
    primaryClass = "hep-ph",
    doi = "10.1103/PhysRevD.102.056010",
    journal = "Phys. Rev. D",
    volume = "102",
    number = "5",
    pages = "056010",
    year = "2020"
}

@article{Sutcliffe:2008sk,
    author = "Sutcliffe, Paul",
    title = "{Multi-Skyrmions with Vector Mesons}",
    eprint = "0810.5444",
    archivePrefix = "arXiv",
    primaryClass = "hep-th",
    reportNumber = "DCPT-08-59",
    doi = "10.1103/PhysRevD.79.085014",
    journal = "Phys. Rev. D",
    volume = "79",
    pages = "085014",
    year = "2009"
}

@article{He:2015eua,
    author = "He, Bing-Ran and Ma, Yong-Liang and Harada, Masayasu",
    title = "{Effects of scalar mesons in a Skyrme model with hidden local symmetry}",
    eprint = "1507.00437",
    archivePrefix = "arXiv",
    primaryClass = "hep-ph",
    doi = "10.1103/PhysRevD.92.076007",
    journal = "Phys. Rev. D",
    volume = "92",
    number = "7",
    pages = "076007",
    year = "2015"
}

\end{document}